\pdfoutput=1
\documentclass[journal]{IEEEtran}
\newif\ifblind
\blindtrue
\ifdefined\namedversion\blindfalse\fi
\usepackage{eso-pic}
\usepackage{pdfpages}
\makeatletter
\def\ps@IEEEtitlepagestyle{\def\@oddhead{}\def\@evenhead{}\def\@oddfoot{}\def\@evenfoot{}}
\makeatother
\newcommand{\preprintstatus}{Preprint. Submitted to the IEEE Internet of Things Journal; under review and not yet
peer reviewed.}
\newcommand{\ieeenotice}{This work has been submitted to the IEEE for possible publication. Copyright may be
transferred without notice, after which this version may no longer be accessible.}
\newcommand{\diagonalmark}{Under review @ IEEE IoT Journal}

\usepackage{amsmath,amssymb,amsthm}
\usepackage{graphicx}
\usepackage{booktabs}
\usepackage{array}
\usepackage{xcolor}
\usepackage{algorithm}
\usepackage{algpseudocode}
\usepackage{cite}
\usepackage{url}
\graphicspath{{figures/}}

\newtheorem{theorem}{Theorem}
\newtheorem{proposition}{Proposition}

\theoremstyle{definition}
\newtheorem{definition}{Definition}
\newtheorem{example}{Example}

\newcommand{\satr}{\textup{\textsc{Satr}}}
\newcommand{\Prec}{\textup{\textsc{P-Rec}}}
\newcommand{\pol}[1]{\textup{\textsc{#1}}}
\newcommand{\Tmax}{T^{\max}}
\newcommand{\cA}{\mathcal{A}}
\newcommand{\cI}{\mathcal{I}}
\newcommand{\cN}{\mathcal{N}}
\newcommand{\cK}{\mathcal{K}}
\newcommand{\cE}{\mathcal{E}}
\newcommand{\cO}{\mathcal{O}}
\newcommand{\cJ}{\mathcal{J}}
\newcommand{\SI}{\mathrm{SI}}
\newcommand{\supp}[1]{Supplementary Material, Sec.~#1}

\algrenewcommand\algorithmiccomment[1]{\hfill\(\triangleright\) #1}

\begin{document}
\bstctlcite{IEEEexample:BSTcontrol}

\title{SATR-NTN: Satisfaction-Preserving Cross-Orbital Recovery of Industrial IoT Services in Multi-Orbit 6G Non-Terrestrial Networks}

\author{Deborsi~Basu,~\IEEEmembership{Member,~IEEE,}
        Sumit~Mukherjee,
        Pushpita~Chatterjee,~\IEEEmembership{Senior~Member,~IEEE,}
        Uttam~Ghosh,~\IEEEmembership{Senior~Member,~IEEE,}
        and~Raja~Datta,~\IEEEmembership{Senior~Member,~IEEE}%
\thanks{D. Basu is with the ER Networks Team, Ericsson Research India, Bangalore, Karnataka, India (e-mail:
d.basu@ieee.org).}%
\thanks{S. Mukherjee and R. Datta are with the Department of Electronics and Electrical Communication Engineering,
Indian Institute of Technology Kharagpur, Kharagpur 721302, India (e-mail: sumitmukherjee4329@kgpian.iitkgp.ac.in;
rajadatta@ece.iitkgp.ac.in).}%
\thanks{P. Chatterjee and U. Ghosh are with the Department of Computer Science and Data Science, SACS, Meharry
Medical College, Nashville, TN, USA (e-mail: puspita.chatterjee@mmc.edu; ughosh@mmc.edu).}}
\markboth{Preprint under review at the IEEE Internet of Things Journal}{Basu \MakeLowercase{\textit{et al.}}:
Satisfaction-Preserving Cross-Orbital Recovery of IIoT Services}

\AddToShipoutPictureBG{\AtPageCenter{\makebox(0,0){\rotatebox{45}{\fontsize{40bp}{40bp}\selectfont
\color{black!35}\diagonalmark}}}}

\AddToShipoutPictureFG*{\AtPageUpperLeft{\put(\LenToUnit{49bp},\LenToUnit{-47.5bp}){%
\setlength{\fboxsep}{0pt}\setlength{\fboxrule}{0.4pt}%
\fcolorbox{black!70}{white}{\parbox[b][38.5bp][c]{513bp}{\centering
\begin{minipage}{500bp}\centering\fontsize{7.6bp}{9.2bp}\selectfont
\textbf{\preprintstatus}\\[1.5bp]\ieeenotice
\end{minipage}}}}}}

\maketitle

\begin{abstract}
Mines, offshore energy platforms, pipelines and other remote industrial sites depend on satellite connectivity. In
6G, their monitoring, control and analytics functions can run as virtual network functions in a network slice that
spans low, medium and geostationary Earth orbits (LEO, MEO, GEO). Split into one sub-slice per orbit, such a slice can
survive the unavailability of a ground data centre or a satellite by re-hosting the affected functions in their own
sub-slice or, at the price of latency, in another orbit. We formulate this recovery as a lexicographic mixed-integer
second-order cone program that maximises a Satisfaction Index (SI), which scores every service against its own
pre-failure service time and charges any harm to services that are still running. We prove that a slower orbit costs
more CPU the more quality is demanded, that the formulation is the tightest per option and that the problem is
strongly NP-hard, and we bound the price of recovering at home first. Our polynomial-time slack-aware tiered recovery
(\satr{}) comes within 0.001 SI of the exact optimum on average after one site failure and provably within about
0.01 after two or three. In a geometry-based simulator with six real teleport sites, its home-first variant gains
0.07--0.24 SI over same-sub-slice recovery and 0.26--0.89 SI over adapted prior methods, and a 6\,dB carrier-to-noise
floor on recovery options halves the bit error rate of moved services relative to before the failure for 0.003 SI.
\end{abstract}


\section{Introduction}\label{sec:intro}

\IEEEPARstart{M}{ines}, oil and gas fields, offshore wind farms, pipelines and ports often lie beyond the reach of
terrestrial networks, and the industrial Internet of Things (IIoT) devices that monitor and control them reach their
operators over satellite links~\cite{centenaro2021satiot}. The 6G vision of the ITU makes such ubiquitous
connectivity an explicit goal~\cite{itur2160}, and 3GPP has brought satellite access into its standards, including
regenerative payloads that process traffic on board~\cite{3gppntn}. Multi-orbit non-terrestrial networks (NTNs)
combine low Earth orbit (LEO) constellations with short paths, geostationary (GEO) satellites with wide and fixed
coverage, and medium Earth orbit (MEO) systems in between. Compute is then available both in data centres at the
ground gateways (teleports) and on the satellites themselves.

\begin{figure*}[t]
\centering
\includegraphics[width=0.86\textwidth]{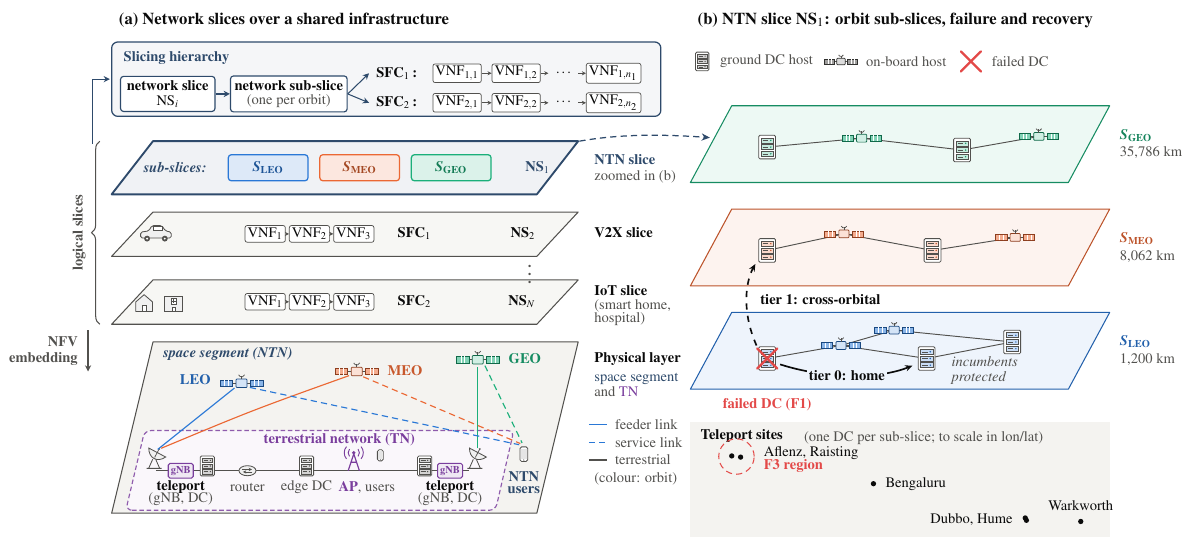}
\caption{System model. (a)~A network slice NS$_i$ splits into network sub-slices that run service function chains
(SFCs) of VNFs; slices NS$_1,\dots,$NS$_N$ share satellites in three orbits and a terrestrial network (TN) with gNBs
at the teleports and access points (APs). (b)~The NTN slice NS$_1$ has one sub-slice per orbit with ground and
on-board hosts. When a data centre becomes unavailable (drawn in one sub-slice; a site failure takes out the site's
data centres of all three sub-slices; altitudes are nominal), its requests are recovered in their home sub-slice
first (tier~0) and in other orbits if needed (tier~1), without moving the incumbents.}
\label{fig:arch}
\end{figure*}

An industrial tenant's supervisory control, alarm handling, safety video analytics, condition monitoring and
predictive-maintenance functions can run as virtual network functions (VNFs) in a network slice over such a system.
Closed control loops with millisecond cycle times~\cite{ts22104} stay on site; what the slice carries are the
supervisory and analytics functions whose service times range from a fraction of a second to a few seconds. The
slice naturally splits into one \emph{sub-slice} per orbit, each owning the ground data centres that serve its orbit
and the on-board hosts of its satellites (Fig.~\ref{fig:arch}). This article studies how these sub-slices back each
other up when hosts become unavailable: a power or cooling fault at a teleport, a hardware fault, a regional disaster
that takes out neighbouring sites together, or a satellite that sheds compute in eclipse. The affected functions must
be re-hosted under an operating rule with three parts: recover inside the home sub-slice first, escalate to other
orbits only if that is not enough, and do not harm the services that are still running (the \emph{incumbents}),
which may belong to other plants or tenants.

For an industrial process, ``recovered'' must mean close to the timing the process was tuned for. A monitoring
function that answered in 5\,s and answers in about 7\,s after recovery is degraded but usable; one that answers in
50\,s is not, although it still runs. We therefore score recovery with a \emph{Satisfaction Index} (SI) that measures
each service against its own pre-failure service time: it is 1 when every affected service is back within a
tolerance band and falls linearly to 0 at the service's deadline.

\begin{example}\label{ex:geo}
A function ran on a GEO ground host at CPU rate $c^0=1$ and took $T^0=5$\,s, of which $0.285$\,s was path latency, so
its workload is $4.715$ CPU-seconds. After the host fails, 10\% of a GEO host (latency 0.285\,s), 60\% of a MEO host
(0.095\,s) and 20\% of a LEO host (0.035\,s) remain. With deadline $\Tmax=10$\,s and a 10\% tolerance, the function is
fully satisfied within 5.5\,s. On GEO it would take 47.4\,s and on LEO 23.6\,s; both miss the deadline. On MEO it
takes 7.95\,s, within the deadline but outside the band (satisfaction 0.455); staying within the band there would need
0.87 of a host.\footnote{The latencies are the one-way targets of 3GPP TS~22.261~\cite{ts22261}, used as illustrative
values.}
\end{example}

The example shows the three features that make the problem hard. First, \emph{latency is a CPU cost}: a slower path
leaves less time for processing, so the same satisfaction needs more CPU, and the penalty grows with the satisfaction
demanded (Proposition~\ref{prop:curve}). Recovery schemes that redeploy a VNF with its old CPU cannot use a slower
orbit. Second, \emph{placement is atomic}, so recovery is a packing problem and strongly NP-hard
(Theorem~\ref{thm:hard}). Third, \emph{order matters}: applied request by request in arrival order, the home-first
rule can lose half of the recoverable services (Proposition~\ref{prop:tiering}).

Multi-orbit slicing has been studied without failures, and satellite failure recovery for a single LEO layer or at
the routing layer (Section~\ref{sec:related}). In the prior work we found, a VNF's compute demand is fixed or not
modelled, so a re-hosted service cannot spend more CPU to absorb a slower orbit's latency, and recovered quality is
not measured against the service's own pre-failure performance. \ifblind A four-page study~\cite{gf2027} introduced
the Satisfaction Index, the conic model and a first version of the recovery heuristic with an evaluation of single
site failures. This article extends that study\else A preliminary four-page version of this work~\cite{gf2027}
introduced the Satisfaction Index, the conic model and a first version of the recovery heuristic with an evaluation
of single site failures. This article extends it\fi{} to industrial slices with complete theory, certified
optimality gaps at larger failures, incumbent-protection modes, satellite failures and link quality. Its
contributions are the following.
\begin{enumerate}
  \item \emph{Model} (Sections~\ref{sec:model}--\ref{sec:problem}): recovery in a multi-orbit slice with ground and
        on-board hosts, elastic CPU, cold starts, link capacities and three incumbent-protection modes, scored by the
        baseline-relative SI and formulated exactly as a lexicographic mixed-integer second-order cone program
        (MISOCP).
  \item \emph{Theory} (Section~\ref{sec:theory}): the CPU--satisfaction curve and cross-orbit CPU inflation, a
        closed-form optimal CPU split, exactness and tightness of the MISOCP, strong NP-completeness without a fully
        polynomial-time approximation scheme (FPTAS), the price of home-first tiering, and optimality of
        tightest-first recovery under nested feasibility.
  \item \emph{Algorithm} (Section~\ref{sec:satr}): slack-aware tiered recovery (\satr{}), which runs in polynomial
        time and is optimal in the fixed-VM-size special case.
  \item \emph{Evaluation} (Sections~\ref{sec:setup}--\ref{sec:results}): a geometry-based simulator with six real
        teleport sites and the 3GPP link budget; matched comparisons with the exact optimum, certified bounds and
        six baselines; robustness to protection modes and model settings; satellite failures with rerouting; and a
        load trace with throughput, bit error rate (BER) and sub-slice load, including a link-quality-aware option
        filter.
\end{enumerate}
The supplementary material gives every proof in full, the complete algorithms, the simulator and its validation, all
parameters and additional results.

\section{Related Work}\label{sec:related}

\emph{Satellite IoT.} Centenaro et al.~\cite{centenaro2021satiot} survey the technologies, standards and open
challenges of connecting IoT devices over satellites; the focus is connectivity, not the recovery of the compute
that serves the devices.

\emph{Multi-orbit and satellite--terrestrial slicing.} SAST-VNE~\cite{minardi2025sastvne} maps the virtual nodes and
links of slices onto an integrated LEO/GEO/terrestrial substrate, minimising a weighted sum of link load, node load
and migration cost, and re-maps high-priority slices by shortest path when the topology changes. It handles mobility
and congestion but not node failures, and names MEO as future work. Dazhi et al.~\cite{dazhi2024ntnslicing} study
joint NTN slicing and admission control over LEO, MEO and GEO with demand forecasting; failures are not considered.

\emph{Satellite failure recovery.} Guo et al.~\cite{guo2023fasrp} protect service requests after a LEO satellite
failure with a path-set integer program under bandwidth and hop constraints; compute and the choice of orbit are not
modelled. Zhang et al.~\cite{zhang2023gbr} show that grid-based fast reroute recovers any set of inter-satellite link
(ISL) failures while the grid stays connected, which supports treating link failures as a transport problem. Jia et
al.~\cite{jia2025sagin} redeploy VNFs after node failures in a space--air--ground network with a matching game in
which requests prefer the nearest feasible node, without orbit tiers or a quality bound relative to the pre-failure
state.

\emph{Survivable virtual networks and QoS utilities.} Survivable virtual network embedding protects or re-embeds
virtual networks after substrate failures~\cite{rahman2013svne,shahriar2018jsac}; node demands are fixed, so a
re-embedded node cannot trade CPU for latency. Utilities such as the IQX hypothesis~\cite{fiedler2010iqx} score
quality on an absolute scale, whereas the SI scores each service against its own pre-failure service time, so services
whose deadlines differ by orders of magnitude can be aggregated.

Table~\ref{tab:related} summarises the gap. Our baselines (Section~\ref{sec:satr-base}) adapt the decision rules of
\cite{guo2023fasrp,jia2025sagin,minardi2025sastvne} to multi-orbit recovery.

\begin{table}[t]
\centering
\caption{Positioning against the closest work}\label{tab:related}
\footnotesize
\setlength{\tabcolsep}{3pt}
\begin{tabular}{@{}lcccc@{}}
\toprule
Work & Orbits & Failures & CPU--latency & Relative QoS\\
\midrule
\cite{minardi2025sastvne} & LEO, GEO & -- & -- & --\\
\cite{dazhi2024ntnslicing} & all three & -- & -- & --\\
\cite{guo2023fasrp} & LEO & satellite & -- & --\\
\cite{zhang2023gbr} & LEO & ISLs & -- & --\\
\cite{jia2025sagin} & LEO, UAV & nodes & -- & --\\
\cite{rahman2013svne,shahriar2018jsac} & terrestrial & nodes & -- & --\\
This work & all three & site, region, sat. & \checkmark & \checkmark\\
\bottomrule
\end{tabular}
\end{table}

\section{System Model}\label{sec:model}

We study one parent slice made of three orbit sub-slices and the recovery of its services after a set of hosts becomes
unavailable. Time is in seconds, CPU is a normalised processing rate, workload is in CPU-seconds and bandwidth in
Mbit/s. The model rests on six assumptions, discussed in Section~\ref{sec:discussion}: (A1) \emph{atomic placement},
each request runs on one host after recovery; (A2) \emph{single VNFs}, a request is one VNF instance with its own
latency budget; (A3) \emph{snapshot recovery}, one decision per failure event on a static topology, justified because
requests last at most 15\,s while a 1,200\,km LEO satellite stays in view for up to about 15 minutes; (A4)
\emph{reserved CPU}, a request receives a guaranteed rate and does not queue; (A5) \emph{transport recovery is
separate}, ISL failures are absorbed by fast reroute~\cite{zhang2023gbr} and only change path latency; (A6)
\emph{incumbents are not moved}, recovery may only change their CPU within the protection mode.

\subsection{Network}
Let $\cO=\{\mathrm{LEO},\mathrm{MEO},\mathrm{GEO}\}$. Orbit $\ell$ defines sub-slice $S_\ell$, whose hosts
$\cN_\ell$ are ground data centres at the teleports that serve $\ell$ and on-board hosts on regenerative satellites of
$\ell$; $\cN=\bigcup_\ell\cN_\ell$, and host $n$ has orbit $o(n)$ and CPU capacity $C_n$. Hosts run VNFs of types
$j\in\cJ$; $\omega_{nj}=1$ if host $n$ already runs a warm instance of type $j$. A cold start of type $j$ on $n$ costs
$\theta_n$ CPU once and delays the requests that use it by $\tau^{\mathrm{inst}}$. Capacitated links $e\in\cE$ (the
feeder links) have capacity $B_e$. A path $p$ from a user to a host has latency
\begin{equation}\label{eq:latency}
  D_p=\chi\Bigl(\sum_{e\in p}d_e/c_{\mathrm{L}}+D^{\mathrm{proc}}_p\Bigr)+D^{\mathrm{tx}}_p,
\end{equation}
with hop lengths $d_e$ from the orbital geometry (slant ranges and ISLs), the speed of light $c_{\mathrm{L}}$,
on-board switching delay $D^{\mathrm{proc}}_p$, input transfer time $D^{\mathrm{tx}}_p$, and $\chi=2$ when latency
counts request and response (our default) or 1 for one direction.

\subsection{Services}
A request $r$ has a home sub-slice $h_r\in\cO$, a VNF type $j_r$, a workload $W_r>0$, bandwidth $\beta_r$, priority
weight $w_r>0$, pre-failure service time $T^0_r$, deadline $\Tmax_r$ and tolerance $\varepsilon_r\ge0$, with
$\Tmax_r>(1+\varepsilon_r)T^0_r$. A recovery \emph{option} $k=(n_k,p_k)\in\cK_r$ is an available host with a
surviving path to it; the \emph{tier-0} options $\cK^0_r$ are those in the home sub-slice. For option $k$ define
the start-up delay $\delta_{rk}=\tau^{\mathrm{inst}}(1-\omega_{n_kj_r})$ and
\begin{equation}\label{eq:ab}
  a_{rk}=\Tmax_r-D_{p_k}-\delta_{rk},\qquad b_r=\Tmax_r-(1+\varepsilon_r)T^0_r,
\end{equation}
the time left for processing if only the deadline must be met, and the width of the band between the tolerance and
the deadline. Served on $k$ at CPU rate $c$, the request's service time is
\begin{equation}\label{eq:T}
  T_{rk}(c)=W_r/c+D_{p_k}+\delta_{rk}.
\end{equation}
Before the failure it ran on option $k^0_r$ at rate $c^0_r$, so $T^0_r=W_r/c^0_r+D_{p_{k^0_r}}$.

\subsection{Failures and incumbents}
A failure makes a set of hosts unavailable. We study \emph{F1}, the loss of one or more teleport sites with their
ground hosts in all three sub-slices; \emph{F2}, the loss of one satellite, whose on-board host disappears and whose
paths are rerouted; and \emph{F3}, a regional outage of all sites within a radius. The \emph{affected} requests $\cA$
are those whose host is unavailable or, under F2, whose path used the failed satellite; all other running requests are
\emph{incumbents} $\cI$. The least rate that keeps incumbent $q$ within its tolerance is
$c^\sharp_q=W_q/\bigl((1+\varepsilon_q)T^0_q-D_{p_{k^0_q}}\bigr)<c^0_q$. Three protection modes decide what incumbents
may lend: \emph{hard}, $c_q=c^0_q$; \emph{reclaim} (default), $c_q=c^\sharp_q$, so an incumbent lends the CPU above the
edge of its band; and \emph{degrade}, $W_q/a_q\le c_q\le c^\sharp_q$, which may slow incumbents down to their deadline
and charges the loss to SI.

\subsection{Satisfaction Index}
\begin{definition}\label{def:si}
A request with post-recovery service time $T$ has satisfaction $s_r(T)=1$ if $T\le(1+\varepsilon_r)T^0_r$,
$s_r(T)=(\Tmax_r-T)/b_r$ if $(1+\varepsilon_r)T^0_r<T\le\Tmax_r$, and $s_r=0$ beyond its deadline or if it is not
recovered. For a recovery with affected requests $\cA$ and incumbents $\cI$,
\begin{equation}\label{eq:si}
  \SI=\Bigl(\sum_{r\in\cA}w_rs_r-\sum_{q\in\cI}w_q(1-s_q)\Bigr)\Big/\sum_{r\in\cA}w_r.
\end{equation}
\end{definition}
SI is at most 1, with equality exactly when every affected request is back within its band and no incumbent leaves
its own. Under hard and reclaim protection every incumbent keeps $s_q=1$, so $\SI\in[0,1]$ and recovering nothing
gives 0; under degrade protection a negative SI flags a recovery that harms incumbents more than it helps. The
satisfaction depends only on relative quantities, so services whose deadlines differ by orders of magnitude are
comparable, and its linear middle branch keeps the formulation of Section~\ref{sec:problem} convex in its continuous
variables. Resource use is kept out of SI: the \emph{recovery CPU} $\Omega$ is the CPU given to affected requests
plus the cost of cold starts.

\section{Problem Formulation}\label{sec:problem}

For $r\in\cA$ and $k\in\cK_r$, binary $x_{rk}$ selects option $k$, $c_{rk}\ge0$ is the CPU rate and $s_{rk}\in[0,1]$
the satisfaction on it, and $y_{rk}\ge0$ is the time budget left for processing; binary $z_{nj}$ starts a cold instance
of type $j$ on host $n$. Options with $a_{rk}\le0$ or $W_r/a_{rk}>C_{n_k}$ cannot meet the deadline and are removed.
With $\cA_n$ the pairs $(r,k)$ with $n_k=n$, $\cI_n$ the incumbents on $n$ and $\cE_k$ the links of option $k$'s path,
the first stage of the recovery problem \Prec{} is
\begin{subequations}\label{eq:misocp}
\begin{align}
\max\ & \frac{1}{\sum_{r\in\cA}w_r}\Bigl(\sum_{r,k}w_rs_{rk}-\sum_{q\in\cI}w_q(1-s_q)\Bigr) \label{p:obj}\\
\text{s.t.}\ & \textstyle\sum_{k\in\cK_r}x_{rk}\le1,\quad r\in\cA \label{p:one}\\
& s_{rk}\le x_{rk},\quad c_{rk}\le C_{n_k}x_{rk} \label{p:on}\\
& y_{rk}=a_{rk}x_{rk}-b_rs_{rk}\ge0 \label{p:y}\\
& W_r\,x_{rk}^2\le c_{rk}\,y_{rk} \label{p:soc}\\
& x_{rk}\le z_{n_kj_r}\quad\text{if }\omega_{n_kj_r}=0 \label{p:cold}\\
& \textstyle\sum_{(r,k)\in\cA_n}c_{rk}+\theta_n\sum_jz_{nj}+\sum_{q\in\cI_n}c_q\le C_n\ \ \forall n \label{p:cpu}\\
& \textstyle\sum_{r}\sum_{k:e\in\cE_k}\beta_rx_{rk}+\sum_{q:e\in\cE_{k^0_q}}\beta_q\le B_e\ \ \forall e \label{p:link}
\end{align}
\end{subequations}
for all $r\in\cA$, $k\in\cK_r$ where not stated, with $c_q=c^0_q$ (hard) or $c_q=c^\sharp_q$ (reclaim) and $s_q=1$;
under degrade protection each incumbent gets the same cone as \eqref{p:soc} with its option fixed.

Constraint \eqref{p:one} makes placement atomic, and \eqref{p:on} switches CPU and satisfaction off on unchosen
options. The rotated second-order cone~\cite{lobo1998socp} \eqref{p:soc} is the core: for $x_{rk}=1$ it reads
$T_{rk}(c_{rk})=W_r/c_{rk}+D_{p_k}+\delta_{rk}\le\Tmax_r-b_rs_{rk}$, so the request must finish by the time its
claimed satisfaction allows, the edge of the band for $s_{rk}=1$ and the deadline for $s_{rk}=0$; a slower path
(smaller $a_{rk}$) needs more CPU for the same $s_{rk}$. Constraint \eqref{p:y} also states $b_rs_{rk}\le
a_{rk}x_{rk}$, which keeps the cone valid. Constraints \eqref{p:cold}--\eqref{p:cpu} charge a cold start once per host
and type, and \eqref{p:cpu}--\eqref{p:link} share CPU and feeder capacity with the incumbents; links are reserved at
each request's pre-failure bandwidth.

\Prec{} is lexicographic: stage~(i) maximises SI; stage~(ii) keeps SI within a relative $10^{-5}$ of its optimum and
maximises the weight of requests served, $\sum_{r,k}w_rx_{rk}$; stage~(iii) fixes that weight and minimises the
recovery CPU $\Omega=\sum_{r,k}c_{rk}+\sum_{n,j}\theta_nz_{nj}$. The second stage matters because many solutions
reach the same SI, and serving a request within its deadline is better than dropping it; a weighted sum would make
the results depend on arbitrary weights. The home-first rule gives four \emph{tier variants}: \pol{J} (joint) allows
all options; \pol{0} only home options; \pol{H} adds, after stage~(ii), a stage that maximises the number of home
recoveries; and \pol{Sub}($\sigma$) solves \pol{0} and keeps it if its SI reaches the target $\sigma$, else solves
\pol{H}. \pol{Sub}($\sigma$) is the reading we adopt: escalate when the surviving home sub-slice cannot hold the
target, and let the optimisation decide which requests move. With $|\cA|$ affected requests and $K$ options each,
the model has $|\cA|K$ option binaries and as many cones; one failed site in our simulator gives about 18 affected
requests with about 40 options each.

\section{Structural Properties}\label{sec:theory}

This section states the properties on which the solution methods rely; \supp{S5} proves each in full, and automated
numerical checks confirm every statement that can be checked (\supp{SB}). Below, $a=a_{rk}$, $b=b_r$ and $W=W_r$.

\begin{proposition}[CPU--satisfaction curve]\label{prop:curve}
On option $k$, the deadline can be met if and only if $a>0$ and $W/a$ fits the host. For $s\in[0,1]$ with $bs<a$, the
least rate that achieves satisfaction $s$ is $c_{rk}(s)=W/(a-bs)$, increasing and strictly convex in $s$; full
satisfaction is reachable only if $D_{p_k}+\delta_{rk}<(1+\varepsilon_r)T^0_r$. For two options with $a_{rk}<a_{rk'}$,
the CPU \emph{inflation} $\kappa_{k|k'}(s)=c_{rk}(s)/c_{rk'}(s)=(a_{rk'}-bs)/(a_{rk}-bs)$ increases with $s$.
\end{proposition}

\emph{Proof idea.} By \eqref{eq:T} and Definition~\ref{def:si}, satisfaction at least $s$ holds exactly when
$W/c\le a-bs$. \hfill$\square$

The practical reading is that \emph{the stricter the target, the larger the proportional CPU penalty of a slower
orbit}. For a LEO-homed function with $T^0=0.5$\,s, $\Tmax=1$\,s and a 10\% tolerance, merely meeting the deadline on a
GEO path instead of a LEO path costs 35\% more CPU, and staying within the band costs 94\% more; for second-scale
functions the effect fades (about 5\% with a 5\,s deadline). As a consequence, in our simulator a path relayed by a
GEO satellite to a ground host has a round-trip latency above 0.484\,s, so a sub-second function
($(1+\varepsilon)T^0\le0.44$\,s) can never be fully satisfied there, whatever its CPU (\supp{S5.1}).

\begin{proposition}[Optimal CPU split]\label{prop:inner}
Fix the assignment. On host $n$, index by $i=1,\dots,m$ the affected requests placed there and its incumbents, with
rate bounds $L_i\le U_i$: $L_i=W_i/a_i$ and $U_i=\min\{c^\sharp_i,C_n\}$ for an affected request, where
$c^\sharp_i=W_i/(a_i-b_i)$ is its full-satisfaction rate ($\infty$ if $a_i\le b_i$); $L_i=U_i$ equal to the protected
rate, with $w_i=0$, for an incumbent under hard or reclaim protection; and $L_i=W_i/a_i$, $U_i=c^\sharp_i$ under degrade
protection. The assignment fits if and only if $\sum_iL_i\le\tilde C_n$, the capacity left after cold
starts. If $\sum_iU_i\le\tilde C_n$ the optimal rates are $c_i=U_i$; otherwise they are
\begin{equation}\label{eq:wf}
  c_i=\min\bigl\{U_i,\max\{L_i,\ g_i\mu\}\bigr\},\qquad g_i=\sqrt{w_iW_i/b_i},
\end{equation}
with $\mu$ solving $\sum_ic_i=\tilde C_n$, found exactly in $O(m\log m)$ time by sorting the breakpoints $L_i/g_i$ and
$U_i/g_i$. These rates are the lexicographic optimum of $(\SI,-\Omega)$ for the assignment.
\end{proposition}

\emph{Proof idea.} On $[L_i,U_i]$ the satisfaction $(a_i-W_i/c)/b_i$ is strictly concave, so the
Karush--Kuhn--Tucker conditions~\cite{boyd2004convex} give a water-filling rule. \hfill$\square$

Proposition~\ref{prop:inner} reduces the continuous part of \Prec{} to a closed form, so every policy can be scored
exactly once it has chosen an assignment.

\begin{proposition}[Exact and tightest formulation]\label{prop:persp}
For one request--option pair, constraints \eqref{p:on}--\eqref{p:soc} with $x\in[0,1]$ describe exactly the convex hull
of ``off'' and of the rate--satisfaction pairs achievable when the option is on, and \eqref{p:soc} with $c,y\ge0$ is the
second-order cone $\|(2\sqrt W x,\ c-y)\|_2\le c+y$. Hence \eqref{eq:misocp} is an exact MISOCP for \Prec{}, and its
continuous relaxation is the tightest convex relaxation of each option's on/off choice.
\end{proposition}

\emph{Proof idea.} The constraints are the perspective of the convex epigraph of $c_{rk}(s)$, and the perspective of a
convex set with a point is its convex hull~\cite{ceria1999disjunctive,gunluk2010perspective}. \hfill$\square$

\begin{theorem}[Complexity]\label{thm:hard}
Deciding whether a scenario admits a recovery with $\SI=1$ is strongly NP-complete, even with one orbit, no links, no
incumbents and warm VNFs. Hence \Prec{} is strongly NP-hard, and neither SI nor the number of requests recovered within
tolerance admits an FPTAS unless P\,=\,NP.
\end{theorem}

\emph{Proof idea.} Reduction from bin packing~\cite{garey1979}: with zero latency, $a_i=3$ and $b_i=2$, request $i$ is
fully satisfied exactly with rate $c^\sharp_i=\alpha_i$, its item size. \hfill$\square$

The hardness comes from packing, not from orbits. Without links and cold starts, maximising the weight recovered with $s=1$ is a maximum-profit generalised assignment problem
(GAP); general GAP is APX-hard~\cite{chekuri2005mkp}, and whether this special structure keeps that hardness is open.
To study the home-first rule we also use the \emph{slot model}, in which every host offers $V_n$ identical VM slots (fixed VM flavours), so each option's satisfaction is a constant;
satisfaction is \emph{threshold-based} when an option counts exactly if it reaches a target. Without link constraints
the slot model is a maximum-weight bipartite $b$-matching and is polynomial~\cite{ahuja1993flows,schrijver2003}; with
one binding link it is NP-hard (\supp{S5.4}).

\begin{proposition}[Price of home-first tiering]\label{prop:tiering}
(a) If \pol{0}, \pol{H} and \pol{J} are solved exactly, then $\SI(\pol{J})-\SI(\pol{Sub}(\sigma))\le1-\sigma$ for every
scenario, and the bound is attained. (b) In the slot model with threshold-based satisfaction and no link constraints,
literal per-request tiering in arrival order (\pol{Fcfs}) recovers at least half the maximum number of requests; the
factor $\tfrac12$ is tight, and in weighted terms the loss is unbounded.
\end{proposition}

\emph{Proof idea.} (a) Either \pol{0} reaches $\sigma$ and $\SI(\pol{J})\le1$, or \pol{H} solves the same first stage as
\pol{J}. (b) The greedy matching is maximal, hence at least half a maximum matching; tolerant requests arriving first
fill the home slots that tight requests need. \hfill$\square$

Order, not the home-first rule itself, is the culprit. Feasibility is \emph{nested} when all affected requests have
options on the same hosts and latency depends only on the host, as for requests from one region with warm VNFs; host
$n$ is then acceptable for $r$ exactly when its latency is below the request's \emph{latency slack}
$\vartheta_r=\Tmax_r-b_r\bar s-W_r/\bar c$, with $\bar s$ the target and $\bar c$ the slot rate.

\begin{theorem}[Tightest first]\label{thm:tight}
In the slot model with threshold-based satisfaction, nested feasibility and no link constraints, taking the affected
requests in non-decreasing slack and giving each any free acceptable slot, in particular a home slot whenever one is
free, recovers the maximum number of requests.
\end{theorem}

\emph{Proof idea.} Nesting makes the acceptable slot sets a chain, and an exchange argument shows that some maximum
matching agrees with the greedy one on every prefix. \hfill$\square$

Theorem~\ref{thm:tight} justifies the slack-aware reading of the rule: keep ``home first'' as each request's
preference, but let the requests with the least slack choose first.

\section{Slack-Aware Tiered Recovery}\label{sec:satr}

Theorem~\ref{thm:hard} rules out an exact polynomial algorithm unless P\,=\,NP, and Section~\ref{sec:theory} says how a
heuristic should be built: solve the continuous part exactly by water-filling, assign heavy requests first with
augmenting paths, and let tight requests choose first. \satr{} follows these rules. Like every policy in this article,
it only chooses an \emph{assignment}, an option or ``drop'' for each affected request; CPU is then always split by
Proposition~\ref{prop:inner}, so the gap of any policy to the optimum is pure assignment loss.

\emph{Construction.} \satr{} walks down a ladder of satisfaction targets $s\in\{1,0.75,0.5,0.25,0\}$, so that CPU goes
first to full recoveries. At each target it runs the stages of its tier variant: \satr{}-0 one stage with home options,
\satr{}-J one stage with all options, \satr{}-H a home stage and then an all-options stage. Within a stage, unplaced
requests are taken heaviest first, then those with the fewest options able to reach $s$, then those with the least
time budget $\max_k(a_{rk}-b_rs)$: the tightest-first order of Theorem~\ref{thm:tight}. A request reserves its demand
$d_{rk}(s)=W_r/(a_{rk}-b_rs)$ (Proposition~\ref{prop:curve}) on the fitting option of least demand plus cold-start
overhead. If none fits, \satr{} searches a \emph{displacement chain}: the request enters a host by displacing a
placed request, which moves to another of its options at its own target, possibly displacing a third, over at most
$L=3$ hosts; incumbents are never displaced. In an all-options stage the displaced request may change orbit, and since
a loose request has a small inflation, it is the one pushed out of the home sub-slice while the tight request takes its
place: this is the ``slack-aware'' part. A chain is an augmenting path in the request--host graph.

\emph{Improvement.} The assignment is scored exactly by water-filling. A local search on the exact lexicographic key
(SI, weight served, home count for \pol{H}, $-\Omega$) inserts dropped requests, relocates recovered ones and replaces
recovered by dropped requests, re-evaluating only the hosts a move touches; when none improves, an \emph{ejection} move, as in variable-neighbourhood descent~\cite{mladenovic1997vns},
lets a request take an option on a host while one request there moves elsewhere. An iterated local search~\cite{lourenco2003ils} with $R=10$
restarts then perturbs three recovered requests at a time from the best assignment and keeps a result only if its key
improves; restarts restrict ejection moves to each request's 12 options of least full-satisfaction demand plus its two
best home options. The random choices use a fixed seed, so \satr{} is deterministic. \satr{}-Sub($\sigma$) runs
\satr{}-0 and, only if its SI is below $\sigma$, \satr{}-H; we use $\sigma=0.9$. Algorithm~\ref{alg:satr} summarises
the method; \supp{S6} gives the full pseudocode.

\begin{algorithm}[t]
\caption{\satr{} (summary)}\label{alg:satr}
\small
\begin{algorithmic}[1]
\Require hosts, affected requests $\cA$ with options, incumbents, variant, $\sigma$
\Ensure assignment $A:\cA\to\cK\cup\{\text{drop}\}$; CPU by \eqref{eq:wf}
\If{variant $=$ \pol{Sub}}
  \State $A_0\gets\satr(\pol{0})$; \textbf{if} $\SI(A_0)\ge\sigma$ \textbf{return} $A_0$; \textbf{else return} $\satr(\pol{H})$
\EndIf
\State reserve incumbent CPU ($c^0_q$ hard, $c^\sharp_q$ otherwise) and bandwidth
\For{$s\in(1,0.75,0.5,0.25,0)$ \textbf{and} each stage of the variant}
  \For{unplaced $r$ by ($-w_r$, \#options reaching $s$, $\max_k(a_{rk}-b_rs)$)}
    \State place $r$ on the fitting option of least $d_{rk}(s)$+overhead, else on the shortest displacement chain
           ($\le L$ hosts) of least added CPU
  \EndFor
\EndFor
\State $A\gets$ local search on the exact key (insert, relocate, replace, ejection)
\For{$i=1,\dots,R$}
  \State kick 3 random recovered requests of the best $A^\ast$; local search; keep if the key improves
\EndFor
\State \Return $A^\ast$
\end{algorithmic}
\end{algorithm}

\emph{Guarantees.} \satr{} carries one optimality guarantee and a polynomial running time; the proofs are in \supp{S6}.

\begin{proposition}\label{prop:satr-slot}
If all feasible request--option pairs have the same demand at the top target, there are no link constraints or cold
starts, the ladder is $\{1\}$ and chains may span all hosts ($L\ge|\cN|$), the construction of \satr{}-J recovers a
maximum-weight set of requests, as the greedy algorithm on a transversal matroid~\cite{edmonds1965transversals,edmonds1971greedy}.
\end{proposition}

\begin{theorem}\label{thm:satr-poly}
Let $K$ bound the options of an affected request, $m\ge2$ the requests that can be on one host, and let every path cross
$O(1)$ capacitated links. With the ladder, $L=3$, the pass cap, $R$, the kick size and the candidate lists fixed,
\satr{} runs in $O\bigl(|\cE|+|\cN|\,m\log m+|\cA|\log|\cA|+|\cA|\,m^2K^3\log(mK)\bigr)$ time.
\end{theorem}

The two statements hold for different chain lengths: with $L\ge|\cN|$ the chain search can grow exponentially in
$|\cN|$, and the polynomial bound is for fixed $L$. By contrast, exact branch and bound over the
$B=|\cA|K+|\cN||\cJ|$ binaries of \eqref{eq:misocp}, with an interior-point solver~\cite{nesterov1994ipm} at each node, needs
$O\bigl(2^B(B+|\cI|+|\cE|)^{3.5}\log(1/\eta)\bigr)$ time in the worst case for accuracy $\eta$, and by
Theorem~\ref{thm:hard} no exact method is polynomial unless P\,=\,NP. Apart from the slot model, \satr{} has no
worst-case guarantee, so we measure it against the exact optimum and certified bounds.

\subsection{Baselines}\label{sec:satr-base}
Every baseline also receives the water-filling CPU split. The VNE-style baselines treat a VNF as having a fixed
flavour: they choose hosts as if each request is redeployed with its pre-failure CPU $c^0_r$, and consider only options
where $c^0_r$ fits and meets the deadline, so they never miss a deadline on a request they recover. \pol{NoRec} drops
every affected request; \pol{SameSub} is \satr{}-0, the best home-only recovery; \pol{Fcfs} applies the home-first rule
request by request in arrival order with first fit; \pol{Nearest}, after Jia et al.~\cite{jia2025sagin}, runs deferred
acceptance~\cite{gale1962} with requests proposing in increasing latency; \pol{RouteOnly}, after Guo et
al.~\cite{guo2023fasrp}, maximises the number of protected requests under link capacity and ignores compute
contention; \pol{Sast}, after SAST-VNE~\cite{minardi2025sastvne}, re-maps high-priority requests by shortest path and
the rest by the relaxed load-balancing program; \pol{Lpr+Ls} rounds the linear relaxation of an outer-approximation
model and adds \satr{}'s local search; and \pol{Opt} solves \eqref{eq:misocp} with the same lexicographic stages in
Gurobi~\cite{gurobi}. The adaptations keep each source's decision rule and change only what multi-orbit recovery
requires.

\section{Evaluation Setup}\label{sec:setup}

\emph{Constellations and sites.} Latencies come from orbital geometry, not from latency tables. The LEO sub-slice is a
Walker-delta shell~\cite{walker1984} $53^\circ{:}50/5/1$ at 1,200\,km with four ISLs per satellite (altitude and size as in Guo et
al.~\cite{guo2023fasrp}), with slant ranges as in TR~38.811~\cite{tr38811}, the MEO sub-slice an equatorial ring of 12 satellites at 8,062\,km (the O3b orbit), and the
GEO sub-slice three slots at $64^\circ$E, $105^\circ$E and $150^\circ$E; the elevation mask is $10^\circ$. Six real
teleport sites host the gateways: Warkworth (New Zealand), Dubbo and Hume (Australia), Aflenz (Austria), Raisting
(Germany) and Bengaluru (India). Each site hosts one data centre per sub-slice (2.0 CPU each), so a site failure removes
capacity from all three orbits, and every satellite carries an on-board host (0.25 CPU on LEO, 0.5 on MEO and GEO): 18
ground hosts with 36 CPU and 65 on-board hosts with 20 CPU. A host is warm for each of three VNF types with probability
0.6; a cold start costs 0.05 CPU and 30\,ms.

\emph{Paths and options.} From each user region the simulator takes the path of least propagation distance to each
host: over LEO ISLs to a LEO ground host, a bent pipe through one satellite to a MEO or GEO ground host, and directly
(or over at most two ISLs on LEO) to an on-board host. Latency follows \eqref{eq:latency} with round trips, 1\,ms per
satellite and 5\,ms for the input transfer; feeder links offer 500\,Mbit/s to the slice. Each affected request is
offered every available host its user can reach: 38.6 options on average, 12.7 of them at home.

\emph{Industrial services.} Requests originate from seven user regions (Delhi, Mumbai, Singapore, Perth, Sydney,
Auckland and Vienna), which stand for clusters of industrial sites served by the slice. Each request draws a
pre-failure CPU rate $c^0\in[0.1,0.5]$, a priority $w\in\{1,2,3\}$, a bandwidth in $[5,30]$\,Mbit/s and a deadline
factor $\Tmax/T^0\in[1.4,3]$, with $\varepsilon=0.1$. Two classes, half of the arrivals each, stand for the two kinds of
industrial function the slice carries: \emph{sub-second} functions such as supervisory control and alarm handling
($T^0\in[0.15,0.4]$\,s; homes 60\% LEO, 40\% MEO) and \emph{second-scale} functions such as condition monitoring and
predictive-maintenance analytics ($T^0\in[1,5]$\,s; homes 30\% LEO, 30\% MEO, 40\% GEO). The classes and capacities are
synthetic, so we report results against load, failure size and deadline regime. A home-orbit greedy places requests
until the offered CPU reaches a target share (the \emph{load}, default 80\%) of the CPU reachable from the users at that
epoch, which gives about 152 requests; the workload follows as $W=c^0(T^0-D^0)$.

\emph{Failures and link quality.} F1 removes $k\in\{1,2,3\}$ random sites (17.7 affected requests for $k=1$), F3 all
sites within 1,500\,km of a centre (always two neighbouring sites), and F2 one satellite that carries traffic, with
paths recomputed around it. Incumbents are under reclaim protection unless stated. Link quality is evaluated, never
optimised: for each service we compute the Ka-band service-downlink C/N with the Set-1 parameters of 3GPP
TR~38.821~\cite{tr38821} (clear sky; MEO's EIRP density scaled with altitude squared) and report the uncoded QPSK BER.
Ten automated checks validate the simulator, among them that the link budget reproduces the C/N of TR~38.821 within
0.063\,dB and that one-way propagation lies within the targets of TS~22.261~\cite{ts22261} (\supp{S7}).

\emph{Method.} A scenario is one seed: an epoch drawn over one day, a placement and a failure. Every policy runs on the
same 100 scenarios per setting, so all comparisons are paired. We report mean SI with bootstrap 95\% confidence
intervals~\cite{efron1993bootstrap} and compare each policy with \satr{}-Sub(0.9) by a two-sided Wilcoxon signed-rank test~\cite{wilcoxon1945}; ``significant''
means $p<10^{-3}$. \pol{Opt} (Gurobi 13.0.3) runs on a subset of seeds with a time limit per lexicographic stage; when a
stage stops early, its best bound still certifies a gap. All runs used one laptop (Intel Core i3-1215U), and \satr{} is
an uncompiled Python prototype.

\section{Results}\label{sec:results}

Unless stated otherwise, a setting has 100 matched scenarios with one site failure (F1) at 80\% load under reclaim
protection.

\subsection{Recovery policies after a site failure}\label{sec:r-e5}

\begin{table}[t]
\centering
\caption{Policies after one site failure: mean SI (100 scenarios; no 95\% CI half-width exceeds 0.03), share of
affected requests recovered, share of recovered requests placed in another orbit, time per scenario, and gap to
\pol{Opt} on the 30 scenarios where it was computed (every stage optimal)}\label{tab:e5}
\footnotesize
\setlength{\tabcolsep}{3.5pt}
\begin{tabular}{@{}lrrrrr@{}}
\toprule
Policy & SI & recovered & cross-orbit & time (s) & gap mean / max\\
\midrule
\satr{}-J        & 0.949 & 0.99 & 0.70 & 2.73  & 0.0008 / 0.005\\
\pol{Lpr+Ls}     & 0.948 & 0.99 & 0.70 & 2.50  & 0.0037 / 0.049\\
\satr{}-Sub(0.9) & 0.933 & 0.99 & 0.27 & 2.22  & 0.027 / 0.080\\
\pol{SameSub}    & 0.865 & 0.95 & 0.00 & 0.49  & 0.083 / 0.204\\
\pol{Nearest}    & 0.669 & 0.65 & 0.71 & 0.005 & 0.296 / 0.573\\
\pol{Fcfs}       & 0.645 & 0.67 & 0.36 & 0.004 & 0.310 / 0.575\\
\pol{Sast}       & 0.564 & 0.52 & 0.65 & 0.014 & 0.398 / 0.629\\
\pol{RouteOnly}  & 0.047 & 0.04 & 0.33 & 0.012 & 0.906 / 0.992\\
\midrule
\pol{Opt} (30 seeds) & 0.958 & 0.99 & 0.71 & 5.76 & --\\
\bottomrule
\end{tabular}
\end{table}

A failed site affects 17.7 of about 152 requests. Table~\ref{tab:e5} shows four results. (i) \emph{\satr{} is
near-optimal}: \satr{}-J is 0.0008 SI below the exact optimum on average, at most 0.005, and matches it on 17 of 30
scenarios. (ii) \emph{Home-first recovery has a small, bounded price}: \satr{}-Sub keeps 73\% of recovered requests in
their home sub-slice (\satr{}-J: 30\%) for 0.016 SI, and its gap to \pol{Opt} (at most 0.080) stays within the
$1-\sigma=0.1$ of Proposition~\ref{prop:tiering}. (iii) \emph{Cross-orbit escalation is worth 0.07 SI} over the best
home-only recovery, and every escalating \satr{} variant recovers 99\% of the affected requests. (iv) \emph{Fixed-demand
recovery loses 0.26--0.89 SI}: the VNE-style baselines cannot trade CPU for latency (Proposition~\ref{prop:curve}) and
recover only 52--67\% of the affected requests; \pol{RouteOnly}, which ignores compute contention, sends almost every
request to the nearest host, which is already full. All differences to \satr{}-Sub are significant ($p<10^{-6}$).

\subsection{Certified optimality gaps at larger failures}\label{sec:r-x1}

With two or three failed sites Gurobi often stops at its time limit (120\,s per stage), but its best bound still
certifies how far a policy can be from the optimum. Table~\ref{tab:x1} shows that \satr{}-J's certified gap grows with
the failure but stays small: 0.008 on average with two sites and 0.014 with three (about 1.7\% of the optimum), at
most 0.028 in any scenario. Where Gurobi stops, its own remaining gap is at most 0.005, so the certificates are tight.
From two sites on, the home-first variant is within 0.006 of \satr{}-J, because the home-only stage rarely reaches
$\sigma$, while same-sub-slice recovery is 0.2--0.25 below the optimum.

\begin{table}[t]
\centering
\caption{Certified gap to the optimum (Gurobi's SI bound minus the policy's SI; mean / max). ``Proved'': scenarios
whose SI stage Gurobi proved optimal}\label{tab:x1}
\footnotesize
\setlength{\tabcolsep}{3.5pt}
\begin{tabular}{@{}lrrlll@{}}
\toprule
Failure & affected & proved & \satr{}-J & \satr{}-Sub & \pol{SameSub}\\
\midrule
F1, 1 site  & 17.5 & 30/30 & .0008 / .005 & .027 / .080 & .083 / .204\\
F1, 2 sites & 33.9 & 10/10 & .008 / .028  & .014 / .036 & .196 / .243\\
F1, 3 sites & 51.4 & 7/10  & .014 / .025  & .015 / .023 & .237 / .321\\
F3, 2 sites & 35.9 & 7/10  & .008 / .015  & .012 / .026 & .249 / .588\\
\bottomrule
\end{tabular}
\end{table}

\subsection{Failure severity, load and deadline regime}\label{sec:r-stress}

\begin{figure*}[t]
\centering
\includegraphics[width=0.79\textwidth]{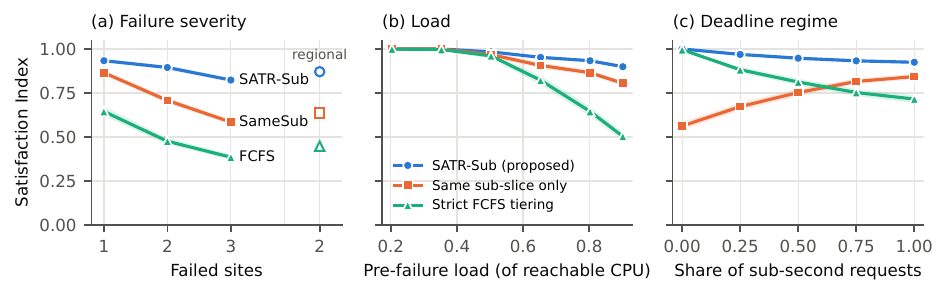}
\caption{SI under stress (mean, 95\% CI; 100 matched scenarios per point, 69--99 at loads $\le$50\%). (a)~One to three
failed sites, and a regional outage of two neighbouring sites (F3, hollow). (b)~Pre-failure load. (c)~Share of
sub-second requests, with requests, CPU rates and LEO/MEO homes fixed per epoch.}\label{fig:stress}
\end{figure*}

Fig.~\ref{fig:stress} varies one factor at a time. (a)~\emph{Escalation matters more as failures grow}: its gain over
same-sub-slice recovery is 0.07, 0.19 and 0.24 SI for one, two and three failed sites, while \pol{Fcfs} falls from
0.65 to 0.39. A regional outage is harder than two random site failures with as many affected requests: same-sub-slice
recovery reaches 0.64 against 0.71, because the neighbouring site that would absorb the load is down too, while
\satr{}-Sub keeps 0.87. (b)~\emph{The gain of escalation rises with load}, from 0.015 at 50\% to 0.094 at 90\%, and
\pol{Fcfs} collapses to 0.50 at 90\%. We had expected the gain to peak at an intermediate load; up to 90\% it does not,
since a peak needs the other sub-slices to saturate too. (c)~\emph{The deadline regime decides where escalation helps}.
With identical requests and only $T^0$ varied, recovery of second-scale functions is a pure capacity problem: every
escalating policy recovers fully, and \pol{Fcfs} trails \satr{}-Sub by only 0.004. As the sub-second share grows to
100\%, the escalation gain falls from 0.44 to 0.08 and \pol{Fcfs} trails by 0.21. Proposition~\ref{prop:curve} explains
both trends: a sub-second function cannot move to a slower orbit cheaply, because its inflation grows quickly with the
latency share of its deadline. The price of literal tiering therefore depends on the deadline regime, not only on how
heterogeneous deadlines are.

\subsection{Protection modes and robustness}\label{sec:r-x3}

Table~\ref{tab:x3} changes one setting at a time. In all nine settings the ranking is the same, with \satr{}-J within
0.004 SI of \pol{Opt} on average and 0.029 at worst. \emph{What incumbents may lend matters most}: under hard protection
they lend nothing, same-sub-slice recovery collapses from 0.865 to 0.489, and escalation is worth 0.33 SI; under degrade
protection home recovery alone reaches 0.934. \emph{The tolerance is a capacity lever}: at 5\% every policy loses, at
20\% even same-sub-slice recovery reaches 0.993, because the tolerance both widens each band and lets reclaim free more
incumbent CPU. Counting one-way instead of round-trip latency lowers every policy's SI and raises the escalation gain
to 0.115. A 550\,km LEO shell and the exact shell of Guo et al.~\cite{guo2023fasrp} ($37.4^\circ$, phasing 0) keep the
ranking and move \satr{} by at most 0.008 SI, and a 1\,s cold start changes \satr{}-Sub by less than 0.001.

\begin{table}[t]
\centering
\caption{Robustness: mean SI over 100 scenarios (\pol{Opt}: over its 20) and gap of \satr{}-J to \pol{Opt} on those 20
(mean / max)}\label{tab:x3}
\footnotesize
\setlength{\tabcolsep}{2.5pt}
\begin{tabular}{@{}lrrrrrl@{}}
\toprule
Setting & Sub & J & \pol{SameSub} & \pol{Fcfs} & \pol{Opt} & gap J\\
\midrule
hard & 0.822 & 0.821 & 0.489 & 0.380 & 0.821 & .003 / .029\\
reclaim (default) & 0.933 & 0.949 & 0.865 & 0.645 & 0.956 & .001 / .003\\
degrade & 0.946 & 0.973 & 0.934 & 0.648 & 0.975 & .001 / .016\\
LEO 550\,km & 0.940 & 0.957 & 0.874 & 0.616 & 0.969 & .002 / .019\\
LEO $37.4^\circ$, phasing 0 & 0.931 & 0.946 & 0.864 & 0.629 & 0.953 & .004 / .018\\
one-way latency & 0.890 & 0.894 & 0.775 & 0.541 & 0.894 & .002 / .012\\
$\varepsilon=0.05$ & 0.854 & 0.855 & 0.694 & 0.445 & 0.861 & .002 / .018\\
$\varepsilon=0.2$ & 0.994 & 0.999 & 0.993 & 0.924 & 1.000 & .000 / .000\\
cold start 1\,s & 0.933 & 0.948 & 0.863 & 0.643 & 0.956 & .001 / .003\\
\bottomrule
\end{tabular}
\end{table}

\subsection{Satellite failures}\label{sec:r-x5}

A satellite failure (F2) removes at most one small on-board host, and most affected requests were only routed through
the satellite, so \satr{} recovers almost everything (SI 0.994--0.999) and \satr{}-J matches \pol{Opt} on all 60
scenarios where it was computed. A GEO satellite is the exception for same-sub-slice recovery: with three GEO slots,
losing one leaves 28\% of the affected requests without any home option, and same-sub-slice recovery reaches only
0.749 while \satr{}-Sub keeps 0.998. For an industrial operator this makes GEO-homed functions the ones that most need
cross-orbit backup.

\subsection{Throughput, BER and sub-slice load over a load trace}\label{sec:r-e14}

\begin{figure*}[t]
\centering
\includegraphics[width=0.79\textwidth]{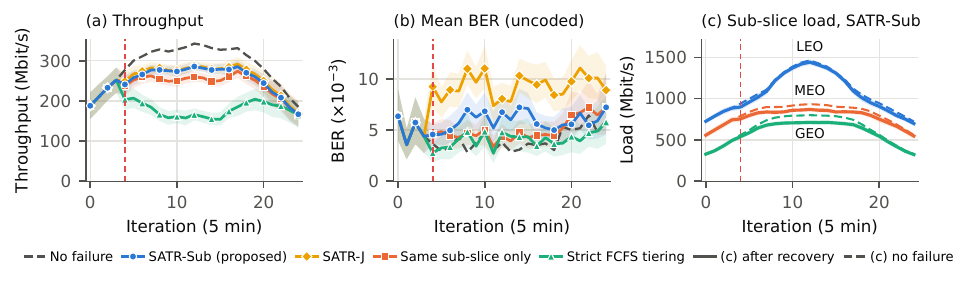}
\caption{Load trace (95\% CI, 30 runs): 25 snapshots 5\,min apart, load $0.5\to0.9\to0.5$, one site fails at
iteration~4 (dashed red). (a)~Throughput and (b)~mean uncoded BER of the failed site's services. (c)~Processed data per
second per sub-slice under \satr{}-Sub, after recovery (solid) and with no failure (dashed).}\label{fig:e14}
\end{figure*}

SI scores each service against its deadline; an operator also sees carried traffic and link quality. In 30 runs of 25
snapshots 5\,min apart, the offered load rises from 50\% to 90\% and falls back, and one site fails at snapshot~4.
Service $r$ delivers $\beta_rT^0_r/T_r$\,Mbit/s, its pre-failure rate scaled by its job speed. After the failure
(Fig.~\ref{fig:e14}), the \satr{} variants keep 85.5--86.9\% of the failed site's throughput, against 80.5\% for
same-sub-slice recovery and 58.4\% for \pol{Fcfs}; they serve 99\% of the services, so their shortfall is slowdown, not
drops. The whole slice keeps 95--96\% (88.6\% without recovery); part of the loss falls on incumbents, which reclaim
runs at the edge of their band. Under \satr{}-Sub the LEO sub-slice stays near its no-failure load (97.5\%) by hosting
moved services, although it lost its data centre at the failed site too, while MEO and GEO fall to 94\% and 93\%.

Recovery ignores link quality, and it shows: the mean uncoded BER of the moved services rises from $4.0\times10^{-3}$
before the failure to $5.9\times10^{-3}$ under \satr{}-Sub and $9.3\times10^{-3}$ under \satr{}-J. Cross-orbit recovery
moves GEO-homed, second-scale functions onto LEO hosts, and under \satr{}-Sub their new LEO links have a mean elevation
of $28.9^\circ$, against $41.5^\circ$ for their GEO links before the failure, so their C/N is lower.

\emph{A link-quality-aware option filter.} The simplest remedy leaves the model unchanged and removes, before recovery,
every option whose service-link C/N is below a floor. A 6\,dB floor (BER $2.3\times10^{-2}$ on that link) cuts the
moved services' mean BER under \satr{}-Sub to $2.0\times10^{-3}$, half its pre-failure value, for 0.003 SI and 0.3
points of throughput on average, neither significant; under \satr{}-J it cuts the BER from $9.3\times10^{-3}$ to
$3.0\times10^{-3}$ for 0.007 SI. Each further dB roughly halves the BER again for 0.003--0.012 SI. Floors relative to
each request's own pre-failure C/N are the wrong design: at 0\,dB they cost 0.09--0.10 SI, because they remove most
cross-orbit options of GEO-homed functions, exactly where escalation helps most.

\subsection{Ablation and runtime}\label{sec:r-x2}

Switching off one component of \satr{}-J at a time (\supp{S9}) shows that the improvement phase carries the mean:
construction alone reaches 0.923, and without ejection moves the mean falls by 0.013. The ladder, the chains and the
order change the final mean by at most 0.0014 but bound the worst case: without the ladder the worst gap to the optimum
rises from 0.005 to 0.064, and with arrival order to 0.028. The target $\sigma$ is the operator's lever between SI and
home share: from $\sigma=0.8$ to 1, the mean SI of \satr{}-Sub rises from 0.891 to 0.948 and its home share falls from
92\% to 63\%.

Run alone on one scenario, \satr{}-J needs 2.7\,s with one failed site (Gurobi 5.8\,s on average), 3.1\,s with two
(Gurobi 40\,s) and 12.8\,s with three, where Gurobi stops at its limits after 361\,s; solved alone with eight threads,
Gurobi proves the three-site optimum after 623\,s, and \satr{}-J is 0.0104 SI below it. Recovery is a control-plane
decision taken once per failure event; the deadlines bound the recovered services' service times, not the decision
time. The advantage of \satr{} is not a constant-factor speed-up of a Python prototype but a polynomial bound
(Theorem~\ref{thm:satr-poly}) against an exponential worst case, with solutions provably within 0.03 SI of the optimum
in every scenario we certified.

\section{Discussion}\label{sec:discussion}

\emph{Implications for industrial operators.} Recovery across orbits is a CPU problem as much as a routing one: a
slower orbit can host a function only by spending more CPU, at a rate set by Proposition~\ref{prop:curve}, so recovery
schemes that keep each function's old CPU lose 0.26--0.89 SI. The home-first rule is safe when applied at sub-slice
level, where it costs at most $1-\sigma$ for exact solves and 0.016 SI in practice, and harmful when applied request by
request. Three operator levers emerge: the escalation target $\sigma$ trades SI for keeping functions in their home
orbit; the incumbent-protection mode and the tolerance decide how much the home sub-slice can absorb; and a C/N floor
keeps cross-orbit recovery from degrading link quality. Correlated failures, such as a regional outage, and the loss
of a GEO satellite are the cases that most need cross-orbit backup.

\emph{Limitations.} Capacities, CPU rates, weights and service classes are synthetic, so results transfer as trends
against load, failure size and deadline regime rather than as absolute numbers. Placement is atomic: if work could be
split across hosts, the function of Example~\ref{ex:geo} could use all three remnants and finish in about 5.3\,s instead
of 7.95\,s. Whole service function chains with a shared latency budget, multiple paths per host and bandwidth adaptation
are not modelled, the link budget is clear-sky and the BER uncoded, the baselines are our adaptations of the published
decision rules, and all runtimes come from a Python prototype on one laptop. \satr{}'s restart budget and candidate
lists were tuned on random instances; the multi-site, robustness and satellite-failure comparisons with \pol{Opt} were
not used for tuning and serve as independent checks.

\section{Conclusion}\label{sec:conclusion}

We formulated satisfaction-preserving cross-orbital recovery of industrial functions in a multi-orbit 6G slice as a
lexicographic MISOCP scored by a baseline-relative Satisfaction Index, proved its structure, and gave a polynomial-time
algorithm, \satr{}, that comes within 0.001 SI of the optimum on average after one site failure and provably within
about 0.01 on average after two or three, while its home-first variant keeps most recoveries at home for a small price.
Satellites run on batteries in eclipse, and on-demand VNFs cost bandwidth, computation and energy. We therefore plan
intelligent VNF selection with pre-sensing and resource pre-emption, which anticipates predictable high-priority
industrial demand and engages only the VNFs needed ahead of time, building on integrated sensing and communication, one
of the usage scenarios of IMT-2030~\cite{itur2160}. Longer term, the sub-slice controllers can become cooperating agents
under multi-agent reinforcement learning that optimise their sub-slices locally and lend spare capacity to a sub-slice
in need without violating their own quality of service.

\section*{Acknowledgment}

This work was supported by the National Science Foundation (NSF) under the award number 2401928.

\bibliographystyle{IEEEtran}
\bibliography{refs}

\begin{thebibliography}{10}
\providecommand{\url}[1]{#1}
\csname url@samestyle\endcsname
\providecommand{\newblock}{\relax}
\providecommand{\bibinfo}[2]{#2}
\providecommand{\BIBentrySTDinterwordspacing}{\spaceskip=0pt\relax}
\providecommand{\BIBentryALTinterwordstretchfactor}{4}
\providecommand{\BIBentryALTinterwordspacing}{\spaceskip=\fontdimen2\font plus
\BIBentryALTinterwordstretchfactor\fontdimen3\font minus
  \fontdimen4\font\relax}
\providecommand{\BIBforeignlanguage}[2]{{%
\expandafter\ifx\csname l@#1\endcsname\relax
\typeout{** WARNING: IEEEtran.bst: No hyphenation pattern has been}%
\typeout{** loaded for the language `#1'. Using the pattern for}%
\typeout{** the default language instead.}%
\else
\language=\csname l@#1\endcsname
\fi
#2}}
\providecommand{\BIBdecl}{\relax}
\BIBdecl

\bibitem{centenaro2021satiot}
M.~Centenaro, C.~E. Costa, F.~Granelli, C.~Sacchi, and L.~Vangelista, ``A
  survey on technologies, standards and open challenges in satellite {IoT},''
  \emph{IEEE Communications Surveys \& Tutorials}, vol.~23, no.~3, pp.
  1693--1720, 2021.

\bibitem{itur2160}
{ITU-R}, ``{IMT} vision -- framework and overall objectives of the future
  development of {IMT} for 2030 and beyond,'' International Telecommunication
  Union, Recommendation ITU-R M.2160-0, Nov. 2023.

\bibitem{3gppntn}
{3GPP}, ``Non-terrestrial networks ({NTN}) overview,''
  \url{https://www.3gpp.org/technologies/ntn-overview}, accessed Oct. 2026.

\bibitem{ts22104}
{3GPP}, ``Service requirements for cyber-physical control applications in
  vertical domains,'' 3rd Generation Partnership Project, Technical
  Specification TS 22.104, 2024, {V18.4.0, Release 18}.

\bibitem{ts22261}
{3GPP}, ``Service requirements for the {5G} system,'' 3rd Generation
  Partnership Project, Technical Specification TS 22.261, 2025, {Release 19}.

\bibitem{gf2027}
S.~Mukherjee, D.~Basu, P.~Chatterjee, U.~Ghosh, and R.~Datta, ``Cross-orbital
  network sub-slicing for {QoS}-aware {6G} non-terrestrial networks,'' in
  \emph{Proc. COMSNETS 2027 Graduate Forum}, Bengaluru, India, Jan. 2027,
  accepted for publication.

\bibitem{minardi2025sastvne}
M.~Minardi, Y.~Drif, T.~X. Vu, and S.~Chatzinotas, ``{SAST-VNE}: A flexible
  framework for network slicing in {6G} integrated satellite-terrestrial
  networks,'' \emph{IEEE Journal on Selected Areas in Communications}, vol.~43,
  no.~1, pp. 234--244, 2025.

\bibitem{dazhi2024ntnslicing}
M.~Dazhi, H.~Al-Hraishawi, B.~Shankar, S.~Chatzinotas, and J.~Grotz, ``Joint
  {NTN} slicing and admission control for infrastructure-as-a-service: A deep
  learning aided multi-objective optimization,'' \emph{IEEE Transactions on
  Cognitive Communications and Networking}, 2024.

\bibitem{guo2023fasrp}
X.~Guo, J.~Wang, Z.~Zhang, and L.~Ma, ``Failure-aware service request
  protection in {LEO} satellite constellation networks,'' in \emph{Proc.
  International Conference on Networking and Network Applications (NaNA)},
  2023, pp. 221--225.

\bibitem{zhang2023gbr}
Z.~Zhang, K.~Zhao, W.~Li, and Y.~Fang, ``Fast recovery from multiple link
  failures in {LEO} satellite networks,'' in \emph{Proc. IEEE International
  Symposium on Personal, Indoor and Mobile Radio Communications (PIMRC)}, 2023.

\bibitem{jia2025sagin}
Z.~Jia, Y.~Cao, L.~He, G.~Li, F.~Zhou, Q.~Wu, and Z.~Han, ``{NFV}-enabled
  service recovery in space-air-ground integrated networks: A matching game
  based approach,'' arXiv:2502.02141, 2025.

\bibitem{rahman2013svne}
M.~R. Rahman and R.~Boutaba, ``{SVNE}: Survivable virtual network embedding
  algorithms for network virtualization,'' \emph{IEEE Transactions on Network
  and Service Management}, vol.~10, no.~2, 2013.

\bibitem{shahriar2018jsac}
N.~Shahriar, S.~R. Chowdhury, R.~Ahmed, A.~Khan, S.~Fathi, R.~Boutaba,
  J.~Mitra, and L.~Liu, ``Virtual network survivability through joint spare
  capacity allocation and embedding,'' \emph{IEEE Journal on Selected Areas in
  Communications}, vol.~36, no.~3, 2018.

\bibitem{fiedler2010iqx}
M.~Fiedler, T.~Hossfeld, and P.~Tran-Gia, ``A generic quantitative relationship
  between quality of experience and quality of service,'' \emph{IEEE Network},
  vol.~24, no.~2, pp. 36--41, 2010.

\bibitem{lobo1998socp}
M.~S. Lobo, L.~Vandenberghe, S.~Boyd, and H.~Lebret, ``Applications of
  second-order cone programming,'' \emph{Linear Algebra and its Applications},
  vol. 284, pp. 193--228, 1998.

\bibitem{boyd2004convex}
S.~Boyd and L.~Vandenberghe, \emph{Convex Optimization}.\hskip 1em plus 0.5em
  minus 0.4em\relax Cambridge University Press, 2004.

\bibitem{ceria1999disjunctive}
S.~Ceria and J.~Soares, ``Convex programming for disjunctive convex
  optimization,'' \emph{Mathematical Programming}, vol.~86, no.~3, pp.
  595--614, 1999.

\bibitem{gunluk2010perspective}
O.~G{\"u}nl{\"u}k and J.~Linderoth, ``Perspective reformulations of mixed
  integer nonlinear programs with indicator variables,'' \emph{Mathematical
  Programming}, vol. 124, no. 1--2, pp. 183--205, 2010.

\bibitem{garey1979}
M.~R. Garey and D.~S. Johnson, \emph{Computers and Intractability: A Guide to
  the Theory of {NP}-Completeness}.\hskip 1em plus 0.5em minus 0.4em\relax W.
  H. Freeman, 1979.

\bibitem{chekuri2005mkp}
C.~Chekuri and S.~Khanna, ``A polynomial time approximation scheme for the
  multiple knapsack problem,'' \emph{SIAM Journal on Computing}, vol.~35,
  no.~3, pp. 713--728, 2005.

\bibitem{ahuja1993flows}
R.~K. Ahuja, T.~L. Magnanti, and J.~B. Orlin, \emph{Network Flows: Theory,
  Algorithms, and Applications}.\hskip 1em plus 0.5em minus 0.4em\relax
  Prentice Hall, 1993.

\bibitem{schrijver2003}
A.~Schrijver, \emph{Combinatorial Optimization: Polyhedra and
  Efficiency}.\hskip 1em plus 0.5em minus 0.4em\relax Springer, 2003.

\bibitem{mladenovic1997vns}
N.~Mladenovi{\'c} and P.~Hansen, ``Variable neighborhood search,''
  \emph{Computers \& Operations Research}, vol.~24, no.~11, pp. 1097--1100,
  1997.

\bibitem{lourenco2003ils}
H.~R. Louren{\c{c}}o, O.~C. Martin, and T.~St{\"u}tzle, ``Iterated local
  search,'' in \emph{Handbook of Metaheuristics}, F.~Glover and G.~A.
  Kochenberger, Eds.\hskip 1em plus 0.5em minus 0.4em\relax Kluwer, 2003, pp.
  320--353.

\bibitem{edmonds1965transversals}
J.~Edmonds and D.~R. Fulkerson, ``Transversals and matroid partition,''
  \emph{Journal of Research of the National Bureau of Standards}, vol. 69B, pp.
  147--153, 1965.

\bibitem{edmonds1971greedy}
J.~Edmonds, ``Matroids and the greedy algorithm,'' \emph{Mathematical
  Programming}, vol.~1, pp. 127--136, 1971.

\bibitem{nesterov1994ipm}
Y.~Nesterov and A.~Nemirovskii, \emph{Interior-Point Polynomial Algorithms in
  Convex Programming}.\hskip 1em plus 0.5em minus 0.4em\relax Philadelphia:
  SIAM, 1994.

\bibitem{gale1962}
D.~Gale and L.~S. Shapley, ``College admissions and the stability of
  marriage,'' \emph{The American Mathematical Monthly}, vol.~69, no.~1, pp.
  9--15, 1962.

\bibitem{gurobi}
{Gurobi Optimization, LLC}, ``Gurobi optimizer reference manual,''
  https://www.gurobi.com/documentation/, accessed Oct. 2026.

\bibitem{walker1984}
J.~G. Walker, ``Satellite constellations,'' \emph{Journal of the British
  Interplanetary Society}, vol.~37, pp. 559--571, 1984.

\bibitem{tr38811}
{3GPP}, ``Study on new radio ({NR}) to support non-terrestrial networks,'' 3rd
  Generation Partnership Project, Technical Report TR 38.811, Sep. 2020,
  {V15.4.0, Release 15}.

\bibitem{tr38821}
{3GPP}, ``Solutions for {NR} to support non-terrestrial networks ({NTN}),'' 3rd
  Generation Partnership Project, Technical Report TR 38.821, May 2021,
  {V16.1.0, Release 16}.

\bibitem{efron1993bootstrap}
B.~Efron and R.~J. Tibshirani, \emph{An Introduction to the Bootstrap}.\hskip
  1em plus 0.5em minus 0.4em\relax Chapman \& Hall, 1993.

\bibitem{wilcoxon1945}
F.~Wilcoxon, ``Individual comparisons by ranking methods,'' \emph{Biometrics
  Bulletin}, vol.~1, no.~6, pp. 80--83, 1945.

\end{thebibliography}

\ifblind\else
\begin{IEEEbiographynophoto}{Deborsi Basu}
(Member, IEEE) [Biography to be provided.]
\end{IEEEbiographynophoto}
\begin{IEEEbiographynophoto}{Sumit Mukherjee}
[Biography to be provided.]
\end{IEEEbiographynophoto}
\begin{IEEEbiographynophoto}{Pushpita Chatterjee}
(Senior Member, IEEE) [Biography to be provided.]
\end{IEEEbiographynophoto}
\begin{IEEEbiographynophoto}{Uttam Ghosh}
(Senior Member, IEEE) [Biography to be provided.]
\end{IEEEbiographynophoto}
\begin{IEEEbiographynophoto}{Raja Datta}
(Senior Member, IEEE) [Biography to be provided.]
\end{IEEEbiographynophoto}
\fi

\clearpage
\ClearShipoutPictureBG


\section*{Supplementary material}

# S1 About this supplement

This document accompanies the article. It gives the complete development behind it: a short background primer (Section S2), the full model and problem (Sections S3 and S4), every proof (Section S5), the algorithms with full pseudocode and complexity proofs (Section S6), the simulator and its validation (Section S7), the evaluation method (Section S8), all experiments with additional tables and figures (Section S9), a discussion of limitations (Section S10), and appendices with the notation, the numerical checks, every parameter and a map from each claim to the code that produces it. Its numbering is prefixed with S; Table S1 says where each statement of the article is proved or reported. The experiments are labelled as follows: E5 (policies), E1 (failure severity), E2 (load), E4 and E4b (deadline regime), E14 (load trace), X1 (certified gaps), X2 (ablation), X3 (protection modes and robustness), X4 (link-quality-aware option filter) and X5 (satellite failures). The article frames the services as industrial functions; the model and the results do not depend on that framing.

Table S1: Where the statements of the article are proved or reported in this supplement.

| Article | Statement | Supplement |
| --- | --- | --- |
| Definition 1 | satisfaction and Satisfaction Index; range of SI | Definitions S3.1 and S3.2, Lemma S3.3 |
| Eq. (5) | lexicographic MISOCP | Section S4.2 |
| Proposition 1 | CPU–satisfaction curve, inflation; GEO relays | Proposition S5.1, Corollary S5.2, Fig. S1 |
| Proposition 2 | optimal CPU split (water-filling), closed form | Proposition S5.3, Lemma S5.4 |
| Proposition 3 | MISOCP exact, relaxation tightest | Proposition S5.5 |
| Theorem 1 | strong NP-completeness, no FPTAS | Theorem S5.6 |
| Slot model | polynomial; NP-hard with one link | Theorem S5.9 |
| Proposition 4 | price of tiering: $1-\sigma$; factor $\frac{1}{2}$, tight; weighted loss | Proposition S5.8, Proposition S5.10 |
| Theorem 2 | tightest first under nested feasibility | Theorem S5.11 |
| Algorithm 1 | SATR, full pseudocode | Algorithms S1 to S4 |
| Proposition 5 | SATR optimal in the slot model | Proposition S6.1 |
| Theorem 3 | SATR runs in polynomial time | Theorem S6.2 |
| Sec. VI | worst case of exact branch and bound | Proposition S6.4 |
| Sec. VI-A | baselines | Sections S6.5 and S6.6 |
| Sec. VII | simulator, parameters, validation | Section S7, Appendix SC, Table S3 |
| Sec. VIII | results (E5, X1, E1, E2, E4b, X3, X5, E14, X4, X2, runtime) | Section S9 |

The following example, Example 1 of the article, is used throughout.

**Example S1.1** (GEO task after a data-centre failure)**.** A task ran on a GEO ground host at a CPU rate of $c^0 = 1$ and took $T^0 = 5\,\text{s}$, of which $D^0 = 0.285\,\text{s}$ was path latency (here and below, the path latencies are the 3GPP targets of TS 22.261 [1], used as illustrative values; they are one-way targets, and with the round-trip convention of the simulator a GEO ground path has $D > 0.484\,\text{s}$, Corollary S5.2). Its workload is therefore $W = c^0(T^0 - D^0) = 4.715$ CPU-seconds. Its host becomes unavailable. What remains is 10% of a GEO host (rate 0.1, latency 0.285 s), 60% of a MEO host (0.6, 0.095 s) and 20% of a LEO host (0.2, 0.035 s). The task's deadline is $T^{\max} = 10\,\text{s}$ and its tolerance is $\varepsilon = 10\%$, so it is fully satisfied if it finishes within $(1+\varepsilon)T^0 = 5.5\,\text{s}$.

- On GEO it would take $4.715/0.1 + 0.285 = 47.4\,\text{s}$, and on LEO $4.715/0.2 + 0.035 = 23.6\,\text{s}$: both miss the deadline. The LEO remnant has the shortest path but too little CPU.
- On MEO it takes $4.715/0.6 + 0.095 = 7.95\,\text{s}$: “about 8, not 50”. This is within the deadline but outside the band, with satisfaction $(10 - 7.95)/(10 - 5.5) = 0.455$.
- Finishing within the band on MEO would need $4.715/(5.5 - 0.095) = 0.87$ of a host, 87% of the failed rate.

# S2 Background

This section collects the background the rest of the paper relies on, so that it can be read without other sources.

## S2.1 Multi-orbit satellite networks

**Orbits.** A satellite on a circular orbit of radius $R_\text{o}$ (Earth radius plus altitude) around a spherical Earth moves at constant angular speed $\sqrt{\mu_E/R_\text{o}^3}$, where $\mu_E = 398{,}600.4418\,\text{km}^3/\text{s}^2$ is the Earth's gravitational parameter, so its period is $2\pi\sqrt{R_\text{o}^3/\mu_E}$ (Kepler's third law). A LEO satellite at 1,200 km ($R_\text{o} = 7{,}571\,\text{km}$) circles the Earth in 109.3 min; an O3b MEO satellite at 8,062 km in 287.6 min, five times a day. A GEO satellite has the period of the Earth's rotation, $\omega_E = 7.2921159 \times 10^{-5}\,\text{rad/s}$, so its radius solves $\mu_E/R_\text{o}^3 = \omega_E^2$, giving $R_\text{o} = (\mu_E/\omega_E^2)^{1/3} = 42{,}164\,\text{km}$, and it stays fixed over one point of the equator. A *Walker-delta* constellation [2] $i{:}T/P/F$ puts $T$ satellites in $P$ equally spaced orbital

planes of inclination $i$, with $T/P$ equally spaced satellites per plane and a phase offset of $2\pi F/T$ between adjacent planes. Satellites in such a shell are usually connected by four inter-satellite links (ISLs) each, two to the neighbours in their plane and two to the neighbouring planes (the *+Grid* pattern).

**Links and payloads.** A user terminal talks to a satellite over the *service link*; a gateway (teleport) talks to it over the *feeder link*. A *transparent* (bent-pipe) payload only amplifies and frequency-shifts the signal, so the path from a user to the ground is user–satellite–gateway. A *regenerative* payload demodulates and can process the signal, which makes on-board compute and ISL routing possible [3]. A satellite is usable from a ground point only above a minimum elevation angle, the *elevation mask*; 3GPP uses $10^\circ$ as the reference value for NTN user and gateway links [4, 5].

**Slant range.** Let a ground point $G$ on a sphere of radius $R_E$ see a satellite $S$ at altitude $h$ under elevation $\phi$, and let $O$ be the Earth's centre. In the triangle $OGS$, $|OG| = R_E$, $|OS| = R_E + h$, and the angle at $G$ is $90^\circ + \phi$, because the elevation is measured from the local horizontal, which is perpendicular to $OG$. The law of cosines gives $(R_E + h)^2 = R_E^2 + d^2 + 2R_E d \sin\phi$ for the slant range $d = |GS|$, a quadratic in $d$ whose positive root is

$$d(h,\phi) = \sqrt{(R_E + h)^2 - R_E^2 \cos^2\phi} - R_E \sin\phi. \tag{S1}$$

This is the formula of 3GPP TR 38.811 [4]. Solving the same relation for the elevation gives $\sin\phi = \big((R_E + h)^2 - R_E^2 - d^2\big)/(2R_E d)$. With $R_E = 6{,}371$ km, the slant range to a 1,200 km satellite is 1,200 km at zenith and 3,131 km at the $10^\circ$ mask; to a GEO satellite it is 35,793 km and 40,588 km. Light covers 1,000 km in 3.34 ms; Section S7.8 compares the resulting bent-pipe delays with the maximum one-way latencies that 3GPP TS 22.261 states for satellite access [1].

**Link quality.** The carrier-to-noise ratio of a downlink, in decibels, is the transmitted power density plus the receiver's figure of merit $G/T$, minus the free-space path loss $\mathrm{FSPL} = 20\log_{10}(4\pi d f/c_{\mathrm{L}})$ for distance $d$, frequency $f$ and speed of light $c_{\mathrm{L}}$, minus atmospheric losses, minus the noise power density (Boltzmann's constant times bandwidth). 3GPP TR 38.821 gives reference link budgets for this calculation (“Set-1”) [5]. For quadrature phase-shift keying (QPSK) with the symbol rate equal to the noise bandwidth, the uncoded bit error rate is $Q(\sqrt{C/N})$, with $Q(x) = \frac{1}{2}\,\mathrm{erfc}(x/\sqrt{2})$. It describes the raw link before error correction; with adaptive coding and modulation a low C/N appears as a lower rate instead of as errors.

## S2.2 Network slicing and virtualisation

A *network slice* is a logical end-to-end network with its own service guarantees, built on shared infrastructure; in the 5G system a slice is identified by an S-NSSAI and served by dedicated or shared network functions [6]. With network functions virtualisation (NFV), these functions run as software, *virtual network functions* (VNFs), inside virtual machines or containers on general-purpose hosts, under a management and orchestration layer that places, scales and heals them [7]. A service is often a *service function chain* (SFC): an ordered sequence of VNFs. Starting a new instance of a VNF on a host (a *cold start*) costs time and resources; a host that already runs an instance of the type (a *warm* instance) can serve another request of that type without that cost.

We use *sub-slice* for the part of one slice that is served by one orbit: its ground data centres, its on-board hosts and its links. The term is ours and is not a 3GPP term. In this paper a request is one VNF instance with its own latency budget; whole SFCs are future work (Section S10).

## S2.3 Convex and conic optimisation

A set is *convex* if it contains the segment between any two of its points; a function $f$ is convex if its epigraph $\{(x,t) : t \geq f(x)\}$ is convex, and concave if $-f$ is convex. A twice differentiable function of one variable is convex where $f'' \geq 0$ and strictly convex where $f'' > 0$. Maximising a concave function over a convex set has no local optima other than global ones, and a strictly concave objective has at most one maximiser [8].

**KKT conditions.** Consider $\max \sum_i f_i(c_i)$ subject to $\sum_i c_i \leq C$ and $L_i \leq c_i \leq U_i$, with each $f_i$ concave and differentiable. Because the constraints are linear, a feasible point is optimal if and only if there is a multiplier $\lambda \geq 0$ such that each $c_i$ maximises $f_i(c) - \lambda c$ over $[L_i, U_i]$ and $\lambda(C - \sum_i c_i) = 0$ (Karush–Kuhn–Tucker conditions [8]). Proposition S5.3 uses exactly this.

**Second-order cones.** The second-order (Lorentz) cone is $\{(t,u) \in \mathbb{R} \times \mathbb{R}^k : \|u\|_2 \leq t\}$, and a second-order cone programme (SOCP) minimises a linear function over the intersection of an affine set with products of such cones [9, 10]. The *rotated* cone $\{(u,v,t) : t^2 \leq uv,\ u,v \geq 0\}$ is a second-order cone in disguise: for $u,v \geq 0$, the identity $(u+v)^2 - (u-v)^2 = 4uv$ shows that $t^2 \leq uv$ is equivalent to $\|(2t, u-v)\|_2 \leq u+v$. Hyperbolic constraints such as $cy \geq W$ with $c,y \geq 0$, and hence $c \geq W/y$, are therefore conic. Interior-point methods solve an SOCP to accuracy $\eta$ in $O(\sqrt{\nu}\log(1/\eta))$ iterations, where $\nu$ is proportional to the number of cones, each iteration solving a linear system [11].

## S2.4 Mixed-integer programmes

A mixed-integer programme has some variables restricted to integers, typically binary on/off decisions. Its *continuous relaxation* drops integrality and gives a bound on the optimum (an upper bound for a maximisation). *Branch and bound* [12, 13] solves the relaxation, picks a fractional binary, solves the two sub-problems with it fixed to 0 and to 1, and discards a sub-problem whose bound is no better than the best solution found so far. Solvers report the best solution found and the best bound (Gurobi's `ObjVal` and `ObjBound` [14]); the optimum lies between them, so a solver stopped early still certifies an interval. In the worst case branch and bound explores an exponential number of sub-problems.

**Perspective reformulation.** Many models have an on/off variable $x \in \{0,1\}$ with continuous variables $v$ that must lie in a convex set $X$ when $x = 1$ and be zero when $x = 0$. The tightest convex relaxation of this disjunction is the convex hull of $\{0\} \cup (\{1\} \times X)$, described by the *perspective* of $X$: $\{(x,v) : x \in [0,1],\ v \in xX\}$. If $X$ is the epigraph of a convex function $g$, the perspective constraint is $x\,g(v/x) \leq \cdot$, which is again convex [15–17]. For $g(s) = W/(a - bs)$ this gives $c \geq xW/(a - bs/x)$, that is $c\,(ax - bs) \geq Wx^2$: a rotated cone (Proposition S5.5).

**Lexicographic optimisation.** To optimise objectives $f_1, f_2, \ldots$ in strict order of priority, one maximises $f_1$, adds the constraint $f_1 \geq f_1^\star$, maximises $f_2$, and so on. In floating point the fixed value is relaxed by a small tolerance, since an optimum on a curved boundary is attained only within the solver's feasibility tolerance.

## S2.5 Computational complexity

A decision problem is in NP if a proposed solution can be checked in polynomial time, and NP-complete if it is in NP and every problem in NP reduces to it in polynomial time; an optimisation problem is NP-hard if its decision version is. No polynomial algorithm is known for any NP-complete problem, and none exists unless P = NP [18]. Some NP-complete problems with numbers, such as KNAPSACK, have *pseudo-polynomial* algorithms, polynomial in the numeric values rather than in their length. A problem is *strongly* NP-complete if it stays NP-complete when all numbers are bounded by a polynomial in the input size; BIN PACKING (can items of integer sizes $\alpha_1, \ldots, \alpha_N$ be packed into $H$ bins of capacity $\bar{C}$?) is strongly NP-complete [18]. A *fully polynomial-time approximation scheme* (FPTAS) returns, for every $\varepsilon > 0$, a solution within a factor $1 - \varepsilon$ of the optimum in time polynomial in the input size and $1/\varepsilon$. If the optimum of a problem is an integer bounded by a polynomial in the input size and the problem is strongly NP-hard, an FPTAS run with $\varepsilon$ below one over that bound would return the optimum exactly in polynomial time; hence such problems have no FPTAS unless P = NP.

## S2.6 Matchings and matroids

A *matching* in a bipartite graph is a set of edges no two of which share an endpoint. An *augmenting path* for a matching $M$ is a path that starts and ends at unmatched vertices and alternates between edges not in $M$ and edges in $M$; exchanging the edges along it grows $M$ by one, and $M$ has maximum size if and only if no augmenting path exists (Berge's theorem). In a $b$-matching, vertex $v$ may be covered up to $b_v$ times. The vertex–edge incidence matrix of a bipartite graph is totally unimodular, so linear programmes with these degree constraints have integral optimal vertices, and maximum-weight $b$-matching reduces to minimum-cost flow [19, 20].

A *matroid* on a finite ground set $E$ is a non-empty family $\mathscr{I}$ of *independent* subsets that is closed under taking subsets and satisfies the exchange property: if $A, B \in \mathscr{I}$ and $|A| < |B|$, some $e \in B \setminus A$ has $A \cup \{e\} \in \mathscr{I}$. For a bipartite graph with left vertices $E$, the subsets of $E$ that can be covered by a matching form the *transversal matroid* [21]. The greedy algorithm, which scans elements in non-increasing weight and keeps an element whenever the kept set stays independent, returns a maximum-weight independent set for every non-negative weighting if and only if the family is a matroid [22].

## S2.7 Statistics for paired comparisons

All policies in this paper are run on the same random scenarios, so their results are *paired*. For a policy's mean SI over $n$ scenarios we report a percentile bootstrap 95% confidence interval: resample the $n$ values with replacement 2,000 times and take the 2.5th and 97.5th percentiles of the resampled means [23]. To compare two policies we use the Wilcoxon signed-rank test on the per-scenario differences [24]: zero differences are dropped, the absolute values of the others are ranked, and the test asks whether positive and negative differences have the same rank sum. Its effect size is the matched-pairs rank-biserial correlation $r_{\mathrm{rb}} = (R_+ - R_-)/(R_+ + R_-) \in [-1,1]$, with $R_\pm$ the rank sums of the positive and negative differences [25]; $r_{\mathrm{rb}} = 1$ means the first policy is better in every scenario where the two differ.

# S3 System Model

Table S16 in Appendix SA collects the notation.

## S3.1 Scope and assumptions

We study one parent NTN slice made of three orbit sub-slices $S_{\text{LEO}}$, $S_{\text{MEO}}$ and $S_{\text{GEO}}$, and the recovery of its services after a set of hosts becomes unavailable. The following assumptions hold throughout; Section S10 discusses what relaxing each would change.

**A1** *Atomic placement.* After recovery each request is processed on exactly one host. Splitting one request's work across hosts is not modelled.

**A2** *Single VNFs.* A request is one VNF instance with its own latency budget. Whole service function chains, whose VNFs share one budget, are not modelled.

**A3** *Snapshot recovery.* One recovery decision is taken for one failure event on a topology that is static while the decision is in force. In our simulator requests last at most 15 s ($T^{\max} \le 3T^0 \le 15\,\text{s}$), far less than the time a 1,200 km LEO satellite stays above a user's $10^\circ$ mask (up to about 15 minutes), so the geometry barely changes during a request. Handover and re-embedding over time, as studied by SAST-VNE [26], are outside the model.

**A4** *Reserved CPU.* A request receives a guaranteed processing rate on its host, so its processing time is its workload divided by that rate; there is no queueing on a host.

**A5** *Transport recovery is separate.* Failures of inter-satellite links are absorbed by fast reroute at the transport layer, which recovers any set of ISL failures while the grid stays connected [27]; their only effect here is a different path latency. The failure of a whole satellite (F2 below) is modelled explicitly.

**A6** *Incumbents are not moved.* Services that still run after the failure keep their host and path; recovery may only change their CPU rate, within the protection mode.

**A7** *Units.* Time in seconds, CPU as a normalised processing rate, workload in CPU-seconds (rate $\times$ time), bandwidth in Mbit/s.

## S3.2 Network

**Orbits, sub-slices and hosts.** Let $\mathscr{O} = \{\text{LEO}, \text{MEO}, \text{GEO}\}$. Orbit $\ell \in \mathscr{O}$ defines the sub-slice $S_\ell$, whose compute resources are a set of hosts $\mathscr{N}_\ell = \mathscr{N}_\ell^{\text{g}} \cup \mathscr{N}_\ell^{\text{s}}$: *ground hosts* $\mathscr{N}_\ell^{\text{g}}$, data centres at the teleports that serve orbit $\ell$, and *on-board hosts* $\mathscr{N}_\ell^{\text{s}}$, satellites of orbit $\ell$ with regenerative payloads and on-board compute. We write $\mathscr{N} = \bigcup_\ell \mathscr{N}_\ell$ and $o(n)$ for the orbit of host $n$. Host $n$ has CPU capacity $C_n$. On-board hosts typically have small capacity and short paths to users; ground hosts have large capacity and longer paths (service link, possibly ISLs, feeder link).

**Virtualisation.** Hosts run VNFs of types $j \in \mathscr{J}$. The indicator $\omega_{nj} \in \{0, 1\}$ states that host $n$ already runs a warm instance of type $j$. A cold start of type $j$ on host $n$ costs $\theta_n$ CPU, once per host and type, and delays the requests that use the new instance by $\tau^{\text{inst}}$.

**Transport and latency.** Let $\mathscr{E}$ be the set of capacitated links (in our simulator the feeder links) with capacity $B_e$ available to the slice (the bandwidth of incumbents is charged against it in (S9h)). A path $p$ from a user to a host has latency

$$D_p = \chi \Big( \sum_{e \in p} \frac{d_e}{c_{\text{L}}} + D_p^{\text{proc}} \Big) + D_p^{\text{tx}}, \tag{S2}$$

where $d_e$ is the length of hop $e$ (a slant range (S1) or an ISL), $c_{\text{L}}$ the speed of light, $D_p^{\text{proc}}$ the switching and payload delay of the satellites on the path, $D_p^{\text{tx}}$ the time to transfer the request's input over the access link, and $\chi = 2$ if latency counts request and response (our default) or 1 if it counts one direction only. Path latencies come from orbital geometry; 3GPP latency targets [1] serve only as a cross-check (Section S7.8).

## S3.3 Services

**Requests.** A request $r$ has a home sub-slice $h_r \in \mathscr{O}$, needs one VNF of type $j_r$, and has a workload $W_r > 0$ (CPU-seconds), bandwidth $\beta_r$, priority weight $w_r > 0$, pre-failure service time $T_r^0$, deadline $T_r^{\max}$ and tolerance $\varepsilon_r \ge 0$, with $T_r^{\max} > (1 + \varepsilon_r)T_r^0$: the deadline is looser than the tolerance band.

**Options.** A recovery *option* $k = (n_k, p_k)$ of request $r$ is a host together with a path to it. The set $\mathscr{K}_r$ contains the options available after the failure: available hosts with a surviving path. In our simulator it holds every available host that the request's user can reach, each with its shortest path (least propagation distance), about 39 options per affected request of which about 13 are at home (Section S7). The *tier-0* options are those in the home sub-slice, $\mathscr{K}_r^0 = \{k \in \mathscr{K}_r : o(n_k) = h_r\}$; the others form tier 1. For $k \in \mathscr{K}_r$ we define the start-up delay and the two constants that drive the analysis:

$$\delta_{rk} = \tau^{\text{inst}}(1 - \omega_{n_k j_r}), \qquad a_{rk} = T_r^{\max} - D_{p_k} - \delta_{rk}, \qquad b_r = T_r^{\max} - (1 + \varepsilon_r)T_r^0 > 0. \tag{S3}$$

$a_{rk}$ is the time left for processing if the request only has to meet its deadline on option $k$, and $b_r$ is the width of the band between the edge of the tolerance and the deadline.

**Service time.** If request $r$ is served on option $k$ with CPU rate $c > 0$, its service time is

$$T_{rk}(c) = \frac{W_r}{c} + D_{p_k} + \delta_{rk}. \tag{S4}$$

Before the failure, request $r$ ran on option $k_r^0$ with rate $c_r^0$ and no start-up delay, so $T_r^0 = W_r/c_r^0 + D_{p_{k_r^0}}$. A request is a job of $W_r$ CPU-seconds that arrives and must be answered; a long-lived flow is modelled as a sequence of such jobs, each with the same parameters, which is how we compute throughput in Section S9.10.

**Slot model.** Some results use a restricted model in which every host offers $V_n$ identical VM slots of rate $\bar{c}$ (fixed VM flavours). A recovered request then occupies one slot, and its service time on option $k$ is the constant $T_{rk}(\bar{c})$.

## S3.4 Failures and incumbents

A failure scenario $\xi$ makes a set of hosts $F_\xi \subseteq \mathcal{N}$ unavailable (their capacity becomes zero) and may remove satellites from the routing graph. We study three classes.

**F1, site failure.** One or more teleport sites become unavailable, with their ground hosts in all three sub-slices; transport is intact.

**F2, satellite failure.** One satellite becomes unavailable. Its on-board host is lost and it leaves the routing graph: LEO paths through it are rerouted over the remaining ISLs, and MEO or GEO bent pipes switch to another satellite seen by both ends, if one exists.

**F3, regional failure.** All sites within a radius of a centre become unavailable together.

**Affected requests and incumbents.** Given $\xi$, the *affected* requests $\mathcal{A}$ are those whose host is unavailable and, under F2, those whose pre-failure path used the failed satellite; the *incumbents* $\mathcal{I}$ are all other running requests. An affected request of F2 whose own host survives may stay on it over a new path; this is one of its options. Incumbents keep their option $k_q^0$ (A6); since their paths do not use failed elements, those paths stay valid. An incumbent $q$ ran at $c_q^0 = W_q/(T_q^0 - D_{p_{k_q^0}})$, and the least rate that keeps it within its own tolerance is

$$c_q^\sharp = \frac{W_q}{(1 + \varepsilon_q)T_q^0 - D_{p_{k_q^0}}} < c_q^0 \quad (\varepsilon_q > 0). \tag{S5}$$

**Incumbent protection modes.**

**Hard** $c_q = c_q^0$: incumbents keep their CPU.

**Reclaim** $c_q = c_q^\sharp$: an incumbent lends the CPU it holds above what keeps it at the edge of its tolerance. This is our default. Allowing any $c_q \in [c_q^\sharp, c_q^0]$ instead gives the same optimum, because incumbent CPU above $c_q^\sharp$ improves neither SI nor any later objective.

**Degrade** $W_q/a_q \le c_q \le c_q^\sharp$, with $a_q = T_q^{\max} - D_{p_{k_q^0}}$: incumbents may also be slowed below their tolerance, down to the rate that just meets their deadline, and the loss of satisfaction is charged to SI.

## S3.5 Satisfaction Index

**Definition S3.1** (Request satisfaction)**.** For request $r$ with post-recovery service time $T$,

$$s_r(T) = \begin{cases} 1, & T \le (1 + \varepsilon_r)T_r^0, \\ \dfrac{T_r^{\max} - T}{b_r}, & (1 + \varepsilon_r)T_r^0 < T \le T_r^{\max}, \\ 0, & T > T_r^{\max} \text{ or } r \text{ is not recovered.} \end{cases} \tag{S6}$$

Equivalently $s_r = \min\{1, \max\{0, (T_r^{\max} - T)/b_r\}\}$ for a recovered request: full satisfaction within the tolerance band, falling linearly to zero at the deadline. In terms of the slowdown $\gamma = T/T_r^0$ and $\gamma_r^{\max} = T_r^{\max}/T_r^0$, the middle branch reads $(\gamma_r^{\max} - \gamma)/(\gamma_r^{\max} - 1 - \varepsilon_r)$, so $s_r$ depends only on relative quantities.

**Definition S3.2** (Satisfaction Index)**.** For a recovery of scenario $\xi$ with affected requests $\mathscr{A}$ and incumbents $\mathscr{I}$,

$$\mathrm{SI} = \frac{\sum_{r\in\mathscr{A}} w_r s_r - \sum_{q\in\mathscr{I}} w_q(1-s_q)}{\sum_{r\in\mathscr{A}} w_r}. \tag{S7}$$

The first term is the satisfaction recovered for the affected requests; the second is the satisfaction lost by incumbents, in the same units. The normalisation by the affected weight makes SI comparable across scenarios of different size.

**Lemma S3.3** (Range of SI)**.** *Let $\mathscr{A} \neq \emptyset$ and all weights be positive.*

*(i)* $\mathrm{SI} \leq 1$*, with equality if and only if every affected request is recovered with $s_r = 1$ and every incumbent keeps $s_q = 1$.*

*(ii)* *Under hard and reclaim protection every incumbent has $s_q = 1$, so the incumbent term vanishes and $\mathrm{SI} \in [0,1]$; not recovering anything gives $\mathrm{SI} = 0$.*

*(iii)* *Under degrade protection $\mathrm{SI} \geq -\sum_{q\in\mathscr{I}} w_q / \sum_{r\in\mathscr{A}} w_r$, and $\mathrm{SI} < 0$ flags a recovery that harms incumbents more than it helps the affected requests.*

*Proof.* (i) Every $s \in [0,1]$, so the numerator is at most $\sum_{r\in\mathscr{A}} w_r$, with equality exactly when all $s_r = 1$ and all $s_q = 1$. (ii) Under hard protection, $T_q = W_q/c_q^0 + D_{p_{k_q^0}} = T_q^0$; under reclaim, $T_q = W_q/c_q^\sharp + D_{p_{k_q^0}} = (1+\varepsilon_q)T_q^0$ by (S5). Both give $s_q = 1$, and then $\mathrm{SI} = \sum_{\mathscr{A}} w_r s_r / \sum_{\mathscr{A}} w_r \in [0,1]$. (iii) The numerator is at least $-\sum_{\mathscr{I}} w_q$. □

The tolerance $\varepsilon_r$ is the acceptable band (10% by default). The linear middle branch keeps every model in this paper convex in its continuous variables; an exponential branch in the spirit of IQX [28] would make the conic formulation of Section S4 inexact.

**Resource measures.** Resource use is kept out of SI so that the two can be traded against each other. The *recovery CPU* $\Omega = \sum_{r\in\mathscr{A}} c_r + \sum_{n,j} \theta_n z_{nj}$ is the CPU given to affected requests plus the cost of cold starts ($z_{nj} = 1$ if a new instance of type $j$ is started on host $n$).

# S4 Problem Formulation

Given the available hosts, the options of the affected requests and the incumbents, the recovery problem decides for each affected request whether and where to re-host it and how much CPU to give it, and, within the protection mode, how much CPU each incumbent keeps.

## S4.1 The recovery problem

**Decisions.** For $r \in \mathscr{A}$ and $k \in \mathscr{K}_r$: $x_{rk} \in \{0,1\}$ selects option $k$; $c_{rk} \geq 0$ is the CPU rate and $s_{rk} \in [0,1]$ the satisfaction that $r$ receives on it; $y_{rk} \geq 0$ is an auxiliary variable, the time budget left for processing. For each host $n$ and VNF type $j$, $z_{nj} \in \{0,1\}$ starts a cold instance. Each incumbent $q$ has a rate $c_q$ and, under degrade protection, a satisfaction $s_q$. The satisfaction of $r$ is $s_r = \sum_k s_{rk}$.

**Definition S4.1** (Recovery problem P-REC)**.** Given scenario $\xi$, choose $(x,c,s,y,z)$ and the incumbent rates to maximise, lexicographically,

$$\left(\ \mathrm{SI},\quad \textstyle\sum_{r,k} w_r x_{rk},\quad -\Omega\ \right) \tag{S8}$$

subject to: each affected request uses at most one option; a chosen option meets the deadline and delivers satisfaction $s_{rk}$ according to (S4)–(S6); host capacities, link capacities and cold-start requirements hold; and incumbents obey the protection mode.

The order puts satisfaction first, then the priority weight of requests served within their deadline, then resources. The second stage matters because many solutions reach the same SI: a request that can only meet its deadline adds nothing once a competing request has taken the band, yet serving it is better than dropping it. A weighted sum of the three terms would make the results depend on arbitrary weights and could trade served requests for CPU savings.

## S4.2 Mixed-integer second-order cone programme

For $r \in \mathscr{A}$ we keep only options with $a_{rk} > 0$ and $W_r/a_{rk} \leq C_{n_k}$; the others cannot meet the deadline even with the whole host (Proposition S5.1(i)). Let $\mathscr{A}_n$ be the pairs $(r,k)$ with $n_k = n$, $\mathscr{I}_n$ the incumbents on host $n$, and $\mathscr{E}_k$ the links of option

$k$'s path. The first stage of P-REC is

$$
\begin{aligned}
\max\ & \frac{1}{\sum_{r\in\mathscr{A}} w_r}\Big(\sum_{r\in\mathscr{A}}\sum_{k\in\mathscr{K}_r} w_r s_{rk} - \sum_{q\in\mathscr{I}} w_q(1-s_q)\Big) && && \text{(S9a)}\\
\text{s.t.}\ & \textstyle\sum_{k\in\mathscr{K}_r} x_{rk} \le 1 && r\in\mathscr{A} && \text{(S9b)}\\
& s_{rk}\le x_{rk}, \qquad c_{rk}\le C_{n_k}x_{rk} && r\in\mathscr{A},\ k\in\mathscr{K}_r && \text{(S9c)}\\
& y_{rk} = a_{rk}x_{rk} - b_r s_{rk}\ \ge\ 0 && r\in\mathscr{A},\ k\in\mathscr{K}_r && \text{(S9d)}\\
& W_r x_{rk}^2 \le c_{rk}\,y_{rk} && r\in\mathscr{A},\ k\in\mathscr{K}_r && \text{(S9e)}\\
& x_{rk}\le z_{n_k j_r} && r\in\mathscr{A},\ k\in\mathscr{K}_r:\ \omega_{n_k j_r}=0 && \text{(S9f)}\\
& \textstyle\sum_{(r,k)\in\mathscr{A}_n} c_{rk} + \theta_n\sum_j z_{nj} + \sum_{q\in\mathscr{I}_n} c_q \le C_n && n\in\mathscr{N} && \text{(S9g)}\\
& \textstyle\sum_{r\in\mathscr{A}}\sum_{k:e\in\mathscr{E}_k}\beta_r x_{rk} + \sum_{q\in\mathscr{I}:e\in\mathscr{E}_{k_q^0}}\beta_q \le B_e && e\in\mathscr{E} && \text{(S9h)}\\
& c_q = c_q^0\ \text{(hard)},\quad c_q = c_q^\sharp\ \text{(reclaim)},\quad s_q = 1\ \text{(both)} && q\in\mathscr{I} && \text{(S9i)}\\
& x,z\ \text{binary};\quad c,y\ge 0;\quad s\in[0,1].
\end{aligned}
$$

Under degrade protection, (S9i) is replaced by the same cone written for the incumbent with its option fixed ($x_q = 1$, no start-up delay):

$$W_q \le c_q\,(a_q - b_q s_q), \qquad a_q - b_q s_q \ge 0, \qquad W_q/a_q \le c_q \le c_q^\sharp, \qquad s_q\in[0,1], \tag{S10}$$

with $a_q = T_q^{\max} - D_{p_{k_q^0}}$ and $b_q = T_q^{\max} - (1+\varepsilon_q)T_q^0$. Our implementation also adds the valid inequality $c_{rk} \ge (W_r/a_{rk})\,x_{rk}$, implied by (S9d)–(S9e), because it strengthens the solver's linear relaxations.

**What the constraints say.**

- (S9b) makes placement atomic: one option, or the request is dropped.
- (S9c) switches CPU and satisfaction off on options that are not chosen.
- (S9d) defines the time budget and keeps it non-negative; it also states $b_r s_{rk} \le a_{rk}x_{rk}$, which keeps (S9e) a valid convex cone.
- (S9e) is the core of the model and ties latency, CPU and QoS together. For $x_{rk} = 1$ it reads $W_r/c_{rk} \le a_{rk} - b_r s_{rk}$, that is, by (S4),

  $$T_{rk}(c_{rk}) = \frac{W_r}{c_{rk}} + D_{p_k} + \delta_{rk}\ \le\ T_r^{\max} - b_r s_{rk}:$$

  the request must finish by the time its claimed satisfaction allows, the edge of the band for $s_{rk} = 1$ and the deadline for $s_{rk} = 0$. A slower path (smaller $a_{rk}$) needs more CPU for the same $s_{rk}$. For $x_{rk} = 0$, (S9c) gives $s_{rk} = c_{rk} = 0$ and (S9d) gives $y_{rk} = 0$, so (S9e) holds trivially.
- Since the objective rewards $s_{rk}$, at an optimum $s_{rk}$ equals the true satisfaction of Definition S3.1 for the chosen rate: the cone only bounds $s_{rk}$ from above.
- (S9f) and the $\theta_n$ term of (S9g) charge a cold start once per host and type, and $\delta_{rk}$ inside $a_{rk}$ charges its delay to every request that uses the new instance.
- (S9g) and (S9h) share host CPU and link capacity between recovered requests and incumbents. Links are reserved at each request's pre-failure bandwidth $\beta_r$.

**Example.** In Example S1.1, the MEO option has $a = 10 - 0.095 = 9.905$ and $b = 10 - 5.5 = 4.5$. With the available rate $c = 0.6$, constraint (S9e) reads $0.6\,(9.905 - 4.5s) \ge 4.715$, that is $s \le 0.455$, the satisfaction computed in the example. The GEO remnant has $a = 9.715$ and needs $c \ge 4.715/9.715 = 0.485 > 0.1$ even for $s = 0$; it is removed by the option filter.

**Lexicographic stages and tolerances.** P-REC is solved in stages on the same model. Stage (i) maximises (S9a). Stage (ii) adds $\mathrm{SI} \ge \mathrm{SI}^\star - 10^{-5}\max\{1,|\mathrm{SI}^\star|\}$ and maximises $\sum_{r,k} w_r x_{rk}$; this optimum is an integer for integer weights, so stage (iii) fixes it to within $\frac{1}{2}$ and minimises $\Omega = \sum_{r,k} c_{rk} + \sum_{n,j}\theta_n z_{nj}$. The relative tolerance on SI is needed because the stage-(i) optimum lies on a curved conic boundary: an absolute fix at the computed value can make stage (ii) infeasible within the solver's feasibility tolerance. The final solution may therefore lie up to $10^{-5}\max\{1,|\mathrm{SI}^\star|\}$ below the optimal SI, traded in stage (ii) for weighted served requests or in stage (iii) for CPU. We run Gurobi [14] with `MIPGap` $10^{-9}$ and feasibility and optimality tolerances $10^{-8}$. Every stage must end with status optimal; a stage that ends otherwise (for example at a time limit) is logged and the run is flagged, and if a later stage finds no solution the previous stage's solution is returned.

**Tier variants.** The home-first rule is applied in four ways.

**J (joint)** all options allowed, orbits treated alike;

**0 (home only)** only $\mathscr{K}_r^0$: recovery inside the home sub-slice;

**H (home preference)** as J, with an extra stage after (ii) that maximises the number of home recoveries $\sum_r \sum_{k \in \mathscr{K}_r^0} x_{rk}$ (fixed to within $\frac{1}{2}$ before stage (iii));

**SUB($\sigma$) (sub-slice-level tiering)** solve 0; keep it if its SI is at least the target $\sigma$, and otherwise solve H.

SUB($\sigma$) is the reading of the home-first rule that we adopt: *escalate when the surviving home sub-slice cannot hold the target*, and then let the optimisation decide which requests move. The literal reading, which applies the rule request by request in arrival order, is a baseline (FCFS, Sections S5.4 and S6.6). Constraint (S9e) is a rotated second-order cone (Section S2.3), so each stage is a mixed-integer SOCP [9].

**Size.** With $|\mathscr{A}|$ affected requests and $K$ options each, the model has $|\mathscr{A}|K$ binaries $x$, at most $|\mathscr{N}||\mathscr{J}|$ binaries $z$, $3|\mathscr{A}|K$ continuous variables ($c$, $s$, $y$; our implementation adds a fourth, $\sqrt{W_r}x_{rk}$, for the cone), $|\mathscr{A}|K$ rotated cones and $O(|\mathscr{A}|K + |\mathscr{N}| + |\mathscr{E}|)$ linear constraints. A typical scenario of our simulator with one failed site has $|\mathscr{A}| \approx 18$ and $K \approx 40$, so about 700 binaries and 700 cones.

## S4.3 Outer-approximation MILP

To check the MISOCP independently of Gurobi, and to bound instances without a conic solver, (S9d)–(S9e) can be replaced by tangent cuts. On a selected option, the satisfaction reached with rate $c$ is $\varsigma_{rk}(c) = \min\{1, (a_{rk} - W_r/c)/b_r\}$, concave for $c \geq W_r/a_{rk}$ (see the proof of Proposition S5.3). For grid points $\hat{c}$ in $[W_r/a_{rk}, c_{rk}^\sharp]$, where $c_{rk}^\sharp = \min\{W_r/(a_{rk} - b_r), C_{n_k}\}$ if $a_{rk} > b_r$ and $C_{n_k}$ otherwise, the perspective tangent cuts

$$s_{rk} \leq \big(\varsigma_{rk}(\hat{c}) - \varsigma'_{rk}(\hat{c})\,\hat{c}\big)x_{rk} + \varsigma'_{rk}(\hat{c})\,c_{rk}, \qquad c_{rk} \geq \frac{W_r}{a_{rk}} x_{rk}, \tag{S11}$$

give a mixed-integer linear programme whose optimum is an upper bound on the SI of P-REC (Proposition S5.12); the cones of degrade incumbents (S10) get the same cuts with $x_q = 1$. Evaluating its assignment exactly with Proposition S5.3 gives a feasible value, so the two bracket the optimum, and the bracket closes as the grid is refined. We solve it with HiGHS through SciPy.

## S4.4 Slot-model programme

In the slot model each recovered request occupies one slot, so its satisfaction on option $k$ is the constant $\hat{s}_{rk} = s_r(T_{rk}(\bar{c}))$. With binary $u_{rk}$:

$$\max \sum_{r,k} w_r \hat{s}_{rk} u_{rk} \quad \text{s.t.} \quad \sum_k u_{rk} \leq 1 \;\; (r \in \mathscr{A}), \qquad \sum_{(r,k):n_k=n} u_{rk} \leq V_n \;\; (n \in \mathscr{N}), \tag{S12}$$

plus (S9h) if link capacities bind. Without link constraints this is a maximum-weight bipartite $b$-matching (Theorem S5.9).

# S5 Theoretical Analysis

This section proves the properties of P-REC on which the solution methods rely. Appendix SB lists the numerical check of each statement; Lemma S3.3, the no-FPTAS part of Theorem S5.6, Theorem S5.9(iii) and Corollary S5.2, as well as the total unimodularity used in Theorem S5.9(i), are proved only.

Throughout, $r$ is an affected request, $k$ one of its options, and $a = a_{rk}$, $b = b_r$, $W = W_r$ are the constants of (S3).

## S5.1 CPU, satisfaction and orbit latency

**Proposition S5.1** (CPU–satisfaction curve)**.** *Let request $r$ be served on option $k$ of a host with available capacity $C$.*

*(i) The deadline can be met if and only if $a > 0$ and $W/a \leq C$; the least rate that meets it is $W/a$.*

*(ii) For $s \in [0, 1]$ with $bs < a$, the least rate that meets the deadline and achieves satisfaction at least $s$ is*

$$c_{rk}(s) = \frac{W}{a - bs}, \tag{S13}$$

*which is increasing and strictly convex in $s$. If $bs \geq a$, no finite rate achieves $s$. In particular, full satisfaction is reachable only if $a > b$, that is $D_{p_k} + \delta_{rk} < (1 + \varepsilon_r)T_r^0$, and then needs $c_{rk}^\sharp = W/(a - b)$.*

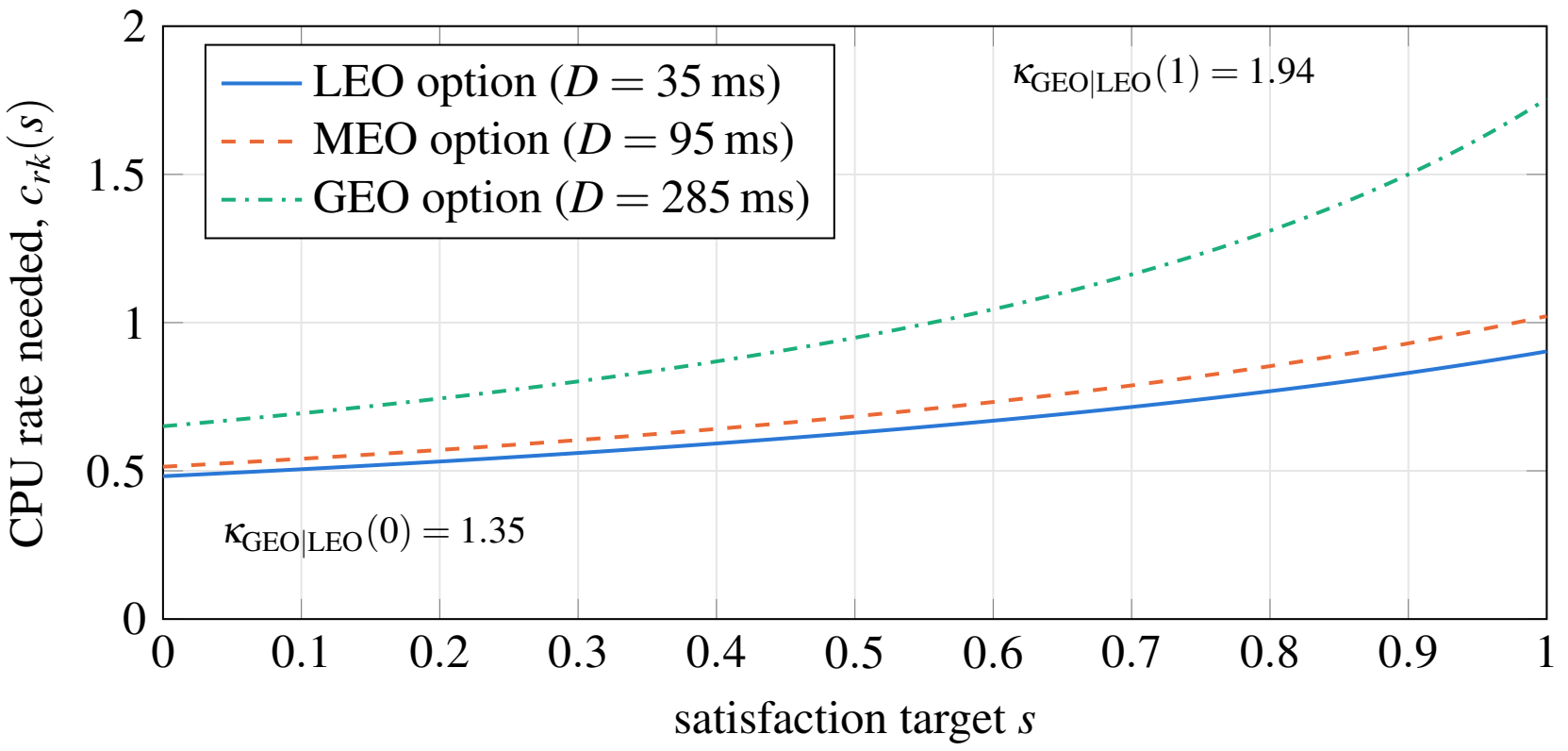


Figure S1: CPU needed to reach satisfaction $s$ on three options of one request (Proposition S5.1), from (S13) with $T^0 = 0.5$ s, $T^{\max} = 1$ s, $\varepsilon = 0.1$, $W = 0.465$. The latencies are the 3GPP satellite-access targets, used here as illustrative values.

*(iii) If (i) holds, the best satisfaction reachable within capacity $C$ is $s_{rk}^{\max} = \min\{1, (a - W/C)/b\}$.*

*(iv) For two options $k, k'$ of $r$ and $s$ with $bs < \min\{a_{rk}, a_{rk'}\}$, the CPU* inflation *of $k$ over $h$ is*

$$\kappa_{k|k'}(s) = \frac{c_{rk}(s)}{c_{rk'}(s)} = \frac{a_{rk'} - bs}{a_{rk} - bs}. \tag{S14}$$

*If $k$ is the slower option ($a_{rk} < a_{rk'}$), $\kappa_{k|k'}$ is increasing in $s$. Without start-up delays and with $\rho_k = D_{p_k}/T_r^{\max}$ (likewise $\rho_{k'}$), $\kappa_{k|k'}(0) = (1 - \rho_{k'})/(1 - \rho_k)$.*

*Proof.* By (S4), rate $c$ gives $T = W/c + D_{p_k} + \delta_{rk}$, so $T \le T_r^{\max}$ if and only if $W/c \le a$. This needs $a > 0$ and $c \ge W/a$, which is possible within $C$ exactly when $W/a \le C$; this proves (i).

By (S6), $s_r(T) = 1$ for $T \le (1 + \varepsilon_r)T_r^0 = T_r^{\max} - b$ and $s_r(T) = (T_r^{\max} - T)/b$ for $T \in [T_r^{\max} - b, T_r^{\max}]$. Hence, for $s \in [0, 1]$, the request meets its deadline with $s_r(T) \ge s$ if and only if $T \le T_r^{\max} - bs$ (for $s > 0$ the deadline is implied, since $s_r(T) = 0$ beyond it), that is $W/c \le a - bs$. If $a - bs > 0$ this holds exactly for $c \ge W/(a - bs)$; if $a - bs \le 0$ it holds for no finite $c$. This gives (S13). Its derivatives in $s$ are $Wb/(a - bs)^2 > 0$ and $2Wb^2/(a - bs)^3 > 0$, so it is increasing and strictly convex. Setting $s = 1$ gives the condition $a > b$, which by (S3) is $D_{p_k} + \delta_{rk} < (1 + \varepsilon_r)T_r^0$, and the rate $c_{rk}^{\sharp}$; this proves (ii).

For (iii), the satisfaction reached with a rate $c \ge W/a$ is $\min\{1, (a - W/c)/b\}$, which is non-decreasing in $c$, so the best within $C$ is attained at $c = C$.

For (iv), divide (S13) for $k$ by (S13) for $k'$. The derivative of $(a_{rk'} - bs)/(a_{rk} - bs)$ with respect to $s$ is $b(a_{rk'} - a_{rk})/(a_{rk} - bs)^2$, which is positive when $a_{rk'} > a_{rk}$. With $\delta = 0$, $a_{rk} = T_r^{\max}(1 - \rho_k)$ and $a_{rk'} = T_r^{\max}(1 - \rho_{k'})$, and the last formula follows. $\square$

Proposition S5.1(iv) has a practical reading: *the stricter the satisfaction target, the larger the proportional CPU penalty of a slower orbit.* Figure S1 shows it for a request whose home is LEO ($T^0 = 0.5$ s, $T^{\max} = 1$ s, $\varepsilon = 10\%$, $W = 0.465$) with path latencies of 35, 95 and 285 ms. Merely meeting the deadline on GEO costs 35% more CPU than on LEO; staying within the 10% band costs 94% more. For second-scale services the effect fades: with a 5 s deadline the deadline-only inflation of GEO over LEO is about 5%. A request whose budget $a$ shrinks below $b$ on an option can still be served there, but only partly satisfied.

**Corollary S5.2** (Sub-second services and GEO relays)**.** *In the simulator of Section S7 (round-trip latency, 1 ms per satellite and direction, 5 ms input transfer), every path from a user to a ground host relayed by a GEO satellite has $D > 0.484$ s, and every path to an on-board GEO host has $D > 0.245$ s. A sub-second service ($T^0 \le 0.4$ s, $\varepsilon = 0.1$, so $(1 + \varepsilon)T^0 \le 0.44$ s) therefore cannot reach $s = 1$ on any option relayed via GEO to a ground host, whatever its CPU. On an on-board GEO host it can reach $s = 1$ only if $1.1\,T^0 > D + \delta$: this needs $T^0 > 0.2234$ s even below the satellite, and, with a warm instance on the best on-board GEO path, $T^0$ above a cluster-dependent threshold that ranges from 0.2235 s (Singapore) to 0.2472 s (Vienna) for our seven user clusters; the host must then have $c^{\sharp} = W/(a - b)$ free.*

*Proof.* The GEO radius is 42,164.17 km, which is 35,793.17 km above the 6,371 km sphere, and no ground point is closer to a GEO satellite than that. A bent pipe to a ground host has two slant ranges, so its one-way propagation is at least $2 \times 35{,}793.17/299{,}792.458 = 0.23879$ s; with 1 ms for its one satellite the one-way latency is at least 0.23979 s, the round trip at least 0.47957 s, and with the 5 ms input transfer $D \ge 0.48457$ s. A path to an on-board host has one slant range: $D \ge 2(0.11939 + 0.001) + 0.005 = 0.24579$ s. By Proposition S5.1(ii), $s = 1$ needs $D + \delta < (1 + \varepsilon)T^0$, which fails in the

first case for every $T^0 \leq 0.4\,\mathrm{s}$, since $0.44 < 0.48457$, and in the second requires $1.1\,T^0 > 0.24579\,\mathrm{s}$, that is $T^0 > 0.2234\,\mathrm{s}$. The per-cluster values follow from the same formula with each cluster's slant range to its nearest visible GEO slot (from 35,797 km for Singapore to 39,713 km for Vienna). □

## S5.2 Convex structure

**Proposition S5.3** (Optimal CPU split for a fixed assignment)**.** *Fix which option, if any, each affected request uses. On host $n$, let $i = 1, \ldots, m$ index the affected requests placed there and its incumbents, with weight $w_i$ ($w_i = 0$ for incumbents under hard or reclaim protection), lower and upper rates $L_i \leq U_i$, and constants $W_i, a_i, b_i$. For an affected request $L_i = W_i/a_i$ and $U_i = \min\{c_i^\sharp, C_n\}$ (with $c_i^\sharp = \infty$ if $a_i \leq b_i$); for an incumbent $L_i = U_i = c_i^0$ (hard), $L_i = U_i = c_i^\sharp$ (reclaim), or $L_i = W_i/a_i$, $U_i = c_i^\sharp$ (degrade). Let $\tilde{C}_n = C_n - \theta_n\,|\{j : z_{nj} = 1\}|$ be the capacity left after cold-start overheads.*

*(i) The assignment is feasible on $n$ if and only if $\sum_i L_i \leq \tilde{C}_n$.*

*(ii) If $\sum_i U_i \leq \tilde{C}_n$, the SI-maximising rates are $c_i = U_i$. Otherwise they are*

$$c_i(\lambda) = \min\left\{U_i,\ \max\left\{L_i,\ \sqrt{\frac{w_i W_i}{b_i \lambda}}\right\}\right\}, \tag{S15}$$

*with $\lambda > 0$ chosen so that $\sum_i c_i(\lambda) = \tilde{C}_n$.*

*(iii) Within the box $L_i \leq c_i \leq U_i$ the SI-maximising rates are unique. Rates above $U_i$ leave SI unchanged and increase $\Omega$, so the lexicographic optimum of $(\mathrm{SI}, -\Omega)$ over all feasible rates for this assignment lies in the box and equals the rates of (ii).*

*Hosts are independent once the assignment is fixed.*

*Proof.* On $[L_i, U_i]$ the satisfaction of item $i$ is $\varsigma_i(c) = (a_i - W_i/c)/b_i$: for $c \leq c_i^\sharp$ this is at most 1, so the cap in (S6) does not bind. Its derivative $W_i/(b_i c^2)$ is positive and strictly decreasing, so $\varsigma_i$ is strictly concave. Up to constants, the contribution of host $n$ to the SI numerator is $\sum_i w_i \varsigma_i(c_i)$ (for a degrade incumbent, $w_i(\varsigma_i - 1)$). The host problem is therefore

$$\max \sum_i w_i \varsigma_i(c_i) \quad \text{s.t.} \quad \sum_i c_i \leq \tilde{C}_n, \quad L_i \leq c_i \leq U_i,$$

a concave maximisation over a polytope, which is non-empty if and only if $\sum_i L_i \leq \tilde{C}_n$; this is (i).

If $\sum_i U_i \leq \tilde{C}_n$, the point $c_i = U_i$ is feasible and maximises every term separately, since each $\varsigma_i$ is increasing. Otherwise, by the KKT conditions of Section S2.3, a feasible point is optimal if and only if there is $\lambda \geq 0$ such that each $c_i$ maximises $w_i \varsigma_i(c) - \lambda c$ over $[L_i, U_i]$ and $\lambda(\tilde{C}_n - \sum_i c_i) = 0$. For $w_i > 0$ and $\lambda > 0$, the unconstrained maximiser of $w_i \varsigma_i(c) - \lambda c$ solves $w_i W_i/(b_i c^2) = \lambda$, that is $c = \sqrt{w_i W_i/(b_i \lambda)}$, and since the function is concave, clipping it to $[L_i, U_i]$ gives the constrained maximiser (S15); for $w_i = 0$ the maximiser is $L_i$, which equals $U_i$ for fixed incumbents, and (S15) gives the same. Each $c_i(\lambda)$ is continuous and non-increasing in $\lambda$, with $\sum_i c_i(\lambda) \to \sum_i U_i > \tilde{C}_n$ as $\lambda \to 0$ and $\to \sum_i L_i \leq \tilde{C}_n$ as $\lambda \to \infty$, so some $\lambda > 0$ gives equality; $\lambda = 0$ is not possible, since then every $c_i = U_i$ would violate capacity. This proves (ii).

For (iii), within the box the objective is strictly concave in every $c_i$ with $w_i > 0$, and every other $c_i$ is fixed ($L_i = U_i$), so the maximiser is unique. A feasible affected rate above $U_i$ exceeds $c_i^\sharp$, where satisfaction stays at 1, so lowering it to $U_i$ keeps SI and feasibility and lowers $\Omega$. Every lexicographic optimum of $(\mathrm{SI}, -\Omega)$ therefore lies in the box, where the SI-maximiser is unique. The only coupling between hosts, link capacity, depends on the assignment alone. □

Proposition S5.3 is a water-filling rule: CPU flows first to the items with the highest marginal satisfaction $w_i W_i/(b_i c^2)$. It solves the continuous part of P-REC in closed form up to a one-dimensional search, so every policy in this paper can be scored exactly once it has chosen an assignment. The next lemma makes that search exact and fast.

**Lemma S5.4** (Closed-form water-filling)**.** *Let $g_i = \sqrt{w_i W_i/b_i}$ and $\mu = 1/\sqrt{\lambda}$, so that* (S15) *reads*

$$c_i = \min\{U_i, \max\{L_i, g_i \mu\}\}.$$

*The function $f(\mu) = \sum_i \min\{U_i, \max\{L_i, g_i \mu\}\}$ is continuous, non-decreasing and piecewise linear, with breakpoints $L_i/g_i$ and $U_i/g_i$. The root of $f(\mu) = \tilde{C}_n$ is found exactly in $O(m \log m)$ time by sorting the $2m$ breakpoints and scanning them.*

*Proof.* Each term is constant ($L_i$) for $\mu \leq L_i/g_i$, linear with slope $g_i$ up to $U_i/g_i$, and constant ($U_i$) after it; terms with $g_i = 0$ are constant. So $f$ is linear between consecutive breakpoints, and keeping the running constant and slope while scanning the sorted breakpoints evaluates $f$ at each breakpoint in $O(1)$. The root lies on the first segment whose right end reaches $\tilde{C}_n$ and is found there by solving a linear equation. Sorting dominates the cost. □

**Proposition S5.5** (Exact conic formulation)**.** *For one request–option pair, let $X = \{(c, s) : 0 \leq s \leq 1,\ a - bs \geq 0,\ c(a - bs) \geq W,\ c \leq C\}$ be the rates and satisfactions achievable when the option is selected. The set of $(x, c, s)$ described by* (S9c)–(S9e) *with $x \in [0, 1]$ is*

$$\mathrm{conv}\big(\{(0,0,0)\} \cup (\{1\} \times X)\big),$$

*and* (S9e) *with $c, y \geq 0$ is equivalent to the second-order cone constraint $\left\|(2\sqrt{W}x,\ c-y)\right\|_2 \leq c+y$. Consequently the MISOCP* (S9) *is an exact formulation of* P-REC*, and its continuous relaxation is the tightest convex relaxation of each option's on/off choice.*

*Proof.* $X$ is convex: it is the intersection of the epigraph of the convex function $s \mapsto W/(a-bs)$ on $\{a-bs>0\}$ with a box. It is compact and does not contain points with $c=0$, because $W>0$. For $x \in (0,1]$ write $(c,s)=x(u,v)$. Then $c \leq Cx \iff u \leq C$, $s \leq x \iff v \leq 1$, $y = ax-bs \geq 0 \iff a-bv \geq 0$, and $Wx^2 \leq cy = x^2u(a-bv) \iff W \leq u(a-bv)$. So $(x,c,s)$ is feasible if and only if $(u,v) \in X$. For $x=0$, (S9c) forces $c=s=0$. The feasible set is therefore $\{(x,xu,xv) : x \in (0,1], (u,v) \in X\} \cup \{0\}$. Because $X$ is convex, this is the convex hull of the point 0 and $\{1\} \times X$: every point $(x,xu,xv)$ is the convex combination $(1-x) \cdot 0 + x \cdot (1,u,v)$, and conversely such combinations have this form. This is the perspective construction of [15, 17]. Finally, for $c,y \geq 0$, $(c+y)^2-(c-y)^2=4cy$, so $4Wx^2 \leq 4cy$ is equivalent to $(2\sqrt{W}x)^2+(c-y)^2 \leq (c+y)^2$, a second-order cone constraint [9]. With $x$ binary, each option is either off or reproduces Proposition S5.1 exactly, and the remaining constraints of (S9) are those of Definition S4.1, so the formulation is exact. No convex set that contains the two pieces is smaller than their convex hull, which gives tightness. $\square$

## S5.3 Computational complexity

**Theorem S5.6** (Strong NP-completeness)**.** *Deciding whether a scenario admits a recovery with $\mathrm{SI}=1$ is strongly NP-complete, even with one orbit, no links, no incumbents and warm VNFs everywhere. Hence* P-REC *is strongly NP-hard, and neither maximising SI nor maximising the number of requests recovered within tolerance admits a fully polynomial-time approximation scheme unless P = NP.*

*Proof. Membership in NP.* By Lemma S3.3, $\mathrm{SI}=1$ requires every affected request to be recovered with $s_r=1$ and every incumbent to keep $s_q=1$. Given an assignment, by Proposition S5.1(ii) this holds if and only if every chosen option has $a_{rk}>b_r$, every host satisfies $\sum c^{\sharp}_{rk} + \theta_n \cdot \#\text{cold types} + \text{incumbent load} \leq C_n$ (with the least incumbent load compatible with $s_q=1$), and the link loads fit. This is a polynomial check, so the assignment is a certificate.

*Hardness.* We reduce from BIN PACKING: given positive integer item sizes $\alpha_1,\ldots,\alpha_N$, $H$ bins and capacity $\bar{C}$, decide whether the items fit. Build $H$ hosts in one orbit with $C_n=\bar{C}$, and one affected request per item with $T_i^0=1$, $\varepsilon_i=0$, $T_i^{\max}=3$, $W_i=\alpha_i$, $w_i=1$, and one option per host with zero latency and no start-up delay. Then $a_i=3$, $b_i=2$, and by Proposition S5.1(ii) $c_i^{\sharp}=W_i/(a_i-b_i)=\alpha_i$. A recovery with $\mathrm{SI}=1$ gives every request a rate of at least $\alpha_i$ on one host within capacity $\bar{C}$, which is a packing; conversely, a packing with rates $c_i=\alpha_i$ gives every request $T_i=1$, hence $s_i=1$ and $\mathrm{SI}=1$. The construction is polynomial and all its numbers are bounded by the input numbers or by constants, so the reduction preserves strong NP-completeness, and BIN PACKING is strongly NP-complete [18].

*No FPTAS.* In the same construction the number of requests recovered within tolerance is an integer at most $N$, and it equals $N$ exactly when the items fit. An approximation scheme with relative error $\varepsilon<1/(N+1)$ and running time polynomial in $N$ and $1/\varepsilon$ would return a value above $N-1$ whenever the optimum is $N$, hence decide BIN PACKING in polynomial time.

The same holds for SI. If the items do not fit, every recovery has $\mathrm{SI} \leq 1-1/(2N\bar{C})$: either a request is dropped, which costs $1/N$, or all are placed and, the sizes being integers, some host carries $\sum \alpha_i \geq \bar{C}+1$ while $\sum c_i \leq \bar{C}$. A request on that host with $c_i<\alpha_i$ has $1-s_i=(\alpha_i-c_i)/(2c_i) \geq (\alpha_i-c_i)/(2\bar{C})$, so the requests of the host lose at least $1/(2\bar{C})$ of satisfaction in total, that is $1/(2N\bar{C})$ of SI. An FPTAS for SI run with $\varepsilon<1/(2N\bar{C})$ would therefore decide BIN PACKING in time polynomial in $N$ and $\bar{C}$, a pseudo-polynomial algorithm, which a strongly NP-complete problem does not have unless P = NP. $\square$

*Remark* S5.7. The hardness comes from packing, not from orbits: it already holds inside one sub-slice. The variant of P-REC without links and cold starts that maximises the weight recovered with $s=1$ is a maximum-profit generalised assignment problem with bin-independent profits $w_r$ and item sizes $c^{\sharp}_{rk}$. General GAP is APX-hard [29]; whether this special structure keeps APX-hardness is open, so we claim no approximation result in either direction.

## S5.4 The price of home-first tiering

**Proposition S5.8** (Sub-slice-level tiering has bounded loss)**.** *If* 0*,* H *and* J *are solved exactly, then for every scenario and target $\sigma \in [0,1]$, $\mathrm{SI}(\mathrm{J})-\mathrm{SI}(\mathrm{S{\small UB}}(\sigma)) \leq 1-\sigma$.*

*Proof.* If 0 reaches $\mathrm{SI} \geq \sigma$, $\mathrm{S{\small UB}}(\sigma)$ returns it, and $\mathrm{SI}(\mathrm{J}) \leq 1$ (Lemma S3.3) bounds the loss by $1-\sigma$. Otherwise it returns H, whose first stage maximises SI over the same feasible set as J, so the loss is zero. $\square$

The bound is attained: take two affected requests with weights $\sigma$ and $1-\sigma$, a home sub-slice that can hold only the first at full satisfaction, and no home option but a fully satisfying cross-orbit option for the second; then $\mathrm{SI}(\mathrm{J})=1$ and $\mathrm{SI}(\mathrm{S{\small UB}}(\sigma))=\sigma$. Check V4 finds the bound attained on random instances for $\sigma=0.6$, 0.8 and 1. So $\sigma$ is a real lever: it states how much satisfaction the operator is prepared to give up to keep recovery inside the failed sub-slice. SATR-Sub, our heuristic version, is not covered by the proposition, but its measured loss stays within the bound (Section S9.2).

The literal reading of the rule takes the affected requests one at a time in arrival order, gives each a feasible home slot if one is free and otherwise a feasible slot in another sub-slice, and never revisits a decision. We call it FCFS-TIER. Its behaviour is clearest in the slot model, where the satisfaction of each option is a constant. Satisfaction is *threshold-based* when an option is acceptable for $r$ exactly if it reaches a target $\bar{s}$, and the objective is the weight (or number) of requests recovered on acceptable options.

**Theorem S5.9** (The slot model is polynomial)**.** *In the slot model:*

*(i) Without link constraints,* (S12) *is a maximum-weight bipartite b-matching between affected requests and hosts; its constraint matrix is totally unimodular, so it is solvable in polynomial time, for example as a minimum-cost flow.*

*(ii) Without link constraints and with threshold-based satisfaction, the sets of requests that can be recovered together are the independent sets of a transversal matroid on $\mathscr{A}$. Taking requests in non-increasing weight and keeping a request whenever an augmenting path admits it is optimal.*

*(iii) With a single binding link constraint, the slot problem is NP-hard.*

*Proof.* (i) The constraints of (S12) are the degree constraints of the bipartite graph between requests and hosts, with bounds 1 and $V_n$. The incidence matrix of a bipartite graph is totally unimodular, so the linear relaxation has integral optimal vertices, and the problem is a maximum-weight $b$-matching, solvable as a minimum-cost flow [19, 20].

(ii) Replace host $n$ by $V_n$ slots, each joined to the requests for which the host is acceptable. With threshold satisfaction, every acceptable option of $r$ is worth $w_r$, so the objective is the weight of the set of matched requests. The sets of requests that can be matched into the slots form a transversal matroid [21], and the greedy algorithm in non-increasing weight returns a maximum-weight independent set of any matroid [22]. Testing whether the kept set stays matchable when $r$ is added is one augmenting-path search from $r$ (Berge's theorem).

(iii) Take one host with $|\mathscr{A}|$ slots, a single link $e$ of capacity $B_e$ used by every option, and threshold satisfaction. Recovering a set $\mathscr{S}$ is feasible if and only if $\sum_{r \in \mathscr{S}} \beta_r \le B_e$, and the objective is $\sum_{r \in \mathscr{S}} w_r$: this is the 0–1 KNAPSACK problem, which is NP-hard [18]. □

**Proposition S5.10** (Price of literal tiering)**.** *In the slot model with threshold-based satisfaction and no link constraints:*

*(i)* FCFS-TIER *recovers at least half the maximum number of requests, for every arrival order;*

*(ii) the factor $\frac{1}{2}$ is tight: for every $t \ge 1$ it is attained on an instance with $2t$ slots;*

*(iii) in weighted terms, its recovered weight can be an arbitrarily small fraction of the optimum.*

*Proof.* (i) Replace hosts by slots. FCFS-TIER builds a matching $M$ that is maximal: if a request $r$ and a slot $u$ acceptable for it were both unmatched at the end, then $u$ was free when $r$ arrived, because slots are never released, so $r$ would have taken a slot. Let $M^*$ be a maximum matching. By maximality, every edge of $M^*$ has an endpoint covered by $M$, and each edge of $M$ covers two endpoints, so $|M^*| \le 2|M|$.

(ii) Take $t$ LEO slots and $t$ MEO slots, $t$ tolerant requests with home LEO that are acceptable on both, and $t$ tight requests with home LEO whose deadline excludes MEO. If the tolerant requests arrive first, they fill the LEO slots (home first), and all tight requests are lost: $t$ recovered against the $2t$ of the optimum, which puts the tolerant requests on MEO.

(iii) Take $t = 1$ in (ii) and give the tight request weight $\Gamma > 1$: FCFS-TIER recovers weight 1 against $\Gamma + 1$. □

Order is the culprit, not the home-first rule itself. The next result shows that in an important regime the right order repairs the rule completely. Feasibility is *nested* when all affected requests have options on the same hosts and every option's latency depends only on its host, $D_n = D_{p_k} + \delta_{rk}$, as for requests from one user region with warm VNFs. By Proposition S5.1, host $n$ is then acceptable for $r$ exactly when $D_n \le \vartheta_r$, where $\vartheta_r = T_r^{\max} - b_r \bar{s} - W_r/\bar{c}$ is the request's *latency slack*.

**Theorem S5.11** (Tightest-first recovery is optimal under nested feasibility)**.** *In the slot model with threshold-based satisfaction, nested feasibility and no link constraints, taking the affected requests in non-decreasing slack $\vartheta_r$ and giving each* any *free acceptable slot (in particular a home slot whenever one is free) recovers the maximum number of requests.*

*Proof.* Let $F_r$ be the set of slots acceptable for $r$. Nested feasibility gives $F_r \subseteq F_q$ whenever $\vartheta_r \le \vartheta_q$. Index the requests in processing order $r_1, r_2, \ldots$, so $F_{r_1} \subseteq F_{r_2} \subseteq \cdots$, and let $G$ be the greedy matching. We show by induction on $i$ that some maximum matching $O_i$ agrees with $G$ on $r_1, \ldots, r_i$; $O_0$ is any maximum matching. Suppose $O_{i-1}$ agrees with $G$ on the first $i-1$ requests and consider $r_i$.

- If $G$ leaves $r_i$ unmatched, every slot of $F_{r_i}$ was taken by $r_1, \ldots, r_{i-1}$, which $O_{i-1}$ places identically, so $O_{i-1}$ also leaves $r_i$ unmatched: take $O_i = O_{i-1}$.

- If $G$ gives $r_i$ slot $u$, then $u$ is not used by $r_1, \ldots, r_{i-1}$ in $G$, hence not in $O_{i-1}$. If $O_{i-1}$ gives $r_i$ a slot $u'$: when $u$ is free in $O_{i-1}$, move $r_i$ to $u$; when $u$ is used by a later request $r_j$, swap, so that $r_i$ takes $u$ and $r_j$ takes $u'$, which is acceptable for $r_j$ since $u' \in F_{r_i} \subseteq F_{r_j}$. If $O_{i-1}$ leaves $r_i$ unmatched, $u$ cannot be free in $O_{i-1}$ (adding $r_i$ on $u$ would contradict maximality), so it is used by a later request; give $u$ to $r_i$ and unmatch that request.

Each case gives a matching $O_i$ of the same size as $O_{i-1}$ that agrees with $G$ on $r_1, \ldots, r_i$. At $i = |\mathscr{A}|$, $O_i = G$, so $G$ is maximum. □

Theorem S5.11 justifies the slack-aware reading of the home-first rule: keep “home sub-slice first” as each request’s preference, but let the requests with the least latency slack choose first. Without nesting, or with unequal weights, no fixed order is known to be optimal, and the augmenting-path greedy of Theorem S5.9(ii) is the principled replacement. Both ideas reappear in SATR (Section S6).

## S5.5 Relaxation bounds

**Proposition S5.12** (Bound ordering)**.** *Let* $\mathrm{SI}^\star$ *be the optimum of* P-REC, $\mathrm{SI}^{\mathrm{P}}$ *the optimum of the continuous relaxation of the MISOCP (the perspective relaxation), and* $\mathrm{SI}^{\mathrm{OA}}$ *that of the linear relaxation of the outer-approximation MILP with any set of tangent cuts, and* $\mathrm{SI}^{\mathrm{OAM}}$ *the optimum of that MILP itself. Then* $\mathrm{SI}^\star \leq \mathrm{SI}^{\mathrm{P}} \leq \mathrm{SI}^{\mathrm{OA}}$ *and* $\mathrm{SI}^\star \leq \mathrm{SI}^{\mathrm{OAM}} \leq \mathrm{SI}^{\mathrm{OA}}$.

*Proof.* The first inequality holds because the continuous relaxation only drops integrality. For the second, let $\varsigma(c) = (a - W/c)/b$, which is concave for $c > 0$. By Proposition S5.5, a point of the perspective set with $x > 0$ satisfies $s \leq x\varsigma(c/x)$. Concavity gives $\varsigma(c/x) \leq \varsigma(\hat{c}) + \varsigma'(\hat{c})(c/x - \hat{c})$ for every $\hat{c} > 0$, and multiplying by $x$ yields the tangent cut $s \leq (\varsigma(\hat{c}) - \varsigma'(\hat{c})\hat{c})x + \varsigma'(\hat{c})c$. Points with $x = 0$ have $c = s = 0$ and satisfy every cut, and $c \geq (W/a)x$ holds on the perspective set because $Wx^2 \leq cy \leq cax$, as $y = ax - bs \leq ax$. So every point of the perspective relaxation satisfies every cut, and the linear relaxation is a superset of it. The same argument with $x \in \{0, 1\}$ shows that every feasible point of the MISOCP satisfies the cuts, so $\mathrm{SI}^\star \leq \mathrm{SI}^{\mathrm{OAM}}$, and a MILP is contained in its linear relaxation, so $\mathrm{SI}^{\mathrm{OAM}} \leq \mathrm{SI}^{\mathrm{OA}}$. □

Gurobi’s best bound on a stopped run is a further valid upper bound on $\mathrm{SI}^\star$, and it is the bound we report at scale (Section S9.3); on our simulator instances the two relaxations above are trivial in 29 of 30 E5 scenarios (Section S6.5).

# S6 Algorithms

Theorem S5.6 rules out an exact polynomial algorithm for P-REC unless $\mathrm{P} = \mathrm{NP}$, and the MISOCP, exact and as tight as possible per option (Proposition S5.5), is practical only up to moderate sizes (Sections S9.3 and S9.12). Section S5 also says how a heuristic should be built: the continuous part is solved exactly by water-filling, the slot model is solved by weight-ordered assignment with augmenting paths, and taking tight requests first repairs the home-first order.

**Design rule.** Every policy in this paper only chooses an *assignment*: an option $k \in \mathscr{K}_r$ or “drop” for each affected request. CPU is then always split by the water-filling rule of Proposition S5.3, which is the lexicographic optimum for that assignment. Policies therefore differ only in their assignment, and the gap of a policy to the optimum is pure assignment loss. All reported values come from this exact evaluation.

## S6.1 Primary placement

The pre-failure state is produced by a home-orbit greedy. Each arrival draws a deadline class (which sets $T_r^0$), a home sub-slice from the class’s home mix, and a CPU rate $c_r^0$ from a class-independent range. It goes to the home-sub-slice host with the least path latency $D < T_r^0$ whose residual CPU fits $c_r^0$ and whose feeder link has room for $\beta_r$, and its workload is set to $W_r = c_r^0(T_r^0 - D)$, so that $T_r^0 = W_r/c_r^0 + D$ holds by construction. A host that runs a VNF is warm for it. Arrivals continue until the offered CPU reaches a target share of the CPU reachable from the user clusters at that epoch (the *load*), or until 200 consecutive arrivals cannot be placed; the achieved load is recorded. Placed requests become incumbents or, after a failure, affected requests.

## S6.2 Slack-aware tiered recovery

SATR turns the home-first rule (recover at home first, then across orbits, and protect incumbents) into an algorithm whose choices follow Proposition S5.1 and Theorems S5.9 and S5.11. It has a construction phase and an improvement phase (Algorithms S1 to S4).

**Demand.** By Proposition S5.1, request $r$ needs $d_{rk}(s) = W_r/(a_{rk} - b_r s)$ to reach satisfaction $s$ on option $k$, with $d_{rk}(s) = \infty$ if $a_{rk} - b_r s \leq 0$ or the demand exceeds the host’s capacity. A request placed by the construction reserves $d_{rk}(s)$ on its host, plus the cold-start overhead $\theta_n$ if it opens a new instance. Incumbents reserve $c_q^0$ under hard protection and $c_q^\sharp$ otherwise; the construction never squeezes an incumbent below $c_q^\sharp$, but the local search may do so under degrade protection.

**Algorithm S1** SATR: top level

**Input:** instance (hosts, affected requests $\mathscr{A}$ with options, incumbents), tier variant, target $\sigma$

**Output:** an assignment $A : \mathscr{A} \to \mathscr{K} \cup \{\text{drop}\}$; CPU follows by water-filling

**if** variant = SUB **then**<br>
$\quad$ $A_0 \leftarrow \text{SATR}(0)$; **if** $\text{SI}(A_0) \geq \sigma$ **then return** $A_0$<br>
$\quad$ **return** SATR(H)<br>
**end if**<br>
$A \leftarrow$ CONSTRUCT(variant) $\triangleright$ Algorithm S2<br>
evaluate $A$ exactly: water-filling on every host (Proposition S5.3 and Lemma S5.4)<br>
$A \leftarrow$ LOCALSEARCH($A$, ejection over all options) $\triangleright$ Algorithm S4<br>
$A^* \leftarrow A$<br>
**for** $i = 1, \ldots, R$ **do** $\triangleright$ iterated restarts, fixed seed<br>
$\quad$ $A' \leftarrow A^*$; for each of 3 random recovered requests, apply the first feasible move to an option of its candidate list or to drop, in random order<br>
$\quad$ $A' \leftarrow$ LOCALSEARCH($A'$, ejection over candidate lists)<br>
$\quad$ **if** $\text{key}(A') \succ \text{key}(A^*)$ **then** $A^* \leftarrow A'$<br>
**end for**<br>
**return** $A^*$

**Construction (Algorithm S2).** SATR walks down a *ladder* $\mathscr{L}$ of satisfaction targets, 1, 0.75, 0.5, 0.25 and 0, so that CPU goes first to full recoveries. At each target it runs the tier stages of its variant: SATR-0 one stage with home options; SATR-J one stage with all options; SATR-H a home stage and then an all-options stage. Within a stage, unplaced requests are taken heaviest first (the greedy of Theorem S5.9(ii)), then those with the fewest options in the stage's option set $\mathscr{O}_r$ able to reach $s$, then those with the least time budget $\max_{k \in \mathscr{O}_r}(a_{rk} - b_r s)$: the tightest-first order of Theorem S5.11 (Algorithm S2, line 6). Each request goes to the fitting option of least demand plus cold-start overhead, ties broken by latency; least demand means least inflation (Proposition S5.1(iv)). Since $d_{rk}(s)$ decreases in $a_{rk}$, the least-demand option of one request is simply its fitting option of least latency plus start-up delay, unless a cold start's CPU overhead tips the balance. Inflation therefore matters less in choosing a request's own option than in deciding *which* request should move, which is the job of the displacement chains and the local search (Section S9.9).

**Displacement chains (Algorithm S3).** If no option fits, SATR searches a *displacement chain*: $r$ enters host $h$ by displacing a request $q$ already placed there, which moves to another of its stage options at its own target, possibly displacing a third request, and so on, over at most $L = 3$ hosts. The search is breadth-first: a host reached at one depth is not entered at a later depth, every chain that reaches a new host is extended, and no host appears twice on a chain. Among the shortest chains that fit, it executes the one that adds the least CPU. Incumbents are never displaced. In an all-options stage a displaced request may move to another orbit; since a loose request has small inflation, it is the one pushed out of the home sub-slice while the tight request takes its place. This is the “slack-aware” part. A chain is an augmenting path in the request–host graph, which is what makes Proposition S6.1 below hold; it is a sequence of moves inside the algorithm, unrelated to service function chains.

**Improvement (Algorithm S4).** The construction's assignment is scored exactly by water-filling. A local search then works on the exact lexicographic key $(\text{SI}, \sum w_r x_r, [\text{home count for H}], -\Omega)$, compared component by component with an absolute tolerance of $10^{-9}$. Its moves insert a dropped request, relocate a recovered one, or replace a recovered request by a dropped one on the same host; each move re-evaluates only the one or two hosts it touches. When none of these improves, an *ejection* move lets $r$ take an option on host $h$ while one request on $h$ moves to another option (or is dropped, if $r$ was dropped); this reaches swaps between two hosts and three-request cycles that single moves cannot reach, and is a variable-neighbourhood descent [30]. Finally an iterated local search [31] with $R = 10$ restarts escapes local optima: each restart starts from the best assignment, re-assigns 3 random recovered requests, each to the first feasible entry of a random permutation of its candidate options and “drop” (possibly its current option; a *kick*), and runs the local search again; a result is kept only if its key is better. The random choices use a fixed seed, so SATR is deterministic. Ejection moves are quadratic in the number of options, so in the restarts they use a *candidate list*: each request's 12 options of least full-satisfaction demand plus its two best home options. The first descent and all single moves use every option.

**Variants.** SATR-J, SATR-0 and SATR-H follow the tier variants of Section S4.2. SATR-Sub($\sigma$) runs SATR-0 and, only if its SI is below $\sigma$, SATR-H, mirroring SUB($\sigma$). We use $\sigma = 0.9$.

**Algorithm S2** CONSTRUCT(variant)

```
reserve incumbent CPU ($c_q^0$ under hard, $c_q^\sharp$ otherwise) and incumbent bandwidth on links
stages $\leftarrow$ (home) for 0; (all) for J; (home, all) for H
for $s \in \mathcal{L} = (1, 0.75, 0.5, 0.25, 0)$ do
    for each stage, with option sets $\mathcal{O}_r$ do
        $U \leftarrow$ unplaced requests with $\mathcal{O}_r \neq \emptyset$
        for $r \in U$ sorted by $\big(-w_r,\ |\{k \in \mathcal{O}_r : d_{rk}(s) < \infty\}|,\ \max_{k \in \mathcal{O}_r}(a_{rk} - b_r s)\big)$ do
            INSERT$(r, s, \mathcal{O})$    ▷ Algorithm S3
        end for
    end for
end for
return the placement
```

**Algorithm S3** INSERT$(r, s, \mathcal{O})$: direct placement or the shortest displacement chain

```
$F \leftarrow \{k \in \mathcal{O}_r :\ d_{rk}(s) + \text{overhead}(r, k) \leq \text{residual}(n_k) \text{ and links fit}\}$
if $F \neq \emptyset$ then place $r$ on $\arg\min_{k \in F}\big(d_{rk}(s) + \text{overhead}(r, k),\ D_{p_k}\big)$ with demand $d_{rk}(s)$; return placed
end if
layer $\leftarrow \{\langle (r, k, s, d_{rk}(s)) \rangle : k \in \mathcal{O}_r,\ d_{rk}(s) < \infty\}$; visited $\leftarrow$ their hosts
for $\ell = 2, \ldots, L$ do
    done, next $\leftarrow \emptyset$
    for each chain in layer, ending with $(x, k_x, s_x, d_x)$ on host $h = n_{k_x}$, whose links fit for $x$ do
        for each placed $q$ on $h$ not on the chain, with $\text{residual}(h) + d_q \geq d_x + \text{overhead}(x, k_x)$ do
            for $k_q \in \mathcal{O}_q \setminus \{\text{current}\}$ with $n_{k_q}$ not on the chain and $d_{qk_q}(s_q) < \infty$ do
                chain$'$ $\leftarrow$ chain $+ (q, k_q, s_q, d_{qk_q}(s_q))$
                if $q$ fits on $k_q$ then add chain$'$ to done else if $n_{k_q} \notin$ visited then add chain$'$ to next
            end for
        end for
    end for
    for chain $\in$ done, by increasing added CPU do    ▷ shortest chains first
        remove the displaced requests, place every chain member; if consistent then return placed else undo
    end for
    visited $\leftarrow$ visited $\cup$ end hosts of next; layer $\leftarrow$ next; if layer $= \emptyset$ break
end for
return not placed
```

**Algorithm S4** LOCALSEARCH$(A, \text{ejection scope})$ on the exact lexicographic key

```
for pass $= 1, \ldots, P$ ($P = 50$) do
    improved $\leftarrow$ false
    for each dropped $r$, by decreasing weight do    ▷ insert
        commit the best improving move $r \to k$, $k \in \mathcal{O}_r$, if any
    end for
    for each recovered $r$ do    ▷ relocate
        commit the best improving move $r \to k$, $k \in \mathcal{O}_r \setminus \{A(r)\}$, if any
    end for
    for each dropped $r$, by decreasing weight do    ▷ replace
        commit the best improving move $\{q \to \text{drop},\ r \to k\}$, $k \in \mathcal{O}_r$, $q$ on host $n_k$, if any
    end for
    if no move was committed in this pass then
        find the best improving ejection $\{r \to k,\ q \to k_q\}$ over $r$, $k$ in $r$'s scope, $q$ on $n_k$, $k_q$ in $q$'s scope (or drop if $r$ was dropped)
        if none then break else commit it
    end if
end for
return $A$
```

### S6.3 Guarantees of SATR

**Proposition S6.1** (Optimality in the slot model)**.** *Suppose that all feasible request–option pairs have the same demand at the top target, that there are no link constraints or cold starts, that the ladder is* $\{1\}$*, and that* $L \geq |\mathscr{N}|$*. Then the construction of* SATR*-J recovers a maximum-weight set of requests.*

*Proof.* With equal demand $d$, host $n$ offers $\lfloor (C_n - \text{incumbent load})/d \rfloor$ identical slots, and a set of requests can be placed exactly when it is matchable in the bipartite request–slot graph: this is the slot model of Section S4.4 with threshold satisfaction. A displacement chain is an augmenting path: $r$ takes a slot of host $h_1$ from $q_1$, $q_1$ takes a slot of $h_2$ from $q_2$, and the last request moves to a host with a free slot. Conversely, every augmenting path from $r$ can be shortened to one that visits each host at most once, because a path that returns to a host can skip the loop between the two visits. A breadth-first search over hosts that keeps one chain per reached host and allows chains over up to $|\mathscr{N}|$ hosts therefore finds a chain whenever an augmenting path from $r$ exists, and Algorithm S3, which extends every chain that reaches a new host, examines a superset of these chains. Hence request $r$ is placed if and only if the placed set plus $r$ is matchable. Requests are taken in non-increasing weight, so the construction is the greedy algorithm on the transversal matroid of Theorem S5.9(ii), which returns a maximum-weight independent set [21, 22]. □

Proposition S6.1 is the only optimality guarantee SATR carries. With elastic CPU, P-REC is strongly NP-hard and has no FPTAS (Theorem S5.6), and whether it has any constant-factor approximation is open; SATR is therefore measured against the exact MISOCP (Section S9). The default $L = 3$ is smaller than $|\mathscr{N}|$; the ablation of Section S9.9 measures its effect.

Proposition S6.1 and Theorem S6.2 below hold for different chain lengths. With $L \geq |\mathscr{N}|$, as Proposition S6.1 requires, Algorithm S3 can examine a number of chains exponential in $|\mathscr{N}|$, because it extends every chain that reaches a new host; the polynomial bound of Theorem S6.2 is for a fixed $L$. Keeping only one chain per newly reached host and depth, as in the search used in the proof of Proposition S6.1, would make both hold at once, with an insertion cost of $O(L|\mathscr{N}|mK)$; our implementation does not do this.

**Theorem S6.2** (SATR runs in polynomial time)**.** *Let* $K$ *be the largest number of options of an affected request, let* $m \geq 2$ *bound the number of requests that can be on one host,* $m = \max_{h \in \mathscr{N}} \big( |\mathscr{I}_h| + |\{r \in \mathscr{A} : n_k = h \text{ for some } k \in \mathscr{K}_r\}| \big)$*, and let every path cross* $O(1)$ *capacitated links. With the ladder length, the chain length* $L = 3$*, the pass cap* $P$*, the number of restarts* $R$*, the kick size and the candidate-list size fixed,* SATR *(every variant) runs in time*

$$O\big(|\mathscr{E}| + |\mathscr{N}| m \log m + |\mathscr{A}| \log |\mathscr{A}| + |\mathscr{A}| m^2 K^3 \log(mK)\big).$$

*Proof.* We bound each part, counting elementary operations; a path has $O(1)$ capacitated links in our model (one feeder link), so a link check is $O(1)$.

*Water-filling.* By Lemma S5.4, evaluating one host costs $O(m \log m)$. The initial evaluation of all hosts costs $O(|\mathscr{N}| m \log m)$, initialising the link loads $O(|\mathscr{E}| + |\mathscr{N}| m)$, and building the candidate lists $O(|\mathscr{A}| K \log K)$.

*Construction.* For each of the $O(1)$ targets and stages, computing the ordering keys costs $O(|\mathscr{A}| K)$ and sorting $O(|\mathscr{A}| \log |\mathscr{A}|)$. For one request, the direct check costs $O(K)$. In the chain search, a chain at depth $\ell$ is extended by at most $m$ requests on its end host, each with at most $K$ options, so depth $\ell$ holds at most $K(mK)^{\ell-1}$ chains and the search up to depth $L = 3$ examines $O(K + mK^2 + m^2K^3) = O(m^2K^3)$ chains, each in $O(1)$. Sorting the finished chains by added CPU costs $O(m^2K^3 \log(mK))$. Executing a chain touches at most $L$ requests and hosts, and checking its consistency needs only those hosts and their links, so each attempt costs $O(1)$ and at most $O(m^2K^3)$ attempts are made. One insertion therefore costs $O(m^2K^3 \log(mK))$, and the construction $O(|\mathscr{A}| K + |\mathscr{A}| \log |\mathscr{A}| + |\mathscr{A}| m^2K^3 \log(mK))$.

*Local search.* A move touches at most two hosts, so evaluating it costs $O(m \log m)$. In one pass, insert and relocate evaluate $O(|\mathscr{A}| K)$ moves, replace $O(|\mathscr{A}| Km)$ moves, and ejection $O(|\mathscr{A}| KmK)$ moves (with candidate lists of fixed size the last factor $K$ becomes a constant, which only lowers the bound). One pass therefore costs $O(|\mathscr{A}| K^2m^2 \log m)$, and with at most $P$ passes so does the descent.

*Restarts.* Each of the $R$ restarts reloads the best assignment ($O(|\mathscr{N}| m \log m)$), applies a kick ($O(Km \log m)$) and runs one local search ($O(|\mathscr{A}| K^2m^2 \log m)$).

*Sum.* The total is $O(|\mathscr{E}| + |\mathscr{N}| m \log m + |\mathscr{A}| K \log K + |\mathscr{A}| \log |\mathscr{A}| + |\mathscr{A}| m^2K^3 \log(mK) + |\mathscr{A}| K^2m^2 \log m)$. Since $K \log K \leq m^2K^3 \log(mK)$ and $K^2m^2 \log m \leq m^2K^3 \log(mK)$, this is the stated bound. SATR-Sub runs at most two variants, which changes only the constant. □

*Remark* S6.3 (Implementation). Our Python prototype re-checks every host and link after executing a chain instead of only the touched ones. This changes no decision, but adds a factor $O(|\mathscr{N}| + |\mathscr{E}|)$ to each chain attempt that fails; the bound of Theorem S6.2 is for the algorithm as stated. In the simulator, $|\mathscr{A}| \approx 18$ and $K \approx 40$ with one failed site, and a 2-CPU ground host carries at most 20 incumbents, since every pre-failure rate is at least 0.1.

## S6.4 Complexity of exact branch and bound

**Proposition S6.4** (Worst case of exact branch and bound)**.** *Let $B = |\mathscr{A}|K + |\mathscr{N}||\mathscr{J}|$ be the number of binary variables of the MISOCP, so that the model has $O(B + |\mathscr{I}| + |\mathscr{E}|)$ variables, constraints and cones. Branch and bound with an interior-point SOCP solver at each node solves* P-REC *to accuracy $\eta$ in $O\big(2^B (B + |\mathscr{I}| + |\mathscr{E}|)^{3.5} \log(1/\eta)\big)$ time in the worst case, which is $O(2^B B^{3.5} \log(1/\eta))$ when $|\mathscr{I}| + |\mathscr{E}| = O(B)$; by Theorem S5.6 no exact algorithm runs in polynomial time unless P = NP.*

*Proof.* The branching tree on $B$ binaries has at most $2^{B+1} - 1$ nodes. Each node solves the continuous relaxation after eliminating the variables fixed by branching: an SOCP with $O(B + |\mathscr{I}| + |\mathscr{E}|)$ variables, constraints and three-dimensional cones (degrade protection adds one cone per incumbent). Assuming it is strictly feasible, as interior-point complexity bounds require, an interior-point method needs $O(\sqrt{B + |\mathscr{I}| + |\mathscr{E}|} \log(1/\eta))$ iterations, each solving a linear system of that size in $O\big((B + |\mathscr{I}| + |\mathscr{E}|)^3\big)$ time [11]. Multiplying gives the bound for one lexicographic stage, and the number of stages is a constant. □

The bound describes plain branch and bound, not Gurobi, which adds presolve, cutting planes and outer approximation; its worst case is also exponential unless P = NP. In practice Gurobi solves one-site scenarios in seconds and, on three-site scenarios, hits its 120 s per-stage limit in 7 of 10 (in the SI stage in 3 of 10; Section S9.3).

## S6.5 LP rounding

The continuous relaxation of the outer-approximation model (Section S4.3), with $x$ and $z$ in $[0, 1]$ and 24 tangent cuts per option on a geometric grid between $W/a$ and the full-satisfaction rate, is a sparse linear programme that HiGHS solves without a commercial licence. The LPR heuristic takes requests in decreasing $\max_k x_{rk}$ (ties by weight), and gives each the first option, in decreasing $x_{rk}$, that keeps the assignment feasible. LPR+LS adds the local search of SATR. On the 30 E5 scenarios with OPT (one failed site at 80% load), the perspective and LP relaxations agree to within $1.1 \times 10^{-6}$ but are nearly always trivial: the perspective bound equals 1 in 29 of them and lies on average 0.042 (at most 0.136) above $\mathrm{SI}^\star$ (`analysis_relaxations.py`). The cause is atomic placement, which a relaxation can split across hosts, not the cuts. At scale we therefore report Gurobi's bound.

## S6.6 Baselines

By the design rule, every baseline also receives the water-filling CPU split. The VNE-style baselines treat a request as a VNF of fixed flavour: they choose hosts as if it is redeployed with its pre-failure CPU $c_r^0$, and option $k$ is a candidate only if $c_r^0$ fits the host and meets the deadline, $W_r/c_r^0 + D_{p_k} + \delta_{rk} \leq T_r^{\max}$. Since every candidate meets the deadline with $c_r^0$, and the water-filling gives each request at least its minimum rate, these baselines never miss a deadline on a request they recover. The adaptations are ours: they keep the decision rule of each source and change only what recovery in a multi-orbit slice requires.

**NOREC** drops every affected request ($\mathrm{SI} = 0$ under hard and reclaim protection).

**SAMESUB** the best home-only recovery, SATR-0: the first tier of the home-first rule on its own.

**FCFS** literal per-request tiering: requests in arrival order; candidates in the order home before other orbits, then by latency; first fit with demand $c_r^0$; decisions are never revisited (Proposition S5.10).

**NEAREST** after Jia et al. [32]: deferred acceptance [33]. Requests propose to their candidates in increasing latency, with no tiers; each host keeps, in the order of decreasing weight and then increasing $c^0$, the proposals that fit with their cold-start overheads and rejects the rest, which propose to their next candidate. Link capacities are then enforced by admitting requests in decreasing weight.

**ROUTEONLY** after Guo et al. [34]: an integer programme over the deadline-feasible request–option pairs that maximises the number of protected requests under link capacity, with a tie-break of weight $10^{-3}$ on the path latency divided by its largest value, ignoring compute contention. At deployment, hosts admit the chosen requests' fixed flavours in priority order, and requests that do not fit are dropped.

**SAST** after SAST-VNE [26]: high-priority requests ($w = 3$) are re-mapped first by shortest path; the rest by the LP relaxation of the load-balancing objective of its eq. (1), with the migration terms constant here and SAST-VNE's constraint that every request be mapped replaced by a bonus of $1000\,w_r$ for each request served; each takes its largest-$x$ candidate if it fits, and the others are discarded.

**LPR, LPR+LS** LP rounding (Section S6.5).

**OPT** the exact MISOCP (Section S4.2) with the same lexicographic stages, solved by Gurobi.

Table S2: Teleport sites. Precision is that of the public source; a few kilometres of error change latencies by under 0.05 ms.

| Site | Country | Lat. (°) | Lon. (°) | Source and precision |
|---|---|---|---|---|
| Warkworth | New Zealand | −36.43 | 174.67 | former NZPO earth station; station-level |
| Dubbo | Australia | −32.26 | 148.60 | Pivotel teleport, SES O3b gateway; town-level |
| Hume | Australia (ACT) | −35.40 | 149.17 | Optus earth station; station-level |
| Aflenz | Austria | 47.55 | 15.24 | A1 Teleport; village-level |
| Raisting | Germany | 47.90 | 11.11 | Raisting Earth Station; station-level |
| Bengaluru | India | 12.97 | 77.59 | STPI teleports; city-level |

# S7 Simulation Framework

Scenarios are built from orbital geometry, not from synthetic latency tables. Appendix SC lists every parameter with its unit and source.

## S7.1 Design principles

1. *Geometry first.* Path latencies come from satellite positions and the slant range (S1); 3GPP latency targets are used only as a cross-check (Section S7.8).
2. *Parameter files.* Every experiment parameter lives in a configuration file with a unit and a source tag: *standard* (3GPP, WGS-84, SI), *paper* (a cited source), *derived* (computed from other entries) or *synthetic* (a modelling choice, with its reason). The loader rejects an untagged number. Only the solver settings of Section S4.2 are fixed in the code.
3. *Matched scenarios.* A scenario is a function of its seed alone: epoch, primary placement and failure. Every policy runs on the same scenarios, which makes paired tests possible.
4. *Same instance type as the theory.* The exact solvers and all algorithms run unchanged on the instance of Section S3 that a scenario produces.

## S7.2 Constellations

The Earth is a sphere of radius $R_E = 6{,}371\,\text{km}$, the value used for slant ranges in TR 38.811 [4]. Orbits are circular two-body orbits, and positions are rotated into an Earth-fixed frame at $\omega_E = 7.2921159 \times 10^{-5}$ rad/s (WGS-84). Over the one-day horizon used here, perturbations such as the Earth's oblateness ($J_2$) shift positions by far less than the coverage scale and are omitted.

- **LEO**: a Walker-delta shell $53^\circ{:}50/5/1$ at 1,200 km, 5 planes of 10 satellites. Altitude and size are those of the LEO failure-recovery study of Guo et al. [34], so that the route-only baseline is comparable. Plane $u \in \{0, \ldots, 4\}$ has right ascension $2\pi u/5$, and satellite $v \in \{0, \ldots, 9\}$ of plane $u$ starts at argument of latitude $2\pi v/10 + 2\pi F u/50$. Guo et al. use a Telesat-like shell with inclination $37.4^\circ$ and phasing $F = 0$ (their Fig. 2); our $53^\circ$ and $F = 1$ were chosen before we checked, and all reported results use them. Their exact shell is a robustness cell of X3 (Section S9.7). Each satellite has four +Grid ISLs. A 550 km shell is a robustness run (Section S9.7).
- **MEO**: 12 equally spaced satellites in an equatorial ring at 8,062 km, the O3b orbit; period 287.6 min.
- **GEO**: three slots at $64^\circ$E, $105^\circ$E and $150^\circ$E over the service region. The orbit radius is derived as $(\mu_E/\omega_E^2)^{1/3} = 42{,}164\,\text{km}$, so that the satellites stay fixed over the Earth. This is 35,786 km above the equatorial radius of 6,378.137 km but 35,793 km above the 6,371 km sphere; storing the textbook altitude would contradict the model's own Earth.

A satellite is visible from a ground point above the $10^\circ$ elevation mask.

## S7.3 Sites, users and hosts

**Teleport sites.** Six real teleport or earth-station sites host gateways (Table S2). The four countries India, Australia, New Zealand and Austria span South Asia, Oceania and Europe. Raisting and Hume were added so that a regional outage takes out two sites in one region; with four widely separated sites, F3 would reduce to a single-site F1. Each site hosts one ground data centre per sub-slice (2.0 CPU each), so a site failure removes capacity from all three orbits at once, which is the realistic correlation.

**Users and on-board hosts.** Requests originate in seven user clusters: Delhi, Mumbai, Singapore, Perth, Sydney, Auckland and Vienna. Every satellite carries an on-board host (0.25 CPU on LEO, 0.5 on MEO and GEO). In total there are 18 ground hosts (36 CPU) and 65 on-board hosts (20 CPU). Each host has a warm instance of each of the three VNF types with probability 0.6, and running a VNF after primary placement makes a host warm for it. A cold start costs $\theta = 0.05$ CPU and $\tau^{\text{inst}} = 0.03$ s; Section S9.7 raises the delay to 1 s.

## S7.4 Paths and latency

For each user cluster and host, the simulator takes the path of least propagation distance under the following rules; the per-satellite delay of the latency formula below does not enter this choice.

- *Ground host of the LEO sub-slice:* user → a visible LEO satellite → ISLs → a satellite visible from the site → site, by Dijkstra's algorithm on distances over the +Grid graph.
- *Ground host of the MEO or GEO sub-slice:* a bent pipe through one satellite of that orbit visible from both the user and the site.
- *On-board host:* user → the host satellite, directly or, on LEO, over the shortest-distance ISL route if it has at most two ISL hops.

The latency (S2) of a path of length $\Lambda$ through $N_s$ satellites is

$$D = \chi\big(\Lambda/c_{\mathrm{L}} + 1\,\text{ms} \times N_s\big) + 0.5\,\text{Mbit}/100\,\text{Mbit/s},$$

with $\chi = 2$: request and response. This is a modelling decision; Section S9.7 repeats the main experiment with one-way latency. Ground paths use the feeder link of their site and orbit, with a capacity of 500 Mbit/s available to the slice; on-board paths use no capacitated link. Each affected request is offered every available host that its user can reach, with that path: 38.6 options per affected request on average, 12.7 of them at home, in the 100 one-site scenarios (`analysis_options.py`).

## S7.5 Requests and primary placement

Every request draws its user cluster and VNF type uniformly, a pre-failure CPU rate $c^0 \in [0.1, 0.5]$, a weight $w \in \{1, 2, 3\}$, a bandwidth in $[5, 30]$ Mbit/s and a deadline factor $T^{\max}/T^0 \in [1.4, 3]$, all uniformly and from the same ranges whatever its class; $\varepsilon = 0.1$. Classes differ only in their deadline regime and home mix: *sub-second* requests ($T^0 \in [0.15, 0.4]$ s) have homes 60% LEO and 40% MEO, since a GEO round trip of about 0.5 s exceeds $T^0$ (Corollary S5.2); *second-scale* requests ($T^0 \in [1, 5]$ s, the 5 s example of Example S1.1) have homes 30% LEO, 30% MEO and 40% GEO. Each class makes up half of the arrivals. The workload follows from the primary host, $W = c^0(T^0 - D^0)$.

The common CPU range keeps the classes from also differing in CPU size, which would confound the deadline experiment with request size; E4b removes the remaining home-mix difference.

Primary placement (Section S6.1) fills hosts until the offered CPU reaches a target share of the CPU reachable from the user clusters at that epoch. Measured against total CPU instead, satellites visible to no user would count as capacity, and the load could not exceed about 80%. The default operating point is 80%: at 60%, good policies recover almost fully and cannot be told apart. At 80% a scenario has about 152 requests.

## S7.6 Failures

**F1** $k$ random sites ($k = 1, 2, 3$ of 6) become unavailable, with all their per-orbit hosts; 17.7 requests are affected on average when $k = 1$.

**F3** Every site within 1,500 km of a centre becomes unavailable. The centre is drawn among the sites that have another site within that radius, so F3 always takes out two sites (Aflenz and Raisting, or Dubbo and Hume).

**F2** One satellite of a given orbit becomes unavailable. It is drawn uniformly among the satellites of that orbit that carry at least one request at the epoch, as its on-board host or on its path; a satellite carrying nothing would affect no request. All paths are recomputed without it: LEO paths route around it, and MEO or GEO bent pipes switch to another satellite seen by both ends, if one exists. Requests hosted on it or routed through it are affected, with every available host reachable over the new paths as an option (their own host included, if still reachable); all other requests are incumbents on their unchanged paths. Hosts keep their warm instances, and link capacities are unchanged. The epoch, placement and seed are those of the matching F1 scenario.

In every class, incumbents are under reclaim protection unless stated otherwise.

Table S3: Checks of the simulator (`verify_geo.py`; all pass).

| Check | Outcome |
| --- | --- |
| G1 | slant range (S1) equals the vector distance to $1.8 \times 10^{-15}$ relative, over 3,648 visible pairs |
| G2 | GEO radius 42,164.17 km (35,786.0 km above 6,378.137 km); positions fixed in the Earth frame |
| G3 | MEO period 287.6 min (five per day); LEO period 109.3 min |
| G4 | one-way bent-pipe propagation at the $10^\circ$ mask: LEO 8.0–20.9 ms, MEO 53.8–79.3 ms, GEO 238.8–270.8 ms, within the TS 22.261 targets of 35, 95 and 285 ms |
| G5 | +Grid topology: degree 4, connected, in-plane link lengths constant |
| G6 | incumbents satisfy $T^0 = W/c^0 + D^0$ exactly on surviving hosts (80 scenarios, 12,228 requests) |
| G7 | no affected request is offered a failed host (2,126 affected requests) |
| G8 | the same seed reproduces the same scenario |
| G9 | the link budget (S16) reproduces the C/N of TR 38.821 Table 6.1.3.3-1 (GEO at $12.5^\circ$, LEO-600 at $30^\circ$) within 0.063 dB |
| G10 | every path's service link is no longer than the path and above the elevation mask |

## S7.7 Link budget for evaluation

Link quality is reported, never optimised: SNR and packet errors stay out of the recovery model. For each service we evaluate the Ka-band (20 GHz) service downlink from the first satellite of its path to a VSAT user terminal with the Set-1 link budget of 3GPP TR 38.821 [5], clear sky. Per MHz of bandwidth the bandwidth cancels, and

$$\frac{C}{N} = \mathrm{EIRP}_{\mathrm{MHz}} + \frac{G}{T} - \mathrm{FSPL}(d) - \frac{A_z}{\sin\phi} - A_{\mathrm{sc}}(\phi) - k_{\mathrm{B}} - 60 \quad [\mathrm{dB}], \tag{S16}$$

with the satellite EIRP density of TR 38.821 (LEO-1200: 10 dBW/MHz; GEO: 40 dBW/MHz), a VSAT $G/T$ of 15.86 dB/K (from the standard's antenna gain, antenna temperature and noise figure), free-space loss over the slant range $d$, gaseous absorption $A_z/\sin\phi$ with $A_z = 0.25$ dB, tropospheric scintillation $A_{\mathrm{sc}}(\phi)$ from TR 38.811 [4], and $k_{\mathrm{B}} = -228.6$ dBW/K/Hz. TR 38.821 has no MEO parameters. Its EIRP densities scale with altitude squared (equal flux at nadir): $10 + 20\log_{10}(h/1200)$ gives 4.0 for LEO-600 and 39.5 for GEO against the tabulated 4 and 40, so we give MEO $10 + 20\log_{10}(8062/1200) = 26.5$ dBW/MHz. Feeder links are ideal and ISLs error-free, so a path's BER is its service link's. We report uncoded QPSK, $\mathrm{BER} = Q(\sqrt{C/N})$: raw link quality before error correction, without adaptive coding and modulation or retransmission. At the elevations our users see, about $32^\circ$ for LEO and $46^\circ$ for GEO on average over the E14 snapshots, LEO's C/N is well below GEO's.

## S7.8 Validation

Table S3 lists the ten checks of the simulator. Check G4 is also the latency cross-check: one-way bent-pipe propagation at the $10^\circ$ mask is within the TS 22.261 targets of 35, 95 and 285 ms [1], so the targets bound one-way latency, and counting the round trip is a separate decision.

# S8 Evaluation Method

**Scenarios and cells.** A *scenario* is one seed: an epoch drawn uniformly over one day, a primary placement and a failure. A *cell* is a setting of the parameters (failure class and size, load, deadline mix, protection mode, and so on), and every cell is run on the same seeds, 100 unless stated otherwise. Seeds whose failure affects no request are skipped, which happens only at low load. Every policy runs on every scenario of a cell, so all comparisons are paired. The default cell is one random site failure (F1) at 80% load under reclaim protection. Table S4 lists the experiments; E1–E5 and E14 form the main study, and X1–X5 extend it.

**Statistics.** For each policy and cell we report the mean SI with its bootstrap 95% confidence interval and compare the policy with the reference SATR-Sub(0.9) by a two-sided Wilcoxon signed-rank test with the rank-biserial correlation as effect size (Section S2.7). “Significant” means $p < 10^{-3}$. We also report the share of affected requests recovered, the share recovered in another orbit (*cross-orbit*) and the runtime.

**The exact optimum.** OPT is the lexicographic MISOCP of Section S4.2 solved by Gurobi. It runs on a subset of the seeds of a cell for runtime reasons, so its mean is not comparable with the means of other policies over all seeds; every comparison with OPT is made on the common seeds. Each stage has a time limit (60 s in E5, X3 and X5; 120 s in X1). A stage that does not end optimal is logged and the run is flagged, and we report how many runs were flagged.

Table S4: Experiments. Scenarios per cell in brackets. “E5 set”: OPT, SATR-Sub, SATR-J, LPR+LS, SAMESUB, FCFS, NEAREST, ROUTEONLY, SAST, NOREC. “Sweep set”: SATR-Sub, SATR-J, SAMESUB, FCFS, NOREC.

| ID | Question | Cells | Policies |
| --- | --- | --- | --- |
| E5 | policies | default (100) | E5 set; OPT on 30 seeds |
| E1 | failure severity | F1 with 1, 2, 3 sites; F3 (100 each) | sweep set |
| E2 | pre-failure load | 0.2, 0.35, 0.5, 0.65, 0.8, 0.9 (69–100) | sweep set |
| E4 | deadline regime | sub-second share 0, 0.25, …, 1, own home mixes (100) | sweep set |
| E4b | deadline regime | as E4 with a common LEO/MEO home mix (100) | sweep set |
| E14 | load trace | 25 snapshots, load $0.5 \rightarrow 0.9 \rightarrow 0.5$, a site fails at snapshot 4 (30 runs) | sweep set and no failure |
| X1 | certified optimality gaps | F1 with 1 (30), 2 (10), 3 (10) sites; F3 (10); 120 s per stage | OPT, SATR-J, SATR-Sub, LPR+LS, SAMESUB |
| X2 | ablation and sensitivity of SATR | default (100): 8 ablations; sweeps of chain length, restarts, candidate list and $\sigma$ | SATR-J and SATR-Sub variants |
| X3 | protection modes, robustness | hard, reclaim, degrade; 550 km LEO; LEO shell of Guo et al.; one-way latency; $\varepsilon = 0.05, 0.2$; $\tau^{\text{inst}} = 1$ s (100 each) | E5 set; OPT on 20 seeds |
| X4 | link-quality-aware filter | E14 runs after the failure; C/N floors 6–9 dB, relative margins 0–2 dB (30 runs) | SATR-Sub, SATR-J |
| X5 | satellite failure (F2) | failed satellite in LEO, MEO or GEO (100 each) | E5 set; OPT on 20 seeds |

**Certified gaps.** When Gurobi stops at a time limit, its best solution $\text{SI}^{\text{best}}$ and best bound $\text{SI}^{\text{bound}}$ still bracket the optimum, $\text{SI}^{\text{best}} \leq \text{SI}^{\star} \leq \text{SI}^{\text{bound}}$. The gap of a policy $p$ therefore lies in the interval $[\text{SI}^{\text{best}} - \text{SI}_p,\ \text{SI}^{\text{bound}} - \text{SI}_p]$, and the upper end is a provable gap. X1 reports both ends.

**Platform.** All runs used one laptop with an Intel Core i3-1215U (8 logical CPUs), Python with NumPy, SciPy (HiGHS) and NetworkX, and Gurobi 13.0.3. E1–E5 ran one scenario at a time per process, with Gurobi’s default thread count (E1’s four cells in four parallel processes); E14 ran its runs in 8 worker processes; X2–X5 ran in 8 worker processes with one Gurobi thread each, and X1 in 4 workers with 2 threads each. Most runtimes are therefore measured under contention and are higher than on a dedicated core; they are comparable within an experiment, not across machines. SATR is a Python prototype; no part of it is compiled.

# S9 Results

Unless stated otherwise, a cell has 100 matched scenarios with one site failure (F1) at 80% load under reclaim protection; SI is a mean with its bootstrap 95% CI; and “significant” means a paired Wilcoxon test against SATR-Sub(0.9) with $p < 10^{-3}$ (Section S8).

## S9.1 Validation against exact optima on random instances

Before the simulator, every policy was compared with the exact optimum on random instances: exhaustive enumeration with exact water-filling on 240 small instance–mode pairs (three orbits, one or two hosts per orbit, three affected requests, up to two incumbents; SATR-0 against the home-only optimum), and the Gurobi MISOCP on 120 medium pairs with 6–8 affected requests and 1–3 incumbents (Table S5). SATR-J is optimal on all small pairs and on 87.5% of the medium ones, with a mean gap of 0.002. The restart budget of SATR was tuned on these medium instances, so the independent checks are the comparisons with OPT in the multi-site cells of X1, the non-default cells of X3 and in X5 (Section S10.3).

## S9.2 Policies (E5)

Scenarios of the default cell have 151.7 requests on average at an achieved load of 0.80, and the failed site affects 17.7 of them. Table S6 compares all policies.

1. SATR *is near-optimal.* SATR-J is on average 0.0008 SI below the exact optimum, at most 0.0054, and matches it (within $10^{-5}$) on 17 of 30 scenarios.

2. *The home-first rule has a small, bounded price.* SATR-Sub(0.9) keeps 73% of recovered requests in their home sub-slice (SATR-J: 30%) and gives up 0.016 SI against SATR-J over the 100 scenarios. Its gap to OPT is at most 0.0802, within the $1 - \sigma = 0.1$ of Proposition S5.8, which was proved for exact solves.

Table S5: Share of random instances solved optimally and mean and maximum SI gap to the exact optimum. Small: enumeration, 240 pairs. Medium: Gurobi MISOCP, 120 pairs.

| | small | | | medium | | |
|---|---|---|---|---|---|---|
| Policy | optimal | mean | max | optimal | mean | max |
| SATR-J | 100% | 0.000 | 0.000 | 87.5% | 0.002 | 0.086 |
| SATR-H | 100% | 0.000 | 0.000 | 86.7% | 0.001 | 0.044 |
| LPR+LS | 97.1% | 0.003 | 0.184 | 60.8% | 0.014 | 0.163 |
| LPR | 69.2% | 0.030 | 0.622 | 9.2% | 0.104 | 0.812 |
| NEAREST | 45.0% | 0.200 | 1.000 | 1.7% | 0.222 | 0.543 |
| FCFS | 46.2% | 0.216 | 1.000 | 5.0% | 0.304 | 0.676 |
| SAST | 30.0% | 0.257 | 1.000 | 0% | 0.296 | 0.654 |
| SAMESUB | 27.5% | 0.229 | 0.843 | 0% | 0.404 | 0.695 |
| ROUTEONLY | 17.5% | 0.352 | 1.000 | 0% | 0.523 | 0.813 |

Table S6: E5. Left: all 100 scenarios (recovered = share of affected requests recovered; cross-orbit = share of recovered requests placed in another orbit; time per scenario). Right: gap to OPT on the 30 scenarios where it was computed, every lexicographic stage optimal; “optimal” counts scenarios where the policy’s SI is within $10^{-5}$ of OPT’s, the SI tolerance of the lexicographic stages.

| Policy | SI [95% CI] | recovered | cross-orbit | ms | gap mean / max | optimal |
|---|---|---|---|---|---|---|
| SATR-J | 0.949 [0.940, 0.958] | 0.99 | 0.70 | 2,732 | 0.0008 / 0.0054 | 17/30 |
| LPR+LS | 0.948 [0.938, 0.957] | 0.99 | 0.70 | 2,500 | 0.0037 / 0.049 | 14/30 |
| SATR-Sub(0.9) | 0.933 [0.925, 0.941] | 0.99 | 0.27 | 2,217 | 0.027 / 0.080 | 8/30 |
| SAMESUB | 0.865 [0.851, 0.879] | 0.95 | 0.00 | 494 | 0.083 / 0.204 | 0/30 |
| NEAREST | 0.669 [0.643, 0.695] | 0.65 | 0.71 | 4.5 | 0.296 / 0.573 | 0/30 |
| FCFS | 0.645 [0.619, 0.673] | 0.67 | 0.36 | 4.1 | 0.310 / 0.575 | 0/30 |
| SAST | 0.564 [0.538, 0.590] | 0.52 | 0.65 | 13.5 | 0.398 / 0.629 | 0/30 |
| ROUTEONLY | 0.047 [0.037, 0.057] | 0.04 | 0.33 | 11.7 | 0.906 / 0.992 | 0/30 |
| NOREC | 0 | 0 | – | – | 0.958 / 1.000 | 0/30 |
| OPT (30 seeds) | 0.958 [0.945, 0.970] | 0.99 | 0.71 | 5,760 | – | – |

3. *Cross-orbit escalation is worth 0.07 SI* over the best home-only recovery (SATR-Sub against SAMESUB), and every escalating SATR variant recovers 99% of the affected requests.

4. *Fixed-demand recovery loses 0.26 to 0.89 SI.* The VNE-style baselines choose hosts as if each request kept its old CPU, so they cannot trade CPU for latency (Proposition S5.1); they recover only 52–67% of the affected requests. ROUTEONLY, which ignores compute contention altogether, sends almost every request to the nearest host, which is already full, and recovers 4%.

All differences to SATR-Sub are significant (SATR-J and LPR+LS: $p < 10^{-7}$, $r_{\text{rb}} \geq 0.74$; OPT, on its 30 scenarios: $p = 5 \times 10^{-7}$, $r_{\text{rb}} = 0.99$; all others $p < 10^{-11}$, $r_{\text{rb}} = -1$).

## S9.3 Certified optimality gaps at larger failures (X1)

E5 compares SATR with OPT only for one failed site. X1 measures the certified gap of Section S8 as failures grow, including scenarios where Gurobi cannot prove optimality, on the cells of Table S4 (the one-site cell uses the first 30 E5 scenarios); scenarios have 153–156 requests on average (138–167 in single scenarios) at 80% load.

Figure S2 and Table S7 show four results.

1. *The one-site cell reproduces E5 exactly*: the same 30 scenarios give the same optima and the same gaps (SATR-J 0.0008 on average, at most 0.0054), and every SI stage is proved optimal.

2. *The gap of* SATR *grows with the size of the failure, but stays small and certified.* SATR-J is on average 0.008 below the optimum with two failed sites, and provably within 0.014 on average (at most 0.025) with three; relative to the optimum this is about 1.7%. In these larger cells SATR rarely hits the optimum exactly (1 of 10 scenarios with two sites, none with three). The “within 0.001 SI of the optimum on average” of E5 therefore holds for a single site failure; for multi-site failures it becomes “within about 0.01”.

3. *Gurobi’s bound is tight where it stops.* In the six scenarios where the SI stage hit its limit, Gurobi’s own remaining gap (bound minus best) is 0.0042 on average for three sites and 0.0017 for F3 (at most 0.0048), so the certified intervals are narrow: averaged over a cell, the upper and lower ends in Table S7 differ by at most 0.0013.

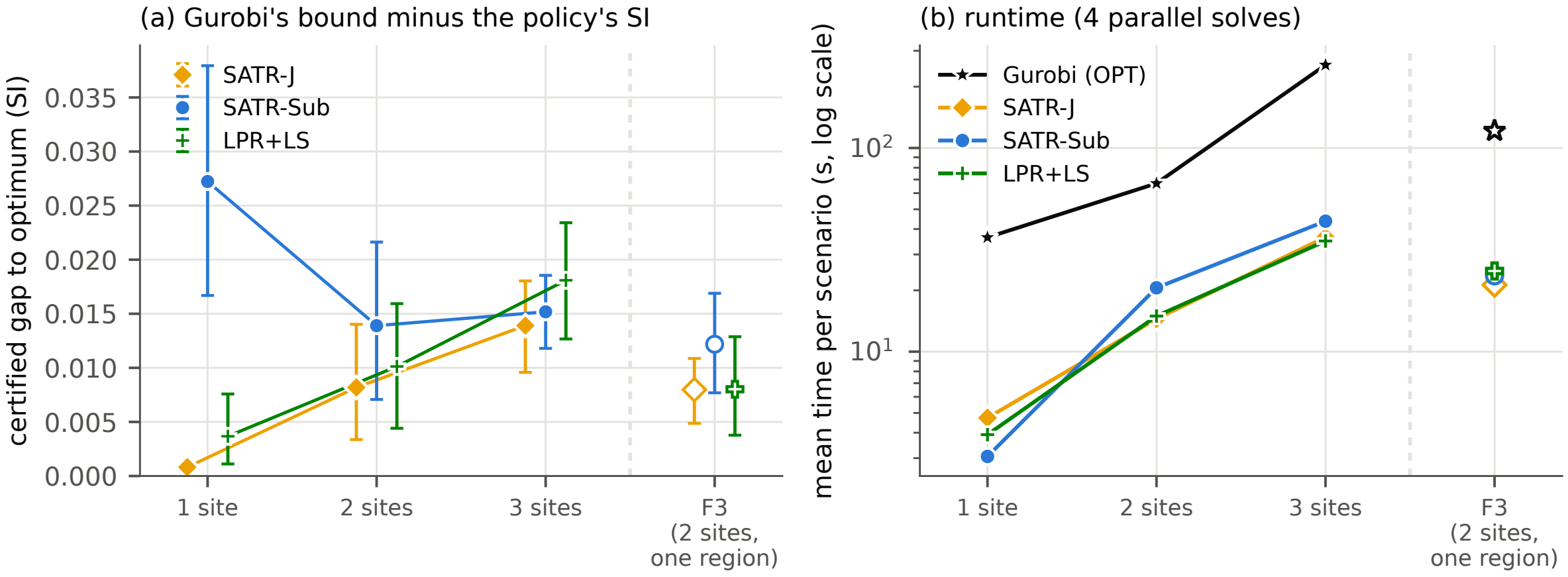



Figure S2: X1. (a) Certified gap to the optimum, Gurobi’s SI bound minus the policy’s SI (mean and 95% CI; 30 scenarios for one site, 10 for the others). (b) Mean time per scenario, with four solves running in parallel and two Gurobi threads each.

Table S7: X1: gap to the optimum per cell. “Proved” = scenarios whose SI stage Gurobi proved optimal. For each policy: mean / max of the certified gap (bound − SI), with the mean gap to Gurobi’s best solution (best − SI) in brackets. The two coincide when every SI stage is proved optimal.

| Cell | affected | proved | SATR-J | SATR-Sub | LPR+LS | SAMESUB |
|---|---|---|---|---|---|---|
| 1 site | 17.5 | 30/30 | .0008 / .0054 | .027 / .080 | .0037 / .049 | .083 / .204 |
| 2 sites | 33.9 | 10/10 | .0082 / .028 | .014 / .036 | .010 / .031 | .196 / .243 |
| 3 sites | 51.4 | 7/10 | .014 / .025 [.013] | .015 / .023 [.014] | .018 / .031 [.017] | .237 / .321 [.236] |
| F3 (2 sites) | 35.9 | 7/10 | .0080 / .015 [.0075] | .012 / .026 [.012] | .0080 / .023 [.0075] | .249 / .588 [.249] |

4. *The home-first variant costs little once escalation is needed.* From two sites on, the gap of SATR-Sub is within 0.006 of SATR-J’s, consistent with E1, where the two converge because the home-only stage rarely reaches $\sigma$. LPR+LS, which shares SATR’s local search, is close to SATR-J, and same-sub-slice recovery is 0.2–0.25 below the optimum.

The later lexicographic stages are harder for Gurobi than the SI stage: all three stages ended optimal in 24 of 30, 8 of 10, 3 of 10 and 6 of 10 scenarios of the four cells. Apart from the six SI-stage stops above, the others reached the limit in the weighted-served or CPU stage after an optimal SI stage, which does not affect the SI comparisons. In E5, solved one scenario at a time with Gurobi’s default thread count and 60 s per stage, every stage ended optimal.

## S9.4 Failure severity (E1)

Figure S3 and Table S8 show three effects.

- *Escalation matters more as failures grow:* its gain over same-sub-slice recovery is 0.07, 0.19 and 0.24 for one, two and three failed sites. FCFS falls from 0.65 to 0.39.
- SATR-*Sub and* SATR-*J nearly coincide* from two failed sites on: their mean difference is 0.003 with two sites (significant, $p = 6 \times 10^{-5}$), 0.0004 with three and 0.001 for F3 (neither significant), because the home-only stage falls short of $\sigma$ in every scenario of these cells, so SATR-Sub always escalates.
- *A regional outage is harder than two random site failures* with as many affected requests (34.8 against 35.2): same-sub-slice recovery reaches 0.64 against 0.71, because the neighbouring site that would have absorbed the load is down too. SATR-Sub keeps 0.87.

## S9.5 Load (E2)

Figure S4 shows three regimes.

- Up to 35% load every recovering policy recovers almost fully ($\text{SI} \geq 0.996$).
- From 50% load the gain of escalation grows: 0.015 at 50%, 0.046 at 65%, 0.068 at 80% and 0.094 at 90%.
- Strict FCFS collapses, to 0.50 at 90% load against 0.90 for SATR-Sub; it already trails by 0.13 at 65%.

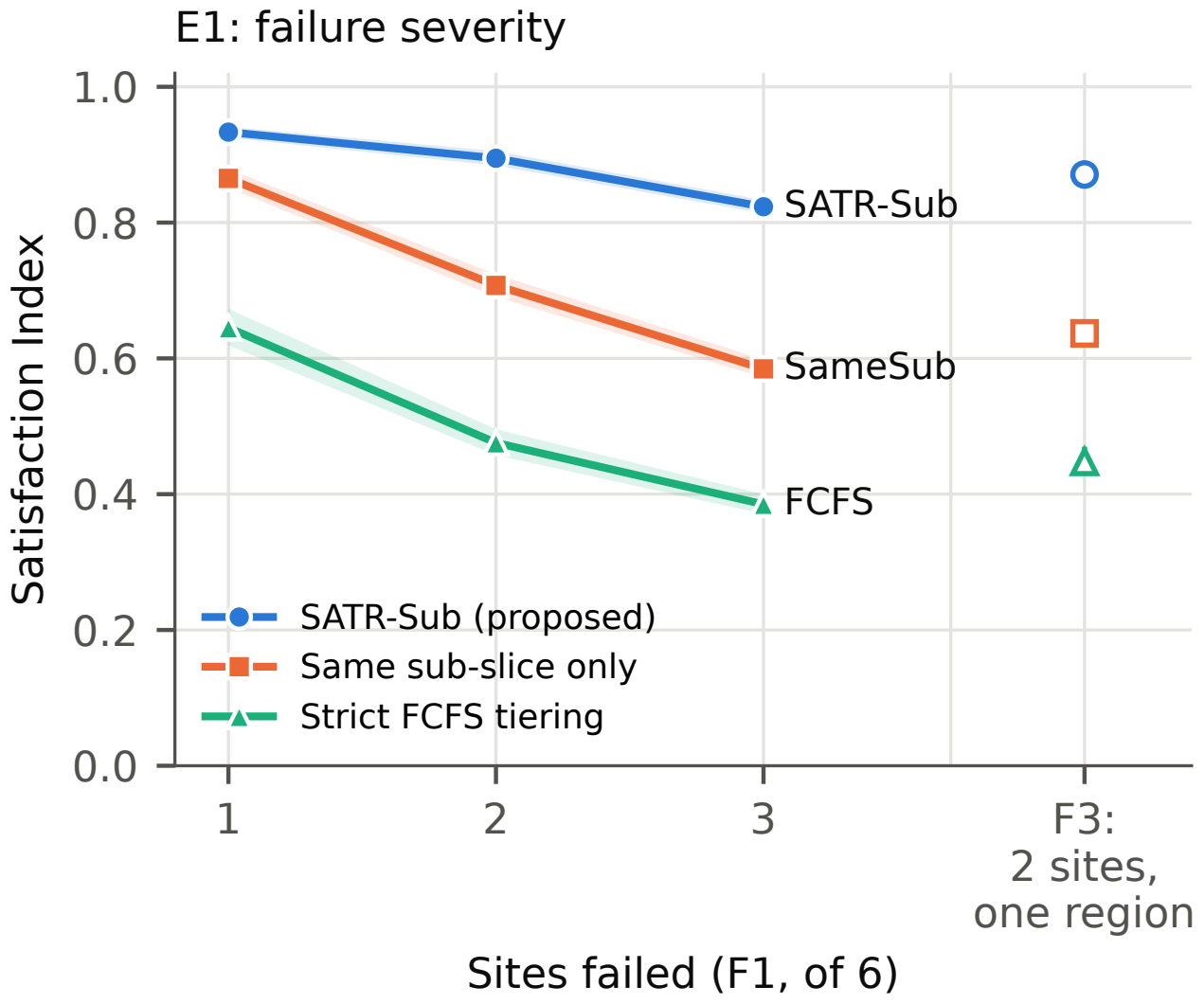


Figure S3: E1: SI against the number of failed sites (F1) and for a regional outage of two neighbouring sites (F3, hollow markers); mean and 95% CI over 100 scenarios.

Table S8: E1: mean SI (95% CIs in `E1_summary.md`). Affected = mean number of affected requests. Gain = mean paired difference SATR-Sub minus SAMESUB.

| Failure | affected | SATR-Sub | SATR-J | SAMESUB | FCFS | gain |
|---|---|---|---|---|---|---|
| F1, 1 site | 17.7 | 0.933 | 0.949 | 0.865 | 0.645 | 0.068 |
| F1, 2 sites | 35.2 | 0.895 | 0.898 | 0.707 | 0.476 | 0.187 |
| F1, 3 sites | 52.8 | 0.823 | 0.824 | 0.585 | 0.385 | 0.239 |
| F3, 2 sites, one region | 34.8 | 0.871 | 0.872 | 0.637 | 0.448 | 0.234 |

We had hypothesised that the escalation gain would peak at an intermediate load, where the home sub-slice is congested but the others still have room. *This hypothesis is not supported in the tested range*: up to 90% the gain still rises. A peak needs the other sub-slices to saturate too, which requires loads near 100% or the correlated failures of Section S9.4, where the gain is larger again. The cells at 20%, 35% and 50% load have 69, 94 and 99 scenarios, because some epochs’ failed site hosted no request.

## S9.6 Deadline regime (E4, E4b)

E4 varies the share of sub-second requests, with each class keeping its own home mix. Second-scale requests then include GEO homes and sub-second ones do not, so E4 confounds the deadline with the orbit mix. E4b removes this: both classes use the LEO/MEO home mix (60%/40%), and every cell has the same request draws (148 placed requests and 12.2 affected on average), with only $T^0$ changed; since placement depends on $T^0$, the placed set differs slightly between cells in 24 of 100 seeds (by at most 4 requests). Load reaches 69% of reachable CPU because, without GEO homes, LEO and MEO fill first. E4b is the clean experiment; E4 is shown for completeness (Fig. S5).

In E4b (Fig. S5, left):

- *With only second-scale requests*, recovery is a pure capacity problem: every policy that escalates recovers fully (SATR-Sub 1.000, FCFS 0.996), while same-sub-slice recovery reaches 0.562.
- *The escalation gain shrinks as deadlines tighten*, from 0.44 to 0.08 as the sub-second share goes from 0 to 100%, and SATR-Sub falls to 0.92.
- *Literal tiering falls behind:* FCFS trails SATR-Sub by 0.004 at one end and by 0.21 at the other, and crosses same-sub-slice recovery near a 60% sub-second share.

Proposition S5.1 explains both trends. A sub-second request cannot move to a slower orbit cheaply, because its inflation $\kappa$ grows quickly with the latency share of its deadline. At home, re-hosting needs relatively less CPU, since the ratio of the full-satisfaction rate to the old rate, $c^\sharp/c^0 = (T^0 - D^0)/((1+\varepsilon)T^0 - D)$, is smaller when latency is a larger share of $T^0$. The price of literal tiering is therefore near zero when all deadlines are second-scale and large when all are sub-second: it depends on the deadline regime, not only on how heterogeneous deadlines are. In E4, where second-scale requests are

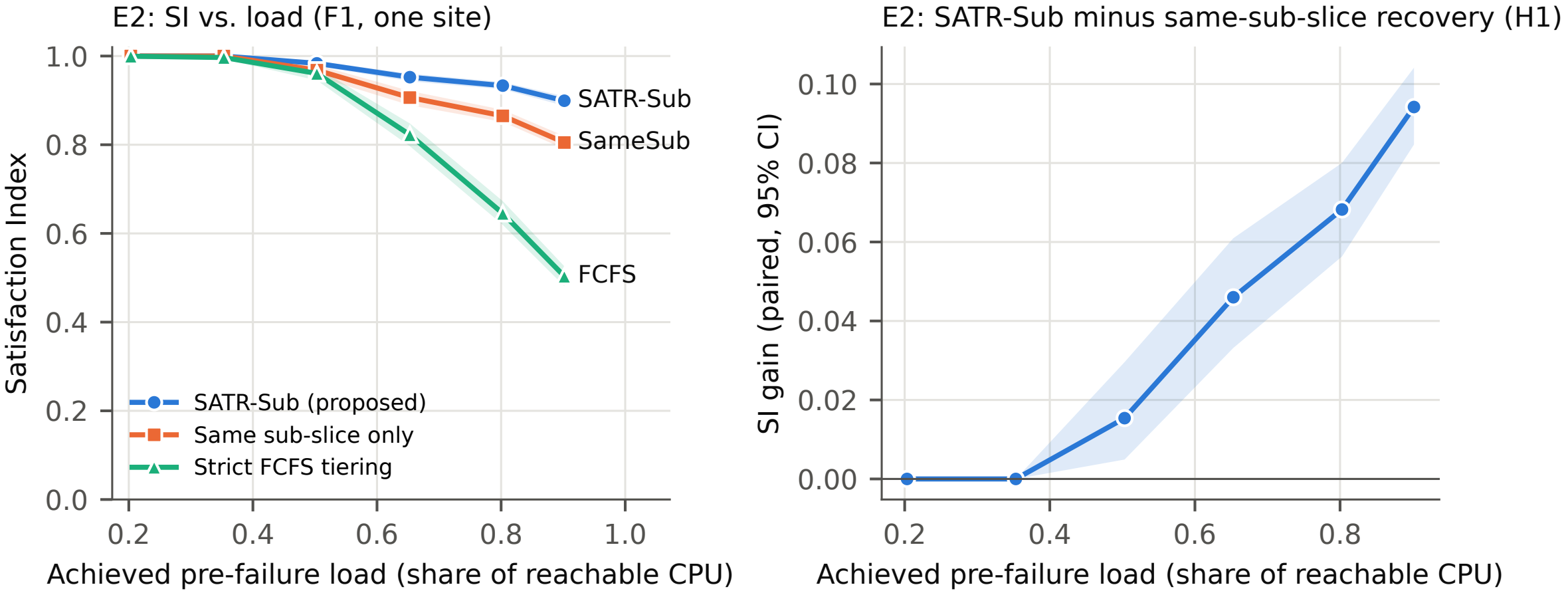


Figure S4: E2: SI against the achieved pre-failure load (left), and the paired gain of cross-orbit escalation, SATR-Sub minus SAMESUB (right); mean and 95% CI.

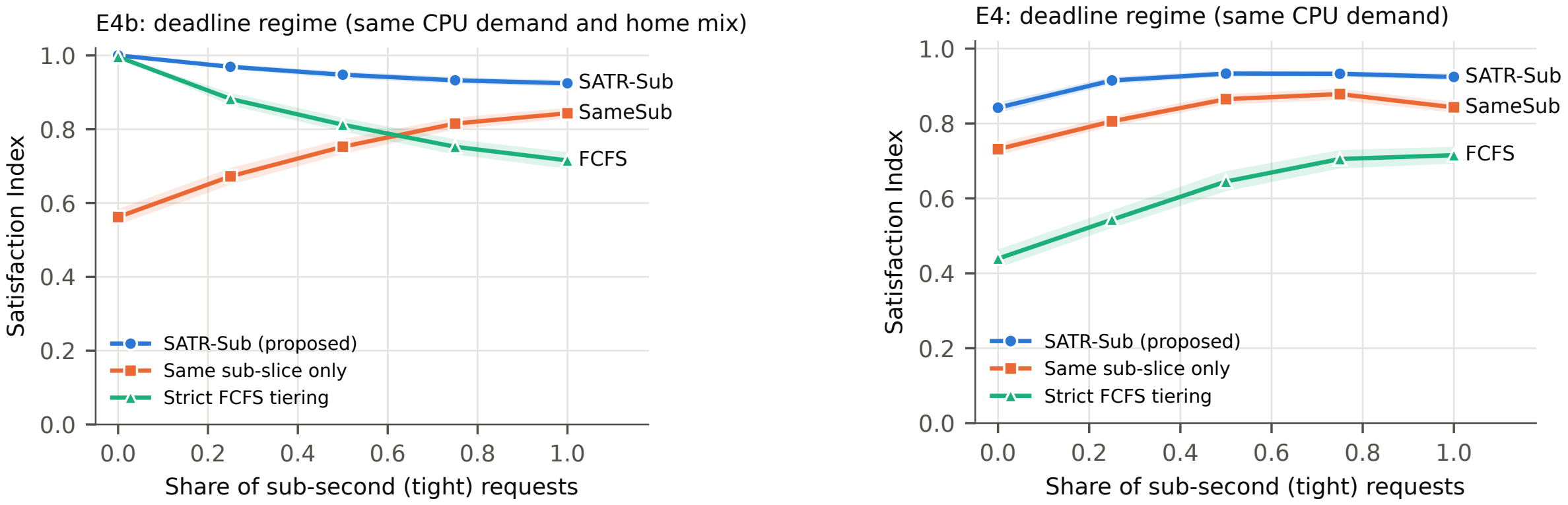


Figure S5: SI against the share of sub-second requests. Left, E4b: request draws, CPU rates and LEO/MEO home mix fixed per epoch, so only deadlines change. Right, E4: each class keeps its own home mix (only second-scale requests have GEO homes), which confounds deadline with orbit mix.

GEO-homed, FCFS is poor at every mix (0.44–0.72) and the escalation gain is 0.11 with only second-scale requests; the contrast with E4b shows how much the home mix, not the deadline, drives those numbers.

## S9.7 Incumbent protection and robustness (X3)

E1–E5 use reclaim protection, round-trip latency, a 1,200 km LEO shell with $53^\circ$ inclination and phasing $F = 1$, a 10% tolerance and a 30 ms cold start. X3 changes one of these at a time (Table S4); its reclaim cell is the default cell and reproduces E5 exactly, including the 20 optima.

Figure S6 and Table S9 support five statements.

1. *The conclusions are robust.* In all nine cells the ranking is the same: SATR-J, SATR-Sub and LPR+LS on top, then same-sub-slice recovery, then the fixed-demand baselines, with ROUTEONLY last (0.001–0.17). SATR-J stays within 0.004 SI of OPT on average and 0.029 at worst in every cell. All differences between SATR-Sub and same-sub-slice recovery or the fixed-demand baselines are significant, with $p < 10^{-10}$ except against same-sub-slice recovery under degrade protection ($p = 3 \times 10^{-5}$); only at $\varepsilon = 0.2$, where both recover almost fully, does same-sub-slice recovery not differ significantly ($p = 1$). LPR+LS, which shares SATR's local search, does not differ significantly from SATR-Sub under hard protection, at $\varepsilon = 0.05$ or with one-way latency.

2. *The protection mode matters most.* Under hard protection incumbents lend nothing, and same-sub-slice recovery collapses from 0.865 to 0.489: the CPU that reclaim takes from incumbents within their tolerance is what makes recovery at home possible. Escalation is then worth 0.33 SI instead of 0.07, and SATR-Sub escalates in every scenario (43% of recoveries stay at home). Under degrade protection incumbents may be slowed further at a cost in SI; the optimum rises to 0.975, home recovery alone reaches 0.934, and SATR-Sub keeps 93% of the recoveries at

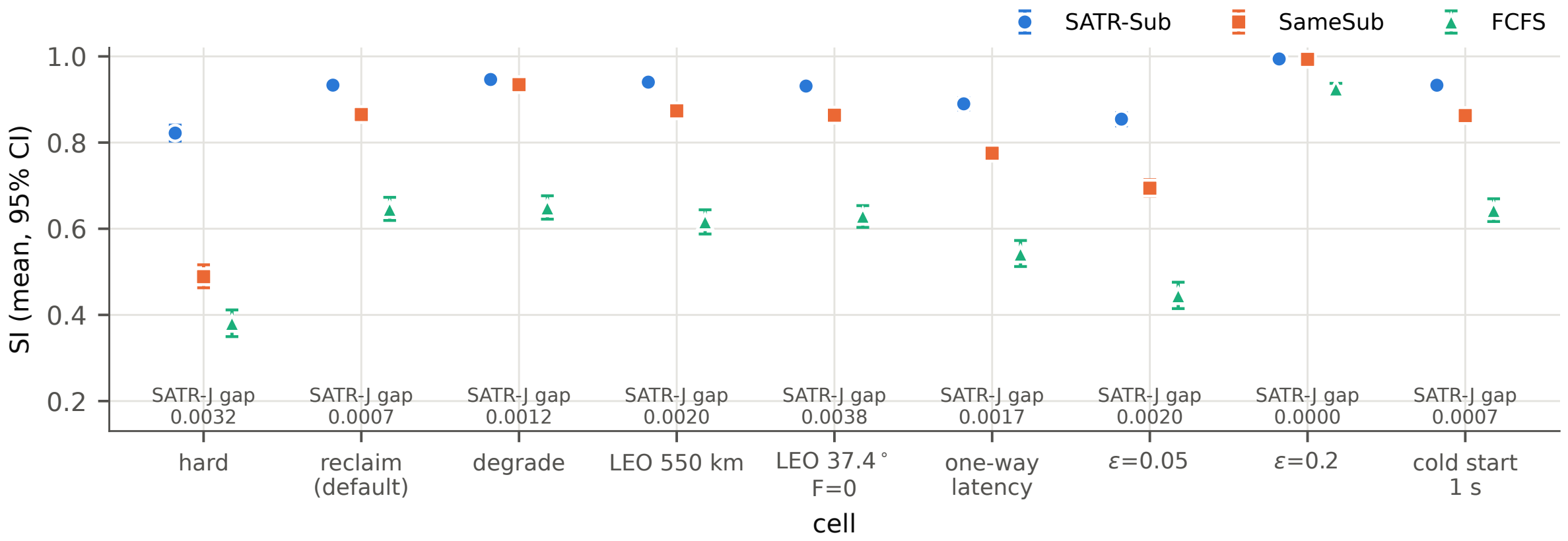


Figure S6: X3: SI of SATR-Sub, same-sub-slice recovery and FCFS per cell (mean and 95% CI, 100 scenarios), with the mean gap of SATR-J to OPT on the first 20 scenarios.

Table S9: X3: mean SI over 100 scenarios of SATR-Sub (Sub), SATR-J (J) and two baselines, and of OPT over its 20 scenarios, gaps to OPT on those 20 (mean / max), the home share of SATR-Sub, and the number of OPT runs with a stage that did not end optimal (60 s limit per stage).

| Cell | Sub | J | SAMESUB | FCFS | OPT | gap J | gap Sub | home | flagged |
| --- | --- | --- | --- | --- | --- | --- | --- | --- | --- |
| hard | 0.822 | 0.821 | 0.489 | 0.380 | 0.821 | .0032 / .029 | .0010 / .009 | 0.43 | 0 |
| reclaim (default) | 0.933 | 0.949 | 0.865 | 0.645 | 0.956 | .0007 / .003 | .028 / .080 | 0.73 | 7 |
| degrade | 0.946 | 0.973 | 0.934 | 0.648 | 0.975 | .0012 / .016 | .028 / .074 | 0.93 | 5 |
| LEO 550 km | 0.940 | 0.957 | 0.874 | 0.616 | 0.969 | .0020 / .019 | .019 / .068 | 0.76 | 3 |
| LEO $37.4^\circ$, $F = 0$ | 0.931 | 0.946 | 0.864 | 0.629 | 0.953 | .0038 / .018 | .020 / .089 | 0.74 | 6 |
| one-way latency | 0.890 | 0.894 | 0.775 | 0.541 | 0.894 | .0017 / .012 | .0025 / .029 | 0.58 | 1 |
| $\varepsilon = 0.05$ | 0.854 | 0.855 | 0.694 | 0.445 | 0.861 | .0020 / .018 | .0023 / .018 | 0.54 | 5 |
| $\varepsilon = 0.2$ | 0.994 | 0.999 | 0.993 | 0.924 | 1.000 | .0000 / .000 | .0055 / .058 | 1.00 | 1 |
| cold start 1 s | 0.933 | 0.948 | 0.863 | 0.643 | 0.956 | .0007 / .003 | .028 / .080 | 0.72 | 6 |

home because the home-only stage usually reaches $\sigma$.

3. *The tolerance is a capacity lever.* At $\varepsilon = 5\%$ every policy loses (SATR-Sub 0.854; escalation worth 0.16), and at 20% even same-sub-slice recovery reaches 0.993. The tolerance acts twice: it widens each affected request's band, and it lets reclaim take more CPU from incumbents, since $c_q^0 - c_q^\sharp$ grows with $\varepsilon_q$ by (S5).

4. *Counting the round trip is not what favours escalation.* With one-way latency the SI of every policy falls (SATR-Sub 0.890) and the escalation gain grows to 0.115. A plausible reason, consistent with Section S9.6, is that shorter latencies make each incumbent's reclaimable share $1 - c_q^\sharp/c_q^0 = \varepsilon_q T_q^0/((1+\varepsilon_q)T_q^0 - D_q)$ smaller, so less CPU is freed at home; we have not isolated this effect. The 550 km shell shortens LEO paths: it raises the SI of the policies with elastic CPU by about 0.01, lowers that of the fixed-demand baselines by 0.01–0.03, and keeps the ranking. The exact shell of Guo et al. [34] ($37.4^\circ$, $F = 0$; Section S7.2) moves the SI of SATR and of same-sub-slice recovery by at most 0.003, changes the fixed-demand baselines by up to 0.026, and keeps the ranking, so our choice of $53^\circ$ and $F = 1$ does not drive the conclusions.

5. *Slow cold starts barely matter here.* A 1 s cold start changes SATR-Sub's SI by less than 0.001, which suggests that few recoveries need a new instance in our setting: every host is warm for each VNF type with probability 0.6 and for every type it already runs.

Between 0 and 7 of the 20 OPT runs per cell had a lexicographic stage that did not end optimal. In the default cell their SI equals the E5 optimum, so the stopped stages were the later ones; in no run of any cell did a policy exceed OPT's SI.

## S9.8 Satellite failures with rerouting (X5)

X5 evaluates the satellite failure model F2 of Section S7.6 on the epochs of the 100 default scenarios, with one cell per orbit of the failed satellite.

1. *A satellite failure is milder than a site failure in our setting.* It removes at most one small on-board host (0.25–0.5 CPU), and most affected requests were only routed through the satellite: their host survives, and many can stay on it over a new path. SATR recovers almost everything (SI 0.994–0.999), and SATR-J matches OPT on all 60 scenarios where it was computed.

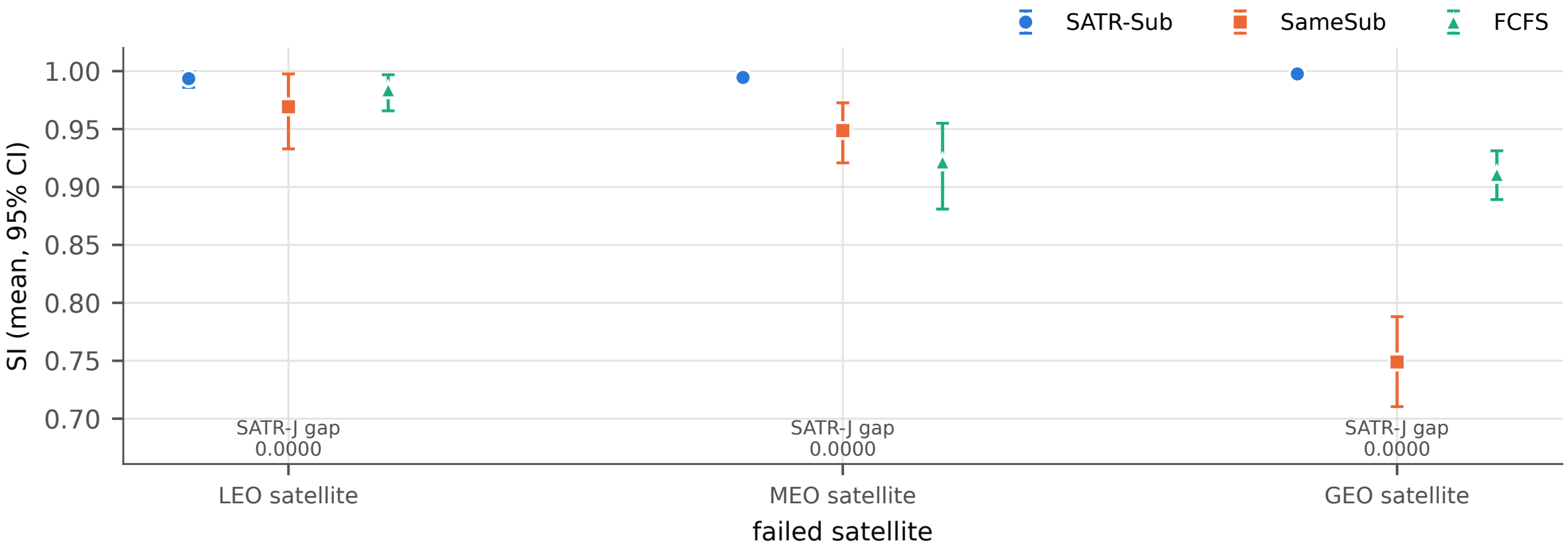


Figure S7: X5: SI after the failure of one LEO, MEO or GEO satellite (mean and 95% CI over 100 scenarios), with the mean gap of SATR-J to OPT on the first 20.

Table S10: X5: affected requests per scenario (hosted on the satellite + routed through it), mean SI of SATR-Sub (Sub), SATR-J (J) and baselines over 100 scenarios (OPT: over its 20) and the gap of SATR-J and SATR-Sub to OPT (mean / max).

| Satellite | affected | Sub | J | SAMESUB | FCFS | SAST | OPT | gap J | gap Sub |
| --- | --- | --- | --- | --- | --- | --- | --- | --- | --- |
| LEO | 3.3 (1.1 + 2.2) | 0.994 | 0.994 | 0.969 | 0.984 | 0.826 | 0.997 | 0 / 0 | 0 / 0 |
| MEO | 6.2 (1.7 + 4.5) | 0.995 | 0.998 | 0.949 | 0.922 | 0.746 | 1.000 | 0 / 0 | .008 / .075 |
| GEO | 13.9 (1.9 + 12.0) | 0.998 | 0.999 | 0.749 | 0.911 | 0.755 | 0.999 | 0 / 0 | .0002 / .003 |

2. *A GEO satellite is the exception for same-sub-slice recovery.* With only three GEO slots, losing one leaves many user–site pairs without a GEO bent pipe: 12 requests per scenario lose their path, and 28% of the affected requests have no home option at all (35% in the 20 scenarios with OPT); an affected request has 3.9 home options on average, against 5.0 after a MEO failure and 22.0 after a LEO failure (`analysis_options.py`). Same-sub-slice recovery therefore reaches only 0.749, and escalation is worth 0.25 SI. After a MEO or a LEO failure, same-sub-slice recovery reaches 0.949 and 0.969.

3. *The fixed-demand baselines do comparatively well* (FCFS 0.91–0.98), because capacity is barely reduced and most requests need a new path rather than a new host; ROUTEONLY still fails (0.04–0.05), since its integer programme ignores compute contention.

LEO failures affect few requests (median 1, at most 20 per scenario), so their differences are small: the difference between SATR-Sub and FCFS is still significant ($p = 1.2 \times 10^{-4}$), that to same-sub-slice recovery is not ($p = 0.12$). Four of the 60 OPT runs had a stage that did not end optimal; no policy exceeded OPT's SI in any run.

## S9.9 Which parts of SATR matter (X2)

X2 runs variants of SATR on the 100 default scenarios. The *ablation* switches off one component of SATR-J at a time: the ladder (every request placed at the deadline-only demand $c(0)$), displacement chains ($L = 1$), the tie-breaks of the order (weight only), the whole order (arrival order), least-demand placement (replaced by the least-latency fitting option), ejection moves, the restarts, or the whole improvement phase (construction only). The *sensitivity* runs vary the chain length, the number of restarts, the candidate-list size and the target $\sigma$ of SATR-Sub. Gaps to the optimum use the 30 scenarios of X1's one-site cell. Table S11 and Fig. S8 give the results.

1. *The improvement phase carries the mean.* Construction alone reaches 0.923 in 20 ms, 0.029 below the optimum on average. Ejection moves are the most valuable single component: without them the mean SI of SATR-J falls by 0.013 (median paired loss 0.009, $p < 10^{-14}$). The restarts add 0.0004 on average but cut the worst gap from 0.031 to 0.005.

2. *The construction's components matter for the worst case, not for the mean.* Removing the ladder, the chains or the order changes the final mean by at most 0.0014 (no change is significant), because the local search repairs most construction errors. They do matter for robustness: without the ladder the construction reaches only 0.447 and the worst gap to the optimum rises from 0.005 to 0.064; with arrival order or weight-only order it rises to 0.028. The ladder also makes the construction a usable stand-alone heuristic.

Table S11: X2: ablation of SATR-J and sensitivity (100 scenarios; gap to OPT on 30). “Construction” is the SI of the construction phase alone. $\Delta$ = median paired difference to the reference with its Wilcoxon $p$-value. Times are per scenario with 8 parallel workers.

| Variant | SI | construction | gap mean / max | time (s) | $\Delta$ vs reference |
| --- | --- | --- | --- | --- | --- |
| *Ablation of SATR-J (reference: full)* | | | | | |
| full SATR-J | 0.9491 | 0.923 | 0.0008 / 0.005 | 4.6 | – |
| no ladder | 0.9477 | 0.447 | 0.0037 / 0.064 | 5.2 | n.s. ($p = 0.31$) |
| no displacement chains | 0.9483 | 0.902 | 0.0009 / 0.007 | 5.3 | n.s. ($p = 0.35$) |
| weight order only | 0.9482 | 0.920 | 0.0019 / 0.028 | 4.8 | n.s. ($p = 0.85$) |
| arrival order | 0.9488 | 0.917 | 0.0020 / 0.028 | 4.9 | n.s. ($p = 0.72$) |
| least-latency option | 0.9491 | 0.922 | 0.0008 / 0.005 | 4.7 | n.s. ($p = 1$) |
| no restarts | 0.9486 | 0.923 | 0.0019 / 0.031 | 3.2 | n.s. ($p = 0.016$) |
| no ejection moves | 0.9365 | 0.923 | 0.0131 / 0.042 | 0.7 | $-0.009$ ($p = 3.5 \times 10^{-15}$) |
| construction only | 0.9227 | 0.923 | 0.0293 / 0.109 | 0.02 | $-0.019$ ($p = 3.7 \times 10^{-16}$) |
| *Sensitivity of SATR-J (reference: $L = 3$, 10 restarts, 12 candidates)* | | | | | |
| chain length $L = 2$ | 0.9490 | 0.922 | 0.0010 / 0.007 | 4.6 | n.s. |
| chain length $L = 4$ or 5 | 0.9491 | 0.923 | 0.0008 / 0.005 | 4.6 | identical |
| restarts 0 | 0.9486 | 0.923 | 0.0019 / 0.031 | 3.1 | n.s. ($p = 0.016$) |
| restarts 5 | 0.9490 | 0.923 | 0.0008 / 0.005 | 3.9 | n.s. |
| restarts 20 | 0.9495 | 0.923 | 0.0008 / 0.005 | 6.1 | n.s. ($p = 0.062$) |
| restarts 40 | 0.9496 | 0.923 | 0.0008 / 0.005 | 8.9 | n.s. ($p = 0.002$) |
| candidates 6 | 0.9490 | 0.923 | 0.0008 / 0.005 | 4.0 | n.s. |
| candidates 24 | 0.9490 | 0.923 | 0.0017 / 0.031 | 7.5 | n.s. |
| all options | 0.9495 | 0.923 | 0.0005 / 0.005 | 15.8 | n.s. ($p = 0.015$) |
| *SATR-Sub($\sigma$) (reference: $\sigma = 0.9$); home share in brackets* | | | | | |
| $\sigma = 0.8$ | 0.891 [0.92] | 0.848 | 0.061 / 0.166 | 1.4 | $-0.013$ ($p = 1.8 \times 10^{-15}$) |
| $\sigma = 0.85$ | 0.907 [0.85] | 0.868 | 0.040 / 0.108 | 2.2 | 0.000, $r_{\mathrm{rb}} = -1$ ($p = 2.3 \times 10^{-10}$) |
| $\sigma = 0.9$ | 0.933 [0.73] | 0.898 | 0.027 / 0.080 | 3.7 | – |
| $\sigma = 0.95$ | 0.947 [0.65] | 0.914 | 0.0053 / 0.041 | 5.2 | 0.000, $r_{\mathrm{rb}} = +1$ ($p = 7.5 \times 10^{-9}$) |
| $\sigma = 1$ | 0.948 [0.63] | 0.916 | 0.0032 / 0.015 | 5.5 | 0.000, $r_{\mathrm{rb}} = +1$ ($p = 2.3 \times 10^{-10}$) |

3. *Least demand equals least latency for a single request.* Replacing least-demand placement by least-latency placement changes the construction’s SI by 0.0005 and the final mean by less than 0.0001 (not significant), as Section S6.2 predicts (cold-start overheads make the only difference): the inflation of Proposition S5.1 acts through which request moves, not through each request’s own choice.

4. *The defaults are on the flat part of each curve.* Chains longer than three hosts never help, and two hosts are almost as good. Forty restarts instead of ten gain 0.0005 SI for twice the time; using all options instead of 12 candidates gains 0.0004 for 3.5 times the time. The 24-candidate run is slightly worse than the 12-candidate one on the worst scenario (0.031), because the restarts are randomised: a larger neighbourhood does not guarantee a better local optimum on every scenario.

5. *$\sigma$ is the operator’s lever between SI and home share* (Fig. S8b). Raising $\sigma$ from 0.8 to 1 moves the mean SI from 0.891 to 0.948 and the home share from 92% to 63%. Even at $\sigma = 1$, SATR-Sub, which then runs SATR-H with its home-preference stage, keeps 63% of the recoveries at home for 0.0007 SI less than SATR-J, which keeps 30%. For every $\sigma < 1$ the worst gap to the optimum stays below $1 - \sigma$ (0.166, 0.108, 0.080 and 0.041 against 0.2, 0.15, 0.1 and 0.05), as Proposition S5.8 guarantees for exact solves; at $\sigma = 1$ the bound is zero and SATR-H’s own gap (at most 0.015) is a heuristic gap.

## S9.10 Load trace: throughput, BER and sub-slice load (E14)

SI scores each service against its own deadline. To show what recovery means for carried traffic and link quality, we also run a load trace. Each of 30 runs fixes a starting epoch, the request draws and one site. It then takes 25 snapshots, 5 min apart, about one LEO orbit. The offered load rises from 50% to 90% of reachable CPU and falls back (a half sine). The site fails at snapshot 4 and stays down; at every later snapshot each policy recovers the services the site would carry. A “no failure” reference records the same snapshot with the site up. Snapshots are solved independently: no state is carried between them, so cold starts are charged afresh each time. None of the three metrics below is optimised; they are computed from the policies’ assignments and CPU split.

**Metrics.** Service $r$ delivers $\beta_r T_r^0 / T_r$ Mbit/s: its pre-failure rate $\beta_r$, scaled by how much faster or slower each of its jobs completes (Section S3.3); a dropped service delivers 0. The *sub-slice load* is the same processed data rate, summed over

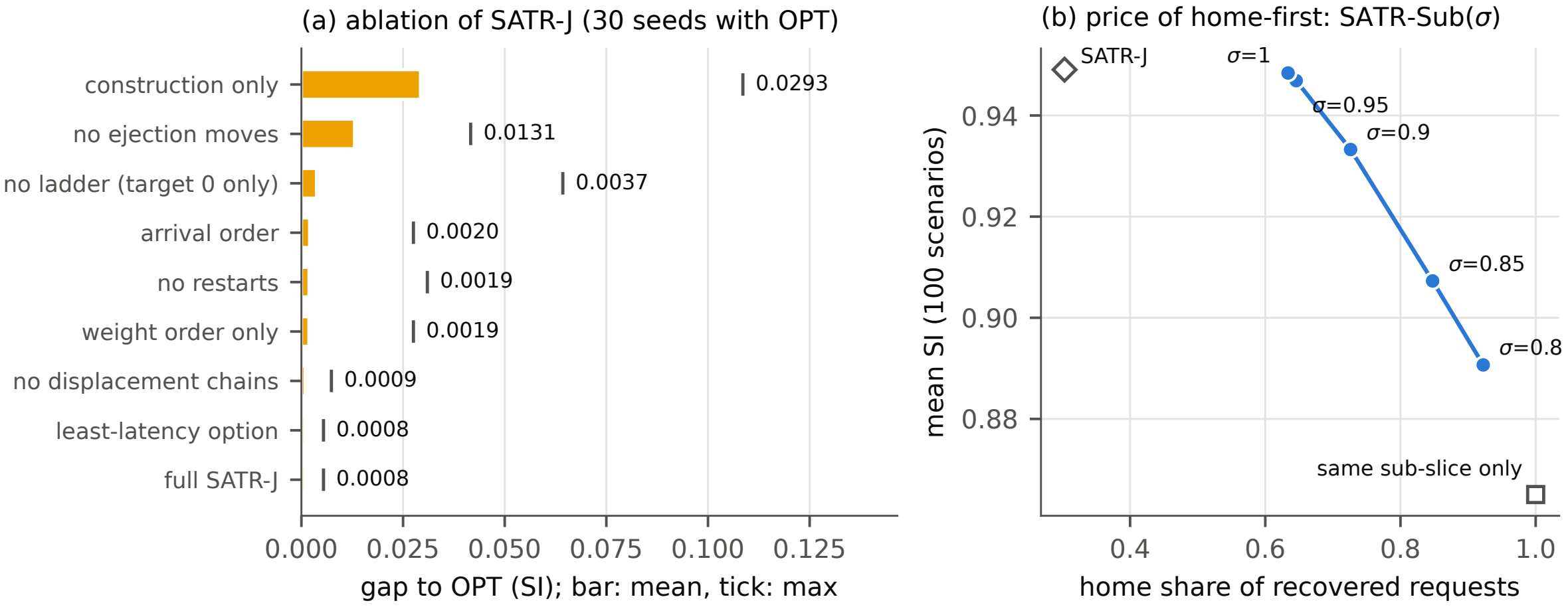


Figure S8: X2. (a) Gap of SATR-J variants to the optimum on 30 scenarios. (b) Mean SI against the share of recovered requests kept in their home sub-slice, for SATR-Sub($\sigma$) with $\sigma$ from 0.8 to 1, with SATR-J and same-sub-slice recovery for reference (100 scenarios).

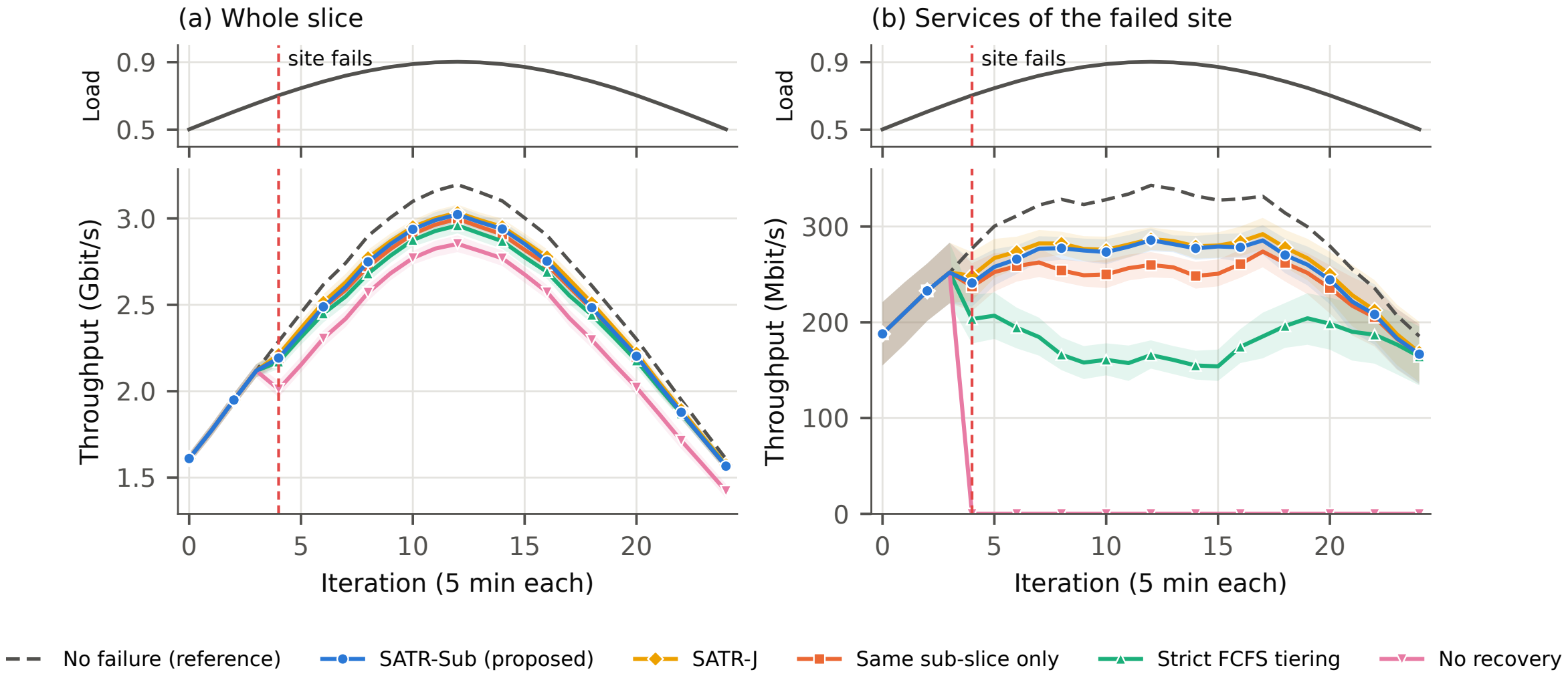


Figure S9: E14: throughput (mean and 95% CI over 30 runs). The strips show the offered load; one site fails at snapshot 4 (dashed red). (a) Whole slice. (b) Services of the failed site.

the services each sub-slice hosts. For throughput only, CPU that no recovered service uses goes back to the incumbents of its host, so incumbents slow down only when recovery actually needs their CPU; SI is unaffected by this convention. The BER is that of Section S7.7.

**Throughput (Fig. S9 and Table S12).** The SATR variants keep 85–87% of the failed site's no-failure throughput, against 80.5% for same-sub-slice recovery and 58.4% for FCFS; their shortfall comes from slowdown, not drops, since they serve 99% of the services. The whole slice keeps 95–96% (NOREC: 88.6%). Part of that loss falls on incumbents: recovery reclaims their CPU down to the edge of their tolerance band, which SI scores as fully satisfied but which delivers as little as $1/(1+\varepsilon)$ of their rate.

**BER (Fig. S10).** Recovery raises the mean BER of the moved services above its pre-failure value, most under SATR-J (Table S12). The mean is dominated by LEO service links: averaged over the snapshots after the failure, they carry 97% of the summed BER of the failed site's services after recovery by SATR-J (88% without the failure), because at the $\approx 32^\circ$ elevation our users see, LEO's C/N is far below GEO's at $\approx 46^\circ$. Cross-orbit recovery mostly moves GEO-homed, second-scale services onto LEO hosts: per snapshot, SATR-J serves 11.5 of the site's services on LEO instead of 5.6, and 1.8 on GEO instead of 5.7 (`analysis_e14_ber.py`). Under SATR-Sub, the GEO-homed services moved onto LEO see their new links at $28.9^\circ$ on average, against $41.5^\circ$ for their GEO links before the failure and $47.5^\circ$ for all of the site's GEO

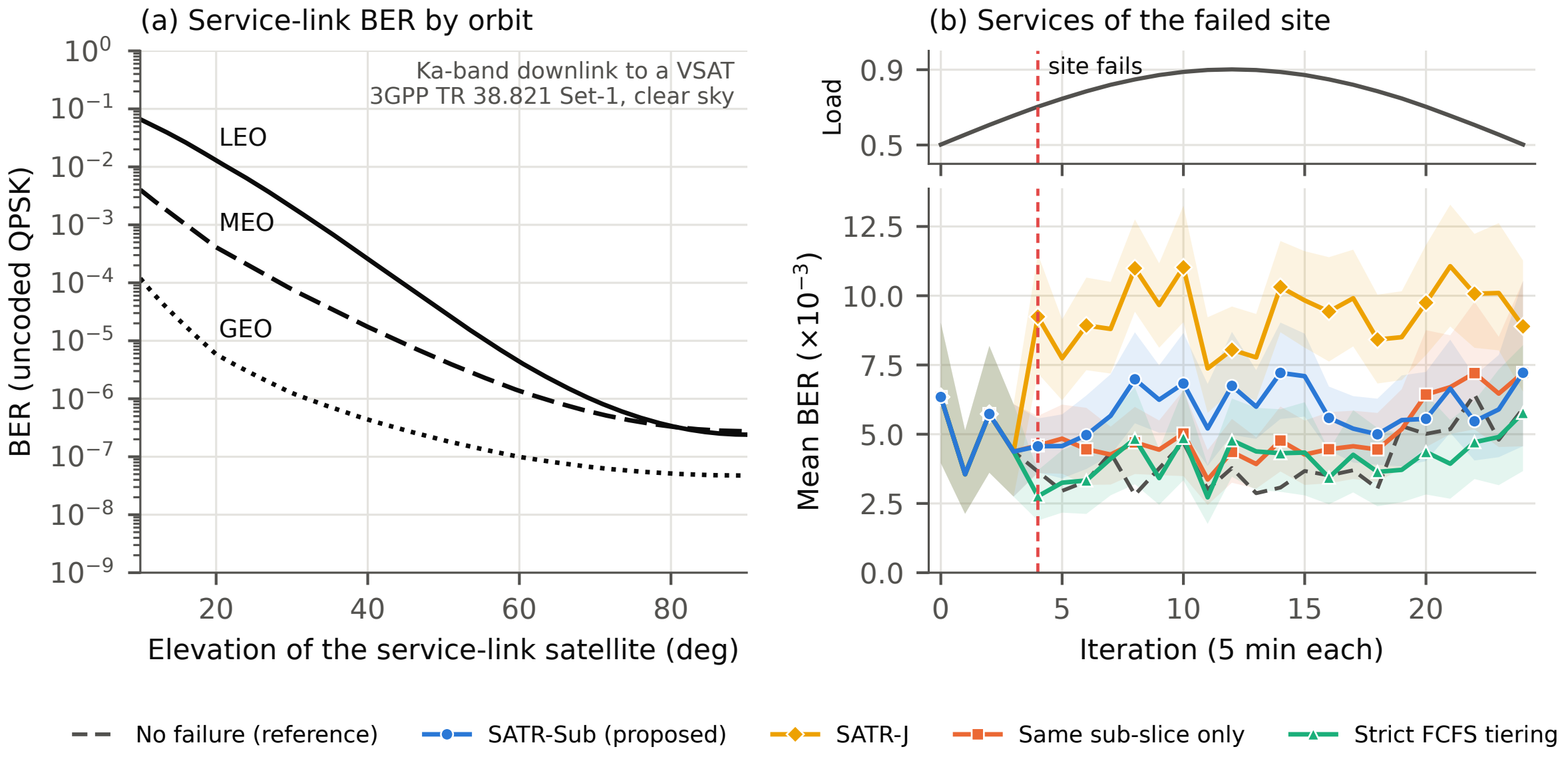


Figure S10: (a) Uncoded QPSK BER of the Ka-band service downlink against elevation, per orbit (TR 38.821 Set-1, clear sky). (b) Mean BER of the failed site's served services over the load trace (30 runs, 95% CI).

Table S12: E14 after the failure. Per run, over snapshots 4–24: throughput summed over the snapshots relative to the same snapshots without the failure; the other columns averaged. Then mean and 95% CI over the 30 runs.

| Policy | site throughput (%) | slice throughput (%) | site served | cross-orbit | mean BER of site services |
| --- | ---: | ---: | ---: | ---: | ---: |
| No failure | 100.0 | 100.00 | 1.00 | 0.00 | $4.0 \times 10^{-3}$ [3.4, 4.7] |
| SATR-Sub | 85.5 [84.9, 86.0] | 95.19 [94.98, 95.41] | 0.99 | 0.22 | $5.9 \times 10^{-3}$ [5.4, 6.4] |
| SATR-J | 86.9 [86.3, 87.6] | 95.88 [95.72, 96.04] | 0.99 | 0.67 | $9.3 \times 10^{-3}$ [8.8, 9.8] |
| SAMESUB | 80.5 [79.3, 81.6] | 94.60 [94.43, 94.78] | 0.96 | 0.00 | $5.0 \times 10^{-3}$ [4.5, 5.6] |
| FCFS | 58.4 [55.2, 61.4] | 93.52 [93.32, 93.72] | 0.69 | 0.33 | $4.1 \times 10^{-3}$ [3.6, 4.6] |
| NOREC | 0.0 | 88.59 [88.00, 89.18] | 0.00 | – | – |

links (`analysis_e14_elevation.py`). Recovery ignores link quality, so this is a trade-off it does not see; with adaptive coding and modulation it would appear as a rate loss rather than as errors. FCFS's mean BER is close to the no-failure value, but it is a mean over only the 69% of services that FCFS serves. Section S9.11 tests a filter that removes poor links from the options.

**Sub-slice load (Fig. S11).** Under SATR-Sub the LEO sub-slice absorbs moved services and stays close to its no-failure load (97.5% on average, per run over the snapshots after the failure), although it also lost its data centre at the failed site, while the MEO and GEO sub-slices fall to 94% and 93%. Same-sub-slice recovery cannot move load across orbits; its LEO sub-slice falls to 96%.

## S9.11 A link-quality-aware option filter (X4)

E14 showed that cross-orbit recovery raises the BER of the moved services, because recovery does not see link quality. X4 tests the simplest remedy, leaving the model itself unchanged: before recovery, remove every option of an affected request whose service link is poor. On the same 30 runs and post-failure snapshots as E14, SATR-Sub and SATR-J recover the failed site's services with the unfiltered options and with seven filters: an absolute floor on the option's service-link C/N of 6, 7, 8 or 9 dB (uncoded QPSK BER $2.3 \times 10^{-2}$, $1.3 \times 10^{-2}$, $6.0 \times 10^{-3}$ and $2.4 \times 10^{-3}$ on that link), or a relative floor that allows only options whose C/N is at least the request's own pre-failure C/N minus 0, 1 or 2 dB. Incumbents and all other parameters are unchanged. Each run's metrics are averaged over its post-failure snapshots, and the filters are compared with the unfiltered run by a paired Wilcoxon test over the 30 runs (with 30 runs, $p = 1.9 \times 10^{-9}$ means every run moved in the same direction).

Figure S12 and Table S13 answer the question in favour of the filter.

1. *A modest absolute floor removes the BER penalty almost for free.* With a 6 dB floor, the mean BER of the moved services falls from $5.9 \times 10^{-3}$ to $2.0 \times 10^{-3}$ under SATR-Sub, half its value before the failure, while SI falls by

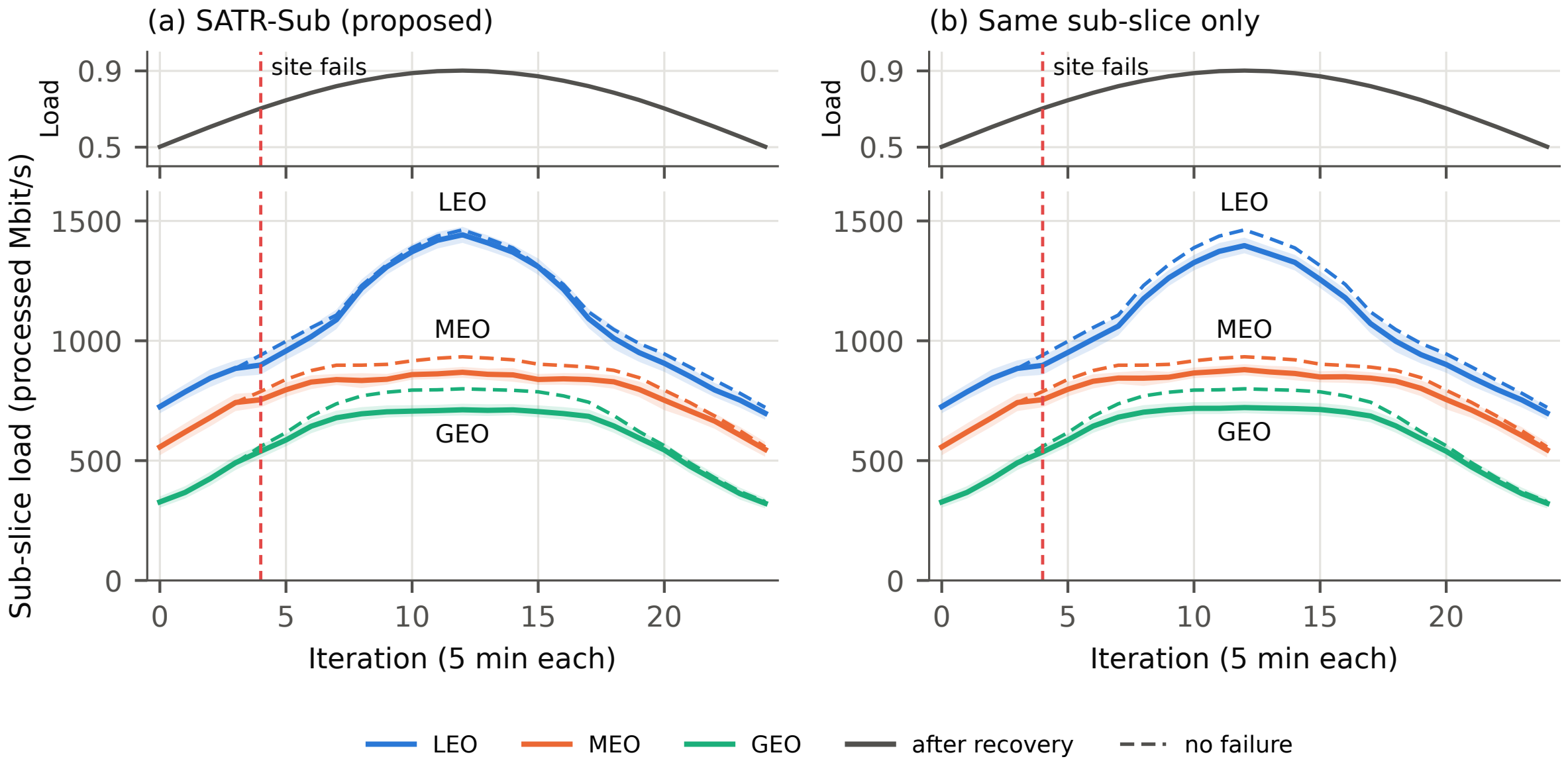


Figure S11: E14: processed data per second in each sub-slice (mean and 95% CI over 30 runs), after recovery (solid) and without the failure (dashed). (a) SATR-Sub. (b) Same-sub-slice recovery.

Table S13: X4: per-run means over the snapshots after the failure, then mean over 30 runs (throughput: the mean of the per-snapshot shares kept; Table S12 uses the ratio of sums instead, hence 85.5% and 86.9% there for the unfiltered runs). BER of the same services before the failure: $4.0 \times 10^{-3}$.

| | SATR-Sub | | | | SATR-J | | | |
| --- | --- | --- | --- | --- | --- | --- | --- | --- |
| Filter | SI | throughput | BER | cross-orbit | SI | throughput | BER | cross-orbit |
| none | 0.939 | 0.856 | $5.9 \times 10^{-3}$ | 0.22 | 0.956 | 0.872 | $9.3 \times 10^{-3}$ | 0.67 |
| C/N $\geq$ 6 dB | 0.936 | 0.854 | $2.0 \times 10^{-3}$ | 0.27 | 0.949 | 0.865 | $3.0 \times 10^{-3}$ | 0.67 |
| C/N $\geq$ 7 dB | 0.933 | 0.850 | $1.2 \times 10^{-3}$ | 0.30 | 0.944 | 0.860 | $1.7 \times 10^{-3}$ | 0.66 |
| C/N $\geq$ 8 dB | 0.926 | 0.843 | $5.6 \times 10^{-4}$ | 0.34 | 0.934 | 0.851 | $7.2 \times 10^{-4}$ | 0.64 |
| C/N $\geq$ 9 dB | 0.916 | 0.834 | $2.7 \times 10^{-4}$ | 0.38 | 0.922 | 0.840 | $3.3 \times 10^{-4}$ | 0.62 |
| own C/N − 0 dB | 0.851 | 0.774 | $1.9 \times 10^{-3}$ | 0.20 | 0.855 | 0.778 | $1.7 \times 10^{-3}$ | 0.28 |
| own C/N − 1 dB | 0.903 | 0.822 | $2.2 \times 10^{-3}$ | 0.18 | 0.910 | 0.828 | $1.8 \times 10^{-3}$ | 0.33 |
| own C/N − 2 dB | 0.914 | 0.833 | $2.6 \times 10^{-3}$ | 0.19 | 0.925 | 0.843 | $2.2 \times 10^{-3}$ | 0.41 |

0.003 and the share of throughput kept by 0.3 percentage points on average, neither significant at our threshold ($p = 0.004$ and 0.013). Under SATR-J the same floor cuts the BER from $9.3 \times 10^{-3}$ to $3.0 \times 10^{-3}$ for 0.007 SI and 0.7 points of throughput. Each further dB roughly halves the BER again and costs 0.003–0.012 SI; the BER falls in every one of the 30 runs for every filter.

2. *Relative floors are the wrong design.* Forbidding any option worse than the request's own pre-failure link costs 0.09–0.10 SI and 8–9 points of throughput at 0 dB, yet its BER is no better than that of a 7 dB absolute floor, which costs far less. GEO-homed services start on good GEO links, so a relative floor presumably removes most cross-orbit options for them, which is exactly where escalation helps most; under SATR-J the cross-orbit share falls from 0.67 to 0.28.

3. *The filter changes where services go, not whether they are served.* Under SATR-Sub an absolute floor raises the cross-orbit share (0.22 to 0.27–0.38): when poor home links are removed, the home-only stage falls short of $\sigma$ more often and escalation picks better links elsewhere. The share served stays at 0.97–0.99.

This supports the hypothesis raised by E14 that a C/N-aware option filter could keep most of the throughput gain of cross-orbit recovery without its BER rise. The filter treats link quality as a feasibility condition on options and leaves the SI model and its theory untouched. A model that trades C/N against SI within the optimisation, or that accounts for adaptive coding and modulation, remains future work.

## S9.12 Runtime

Table S14 is the single-scenario benchmark of the article. With one failed site, SATR takes 2–3 s per scenario in Python and Gurobi 5.8 s on average. With two sites, Gurobi needs 40 s and SATR-J 3 s, 0.008 below the optimum. With three

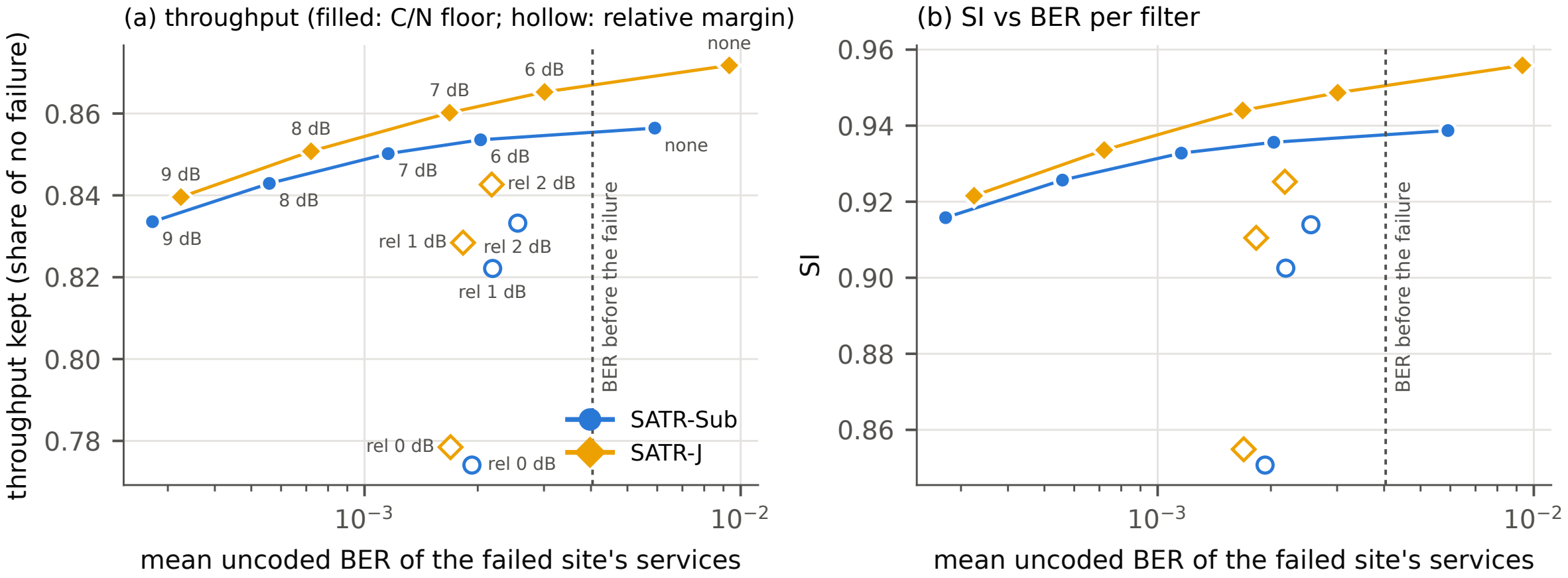


Figure S12: X4: (a) share of the failed site's throughput kept and (b) SI against the mean uncoded BER of the failed site's served services, for each option filter (30 runs; filled markers: absolute C/N floor, labelled in dB in panel (a); hollow: relative floor). The dotted line is the BER of the same services before the failure.

Table S14: Runtime and SI of one scenario per failure size (`compare_runtime.py`, seed 0, run alone on the laptop; 120 s limit per Gurobi stage). The one-site row gives E5 means for comparison.

| Failed sites | Affected | Policy | Time (s) | SI | Gurobi status |
|---:|---:|---|---:|---:|---|
| 1 | 17.7 | SATR-J | 2.73 | – | |
| | | SATR-Sub | 2.22 | – | |
| | | Gurobi | 5.76 | – | optimal (30 scenarios) |
| 2 | 31 | SATR-J | 3.11 | 0.9465 | |
| | | SATR-Sub | 6.59 | 0.9465 | |
| | | Gurobi | 39.85 | 0.9546 | optimal, all stages |
| 3 | 48 | SATR-J | 12.78 | 0.8632 | |
| | | SATR-Sub | 13.91 | 0.8583 | |
| | | Gurobi | 361.08 | 0.8736 | time limit; optimum 0.8736 (proved alone) |

sites (48 affected requests), Gurobi stops at its 120 s limit in all three stages after 361 s without proving optimality: its best solution has $\mathrm{SI} = 0.8736$, and the bound that run printed, 0.8765, already certifies SATR-J within 0.014 ($0.8765 - 0.8632 = 0.0133$). Solving the SI stage of the same scenario alone with all eight threads proves 0.8736 optimal after 623 s (`certify_benchmark.py`), so SATR-J, which takes 13 s and reaches 0.8632, is 0.0104 below the optimum (0.87364 against 0.86319, a gap of 0.01045). SATR-Sub can take longer than SATR-J because it runs SATR-0 first and escalates only if home recovery falls short of $\sigma$.

Figure S2(b) repeats the comparison on all X1 scenarios, with four solves side by side. Gurobi needs on average 36, 67 and 256 s per scenario for one, two and three failed sites (121 s for F3), including the later lexicographic stages; SATR-J needs 4.7, 14.5 and 36.5 s (21.3 s for F3). Per scenario, Gurobi is a median 1.8 and 2.3 times slower with one and two sites and 6.7 times slower with three, and with three sites it fails to prove the SI stage optimal in 3 of 10 scenarios. Both times grow quickly with failure size in this prototype.

**What the runtimes mean.** Recovery is a control-plane decision taken once per failure event, after which the affected services are restarted on their new hosts; the deadlines of the model bound the service times of the recovered services, not the decision time. A decision of a few seconds is therefore compatible with sub-second services, although it lengthens the outage that precedes recovery. The advantage of SATR at the sizes tested is not a large constant-factor speed-up of an unoptimised Python prototype: it is that its time is bounded polynomially (Theorem S6.2), whereas the exact solver's is not (Proposition S6.4), and that SATR-J's solutions were provably within 0.03 SI of the optimum in every X1 scenario (at most 0.0054 with one failed site).

# S10 Discussion

## S10.1 Insights

1. *Recovery across orbits is a CPU problem as much as a routing problem.* Proposition S5.1 turns latency into CPU, at a rate that grows with the satisfaction demanded. A policy that keeps a service's old CPU, as VNE-style redeployment does, cannot exploit a slower orbit, and loses 0.26–0.89 SI (Section S9.2).

2. *The home-first rule is safe if applied at sub-slice level.* It costs at most $1 - \sigma$ for exact solves (Proposition S5.8) and 0.016 SI in practice, while keeping 73% of recoveries at home. Applied request by request in arrival order, it can lose half the requests (Proposition S5.10), and in our scenarios it loses 0.29–0.44 SI against SATR-Sub when one to three sites fail (Section S9.4).

3. *Deadlines decide where cross-orbit recovery helps.* Second-scale services move almost freely across orbits; sub-second services depend on home capacity and on an order that protects them (Section S9.6). Sub-second services relayed via GEO to a ground host can never be fully satisfied (Corollary S5.2).

4. *Correlated failures are the hard case.* A regional outage of two neighbouring sites costs same-sub-slice recovery 0.07 SI more than two random failures with as many affected requests (Section S9.4), and the value of escalation grows with severity and load (Sections S9.4 and S9.5).

5. *SI is not the whole picture.* An SI of about 0.94 on the load trace still costs about 5% of the slice's throughput, mostly because reclaimed incumbents run at the edge of their band, and cross-orbit recovery moves services onto lower-C/N links (Section S9.10).

6. *What incumbents may lend decides how much the home sub-slice can do.* Without lending (hard protection) same-sub-slice recovery collapses and escalation is worth 0.33 SI; a wider tolerance frees more CPU at home (Section S9.7). The protection mode and the tolerance are therefore operator levers as important as the escalation target $\sigma$.

7. *Satellite failures are mostly a routing problem*, except for GEO: losing one of three GEO satellites leaves more than a quarter of the affected requests (28%) without any home option (Section S9.8).

## S10.2 Status of the hypotheses

Table S15: Hypotheses stated before the experiments, and their status.

| | Hypothesis | Status |
| --- | --- | --- |
| H1 | the escalation gain peaks at intermediate load | not supported up to 90% load: the gain rises monotonically (E2); open near 100% and under correlated failures |
| H2 | the price of literal tiering is small when deadlines are homogeneous | partly supported: near zero for second-scale services, large for sub-second ones (E4b); the driver is the deadline regime |
| – | a link-quality-aware option filter keeps the throughput gain without the BER rise | supported: a 6 dB C/N floor brings the BER of moved services below its pre-failure level for 0.003–0.007 SI (X4, Section S9.11) |

## S10.3 Limitations and threats to validity

- *Synthetic capacities and services.* Host capacities, CPU rates, weights and service classes are synthetic. Results are therefore reported against load, failure size and deadline regime, so that they transfer as trends rather than as absolute numbers.

- *Constellation details.* The LEO shell has the altitude and size of Guo et al.'s but our inclination and phasing (their exact shell is tested in X3); the MEO EIRP density of the link budget is derived from TR 38.821's scaling, not standardised.

- *Atomic placement.* If work could be split across hosts, the task of Example S1.1 could use all three remnants (0.9 CPU in total) and finish in about 5.3 s, within its 5.5 s band, instead of 7.95 s. It needs a different model (one request on several hosts).

- *Single VNFs and one path per host.* Whole SFCs, multiple paths per host and bandwidth adaptation are not modelled; links are reserved at each request's pre-failure bandwidth.

- *Clear-sky link budget.* Rain fade and interference are not modelled, and BER is uncoded.

- *Tuning.* The restart budget and the candidate-list size of SATR were tuned on the medium random instances (Section S9.1) and, for the candidate list, on 12 simulator scenarios of the default cell in tuning runs that are not part of the released data. The comparisons with OPT in the multi-site cells of X1, the non-default cells of X3 and all cells of X5, none of which was used for tuning, are independent checks, and Section S9.9 measures the sensitivity to these parameters.
- *Baseline adaptations.* NEAREST, ROUTEONLY and SAST are our adaptations of the decision rules of [26, 32, 34] to multi-orbit recovery, not re-implementations of the original systems.
- *No approximation guarantee.* Apart from the slot model, SATR has no worst-case guarantee; its quality is measured against exact optima and bounds.
- *Runtime.* All runtimes come from a Python prototype on one laptop, mostly under parallel load.

# SA Notation

Table S16: Main notation.

| Symbol | Meaning |
| --- | --- |
| $\mathscr{O}, S_\ell$ | orbits $\{\text{LEO}, \text{MEO}, \text{GEO}\}$; sub-slice of orbit $\ell$ |
| $\mathscr{N}, \mathscr{N}_\ell^{\text{g}}, \mathscr{N}_\ell^{\text{s}}, o(n)$ | hosts; ground and on-board hosts of $S_\ell$; orbit of host $n$ |
| $C_n, \tilde{C}_n$ | CPU capacity of host $n$; capacity left after cold-start overheads |
| $V_n, \bar{c}$ | number of VM slots of host $n$ and slot rate (slot model) |
| $\mathscr{J}, \omega_{nj}, \theta_n, \tau^{\text{inst}}$ | VNF types; warm-instance indicator; cold-start CPU; cold-start delay |
| $\mathscr{E}, B_e$ | capacitated links; capacity available to the slice (incumbents charged in (S9h)) |
| $\mathscr{A}, \mathscr{I}$ | affected requests; incumbents |
| $h_r, j_r, w_r, \beta_r$ | home sub-slice, VNF type, priority weight and bandwidth of request $r$ |
| $W_r, T_r^0, T_r^{\max}, \varepsilon_r$ | workload (CPU-seconds); pre-failure service time; deadline; tolerance |
| $c_r^0, c_{rk}^\sharp, c_q^\sharp$ | pre-failure CPU rate; least rate that gives $s = 1$ on option $k$, $W_r/(a_{rk} - b_r)$ ($\infty$ if $a_{rk} \le b_r$); the same for incumbent $q$ on its own option (S5) |
| $\mathscr{K}_r, \mathscr{K}_r^0, k = (n_k, p_k)$ | options of $r$; home (tier-0) options; an option is a host and a path |
| $D_{p_k}, \delta_{rk}$ | path latency of option $k$; start-up delay of $r$ on $k$ |
| $a_{rk}, b_r$ | $T_r^{\max} - D_{p_k} - \delta_{rk}$ (time budget at the deadline); $T_r^{\max} - (1 + \varepsilon_r)T_r^0$ (band width) |
| $T_{rk}(c)$ | service time $W_r/c + D_{p_k} + \delta_{rk}$ |
| $s_r$, SI | request satisfaction (S6); Satisfaction Index (S7) |
| $\Omega$ | recovery CPU (affected requests plus cold starts) |
| $c_{rk}(s), \kappa_{k\mid k'}(s)$ | CPU needed for satisfaction $s$ (S13); inflation of option $k$ over $k'$ (S14) |
| $x_{rk}, c_{rk}, s_{rk}, y_{rk}, z_{nj}$ | option choice; CPU rate; satisfaction; time budget; cold start |
| $\sigma$ | escalation target of SUB($\sigma$) and SATR-Sub($\sigma$) |
| $\mathscr{L}, L, R$ | SATR's ladder of targets; maximum chain length (hosts); restarts |
| $K, m$ | largest number of options of an affected request; of requests on a host (complexity bounds) |

# SB Numerical Checks

The statements of Sections S5 and S6 have numerical checks in the code released with this work, except those named at the end of this appendix. The exact reference enumerates assignments and solves each with water-filling (Proposition S5.3); an independent outer-approximation MILP (Section S4.3), solved with HiGHS, bounds it from above; and the Gurobi MISOCP is checked against both. Random instances use three orbits, one or two ground or on-board hosts per orbit, two or three affected requests with sub-second (0.12–0.35 s) or second-scale (1–5 s) pre-failure service times, up to two incumbents, optional feeder-link capacities and cold starts; half of them are capacity-scarce. All checks pass: 14 in `verify.py` (Table S17), the MISOCP and slot checks of `verify_gurobi.py` (V9), 6 in `verify_algorithms.py` (Table S18) and 10 in `verify_geo.py` (Table S3).

Table S17: Checks of the model and theory (`verify.py`: V1–V8, 14 checks; `verify_gurobi.py`: V9).

| Check | Statement | Outcome |
| --- | --- | --- |
| V1 | Example S1.1 | MEO chosen, $T = 7.95$ s, $s = 0.455$; the 0.87 of the failed rate needed for full satisfaction is logged |
| V2a, V2b | Proposition S5.1 | (S13) inverts (S6) to $2 \times 10^{-13}$ on 1,987 random cases (2,000 draws, those with $T^{\max} \leq (1 + \varepsilon)T^0$ skipped); convexity and monotone $\kappa$ hold |
| V3a–V3c | Proposition S5.3, Section S4.3 | 1,080 instance–mode pairs (3 tier variants $\times$ 3 protection modes): no bound violated; the OA assignment is optimal in all; the OA bound is within $3.8 \times 10^{-5}$ of the enumeration optimum (60 tangents); SI$< 1$ in 40% of pairs, a request dropped in 17% |
| V4 | Proposition S5.8 | worst loss 0.400, 0.200, 0.044 and 0 for $\sigma = 0.6, 0.8, 0.95, 1$ |
| V5a–V5d | Theorem S5.9(ii), Proposition S5.10 | matroid greedy optimal on 600/600; worst FCFS-TIER ratio 0.500 on 597 random instances; the tight family gives exactly $\frac{1}{2}$ (asserted for $k = 10$, logged for $k = 1, 3$); weighted ratio $1/1001$ |
| V6 | Theorem S5.11 | tightest-first optimal on 600/600 nested instances; FCFS-TIER strictly worse on 93 |
| V7 | Theorem S5.6 | SI$= 1$ exactly when the items fit the bins, 150/150 |
| V8 | Proposition S5.10(ii), $k = 1$ | FCFS-TIER loses the tight request; tightest-first serves both |
| V9 | Proposition S5.5, Theorem S5.9(ii) | Gurobi MISOCP on 720 instance–mode pairs: SI and weighted served equal the enumeration optimum, every lexicographic stage optimal, CPU never above the enumerated minimum (to $10^{-6}$ relative; at most $10^{-3}$ below it, from the $10^{-5}$ SI tolerance); slot MILP equals the matroid greedy on 300/300 |

Table S18: Checks of the algorithms (`verify_algorithms.py`, 6 checks).

| Check | Statement | Outcome |
| --- | --- | --- |
| W1 | Lemma S5.4 | closed form equals bisection water-filling to $7 \times 10^{-15}$ on 5,000 random hosts, same feasibility |
| W2 | incremental evaluation | identical to the exact evaluation (SI, served, CPU, feasibility) after 12,862 random moves |
| W3 (two checks) | feasibility | 2,880 policy runs: all feasible, within their tier variant, never above the optimum |
| W4 | Proposition S6.1 | construction equals the $b$-matching optimum on 600/600 slot instances |
| W5 | Proposition S5.12 | bounds ordered on 240/240 instance–mode pairs |

Lemma S3.3, the no-FPTAS part of Theorem S5.6, Theorem S5.9(iii), Theorem S6.2 and Proposition S6.4 and Corollary S5.2 are not checked numerically: they are elementary bounds, reductions or counting arguments, and Corollary S5.2 is arithmetic on the simulator's constants (its GEO radius is the one checked by G2). V3 tests Proposition S5.3 indirectly, through the enumeration that uses it, and V5a and V9 test Theorem S5.9(ii), not the total unimodularity used in (i).

# SC Parameters

Every experiment parameter is listed below, generated from the two configuration files `code/config/default.toml` and `code/config/extended.toml`, where each entry also carries a note with its reason or source. The source tags are those of Section S7.1. The solver settings of Section S4.2 (tolerances and MIP gap) are fixed in the code. Site coordinates are in Table S2 and the user-cluster coordinates in `code/config/default.toml`; “cpu” is the normalised CPU rate and “1” marks a dimensionless value.

Table S19: All experiment parameters.

| Key | Value | Unit | Source |
| --- | --- | --- | --- |
| `num.tol` | 1e-09 | 1 | synthetic |
| `phys.R_E` | 6371.0 | km | standard |
| `phys.mu` | 398600.4418 | $km^3/s^2$ | standard |
| `phys.omega_E` | 7.2921159e-05 | rad/s | standard |
| `phys.c_light` | 299792.458 | km/s | standard |
| `geo.elev_mask` | 10.0 | deg | standard |
| `geo.leo.altitude` | 1200.0 | km | paper |

| Key | Value | Unit | Source |
|---|---|---|---|
| geo.leo.planes | 5 | 1 | paper |
| geo.leo.per_plane | 10 | 1 | paper |
| geo.leo.inclination | 53.0 | deg | synthetic |
| geo.leo.phasing | 1 | 1 | synthetic |
| geo.meo.altitude | 8062.0 | km | paper |
| geo.meo.count | 12 | 1 | synthetic |
| geo.geo.longitudes | [64.0, 105.0, 150.0] | deg | synthetic |
| geo.hosts.ground_cap | LEO 2.0, MEO 2.0, GEO 2.0 | cpu | synthetic |
| geo.hosts.onboard_cap | LEO 0.25, MEO 0.5, GEO 0.5 | cpu | synthetic |
| geo.hosts.onboard | True | 1 | synthetic |
| geo.hosts.vnf_types | [A, B, C] | 1 | synthetic |
| geo.hosts.warm_prob | 0.6 | 1 | synthetic |
| geo.hosts.vnf_overhead | 0.05 | cpu | synthetic |
| geo.hosts.tau_inst | 0.03 | s | synthetic |
| geo.links.feeder_cap | 500.0 | Mbit/s | synthetic |
| geo.latency.round_trip | True | 1 | synthetic |
| geo.latency.proc_per_sat | 0.001 | s | synthetic |
| geo.latency.access_rate | 100.0 | Mbit/s | synthetic |
| geo.latency.onboard_isl_hops | 2 | 1 | synthetic |
| geo.requests.c0 | [0.1, 0.5] | cpu | synthetic |
| geo.requests.weights | [1, 2, 3] | 1 | synthetic |
| geo.requests.bw | [5.0, 30.0] | Mbit/s | synthetic |
| geo.requests.input | 0.5 | Mbit | synthetic |
| geo.requests.deadline_factor | [1.4, 3.0] | 1 | synthetic |
| geo.requests.eps | 0.1 | 1 | synthetic |
| geo.services.tight.share | 0.5 | 1 | synthetic |
| geo.services.tight.home_mix | LEO 0.6, MEO 0.4, GEO 0.0 | 1 | synthetic |
| geo.services.tight.T0 | [0.15, 0.4] | s | synthetic |
| geo.services.tolerant.share | 0.5 | 1 | synthetic |
| geo.services.tolerant.home_mix | LEO 0.3, MEO 0.3, GEO 0.4 | 1 | synthetic |
| geo.services.tolerant.T0 | [1.0, 5.0] | s | synthetic |
| geo.load.target | 0.8 | 1 | synthetic |
| geo.load.max_misses | 200 | 1 | synthetic |
| geo.failure.k | 1 | 1 | synthetic |
| geo.failure.f3_radius | 1500.0 | km | synthetic |
| geo.epochs.horizon | 86400.0 | s | synthetic |
| phy.f_dl | 20.0 | GHz | standard |
| phy.eirp_density | LEO 10.0, GEO 40.0 | dBW/MHz | standard |
| phy.eirp_density_meo | 26.5 | dBW/MHz | derived |
| phy.ue_gt | 15.86 | dB/K | derived |
| phy.boltzmann | -228.6 | dBW/K/Hz | standard |
| phy.atm_zenith | 0.25 | dB | derived |
| phy.scint_elev | [10, 20, 30, 40, 50, 60, 70, 80, 90] | deg | standard |
| phy.scint_loss | [1.08, 0.48, 0.3, 0.22, 0.17, 0.13, 0.12, 0.12, 0.12] | dB | standard |
| phy.shadow_margin | 0.0 | dB | standard |
| phy.modulation | QPSK | 1 | synthetic |
| stats.bootstrap | 2000 | 1 | synthetic |
| stats.alpha | 0.05 | 1 | synthetic |
| stats.seed | 12345 | 1 | synthetic |
| exp.reps | 100 | 1 | synthetic |
| exp.inc_mode | reclaim | 1 | synthetic |
| exp.sigma | 0.9 | 1 | synthetic |
| exp.reference | SATR-Sub | 1 | synthetic |
| exp.policies | [OPT, ..., NoRec] (10 values) | 1 | synthetic |
| exp.opt_reps | 30 | 1 | synthetic |
| exp.opt_time_limit | 60.0 | s | synthetic |
| exp.e1_classes | [F1, F3] | 1 | synthetic |
| exp.e1_k | [1, 2, 3] | 1 | synthetic |
| exp.e2_load | [0.2, 0.35, 0.5, 0.65, 0.8, 0.9] | 1 | synthetic |
| exp.e4_tight_share | [0.0, 0.25, 0.5, 0.75, 1.0] | 1 | synthetic |
| exp.sweep_policies | [SATR-Sub, SATR-J, SameSub, FCFS, NoRec] | 1 | synthetic |
| exp.e14_iters | 25 | 1 | synthetic |
| exp.e14_dt | 300.0 | s | synthetic |
| exp.e14_load | [0.5, 0.9] | 1 | synthetic |
| exp.e14_fail_iter | 4 | 1 | synthetic |
| exp.e14_reps | 30 | 1 | synthetic |
| exp.e14_policies | [SATR-Sub, SATR-J, SameSub, FCFS, NoRec] | 1 | synthetic |
| alg.satr.ladder | [1.0, 0.75, 0.5, 0.25, 0.0] | 1 | synthetic |
| alg.satr.max_chain | 3 | 1 | synthetic |
| alg.local_search.max_passes | 50 | 1 | synthetic |
| alg.local_search.restarts | 10 | 1 | synthetic |
| alg.local_search.kick | 3 | 1 | synthetic |
| alg.local_search.seed | 0 | 1 | synthetic |
| alg.local_search.cand_options | 12 | 1 | synthetic |
| alg.local_search.ejection | True | 1 | synthetic |

| Key | Value | Unit | Source |
| --- | --- | --- | --- |
| `alg.lpround.n_tangents` | 24 | 1 | synthetic |
| `alg.lpround.local_search` | False | 1 | synthetic |
| `baselines.sast.alpha` | 1.0 | 1 | synthetic |
| `baselines.sast.beta` | 1.0 | 1 | synthetic |
| `baselines.sast.eps` | 1e-06 | cpu | paper |
| `baselines.sast.high_priority_weight` | 3.0 | 1 | synthetic |
| `baselines.sast.served_bonus` | 1000.0 | 1 | synthetic |
| `baselines.route_only.latency_tiebreak` | 0.001 | 1 | synthetic |
| `ext.workers` | 8 | 1 | synthetic |
| `ext.reps` | 100 | 1 | synthetic |
| `ext.opt_reps` | 20 | 1 | synthetic |
| `ext.opt_time_limit` | 60.0 | s | synthetic |
| `ext.gurobi_threads` | 1 | 1 | synthetic |
| `ext.x1.cells` | [F1:1, F1:2, F1:3, F3:1] | 1 | synthetic |
| `ext.x1.reps` | F1:1 30, F1:2 10, F1:3 10, F3:1 10 | 1 | synthetic |
| `ext.x1.time_limit` | 120.0 | s | synthetic |
| `ext.x1.workers` | 4 | 1 | synthetic |
| `ext.x1.threads` | 2 | 1 | synthetic |
| `ext.x1.policies` | [SATR-J, SATR-Sub, LPR+LS, SameSub] | 1 | synthetic |
| `ext.cert.cell` | F1:3 | 1 | synthetic |
| `ext.cert.seed` | 0 | 1 | synthetic |
| `ext.cert.time_limit` | 1800.0 | s | synthetic |
| `ext.cert.threads` | 8 | 1 | synthetic |
| `ext.relax.seeds` | 30 | 1 | synthetic |
| `ext.e14ber.policy` | SATR-J | 1 | synthetic |
| `ext.e14elev.policy` | SATR-Sub | 1 | synthetic |
| `ext.x2.ablations` | [full, no_ladder, no_chains, no_slack_order, arrival_order, nearest_placement, no_ejection, no_restarts, no_local_search] | 1 | synthetic |
| `ext.x2.max_chain` | [1, 2, 3, 4, 5] | 1 | synthetic |
| `ext.x2.restarts` | [0, 5, 10, 20, 40] | 1 | synthetic |
| `ext.x2.cand_options` | [6, 12, 24, 1000] | 1 | synthetic |
| `ext.x2.sigma` | [0.8, 0.85, 0.9, 0.95, 1.0] | 1 | synthetic |
| `ext.x3.modes` | [hard, reclaim, degrade] | 1 | synthetic |
| `ext.x3.policies` | [OPT, ..., NoRec] (10 values) | 1 | synthetic |
| `ext.x3.leo_altitude` | 550.0 | km | synthetic |
| `ext.x3.eps` | [0.05, 0.2] | 1 | synthetic |
| `ext.x3.tau_inst` | 1.0 | s | synthetic |
| `ext.x3.guo_inclination` | 37.4 | deg | paper |
| `ext.x3.guo_phasing` | 0 | 1 | paper |
| `ext.x4.abs_floor` | [6.0, 7.0, 8.0, 9.0] | dB | synthetic |
| `ext.x4.rel_margin` | [0.0, 1.0, 2.0] | dB | synthetic |
| `ext.x4.policies` | [SATR-Sub, SATR-J] | 1 | synthetic |
| `ext.x4.reps` | 30 | 1 | synthetic |
| `ext.x5.orbits` | [LEO, MEO, GEO] | 1 | synthetic |
| `ext.x5.policies` | [OPT, ..., NoRec] (10 values) | 1 | synthetic |

# SD Reproducibility

**Code and data.** All code and data behind this document will be released with the article; paths below are relative to that release. The Python package `ntnrec` holds the model, the exact solvers, SATR, the baselines and the simulator; `config/` holds the two parameter files of Appendix SC; the four check scripts of Appendix SB are at the top level; `experiments/` holds the runners of all experiments and analyses; and `results/` holds the logs of the checks and, in `results/experiments/`, the per-scenario CSV file and the Markdown summary of every experiment (E1, E2, E4, E4b, E5, E14, X1–X5), of the runtime benchmark of Table S14 and its certificate, and of the three analyses, with all figures. A scenario is a function of its seed, so every number except the runtimes can be regenerated exactly. Solver logs are not distributed, since the solver writes licence information into them.

Table S20: Where each claim is produced (paths relative to the code release).

| Claim | Code and check |
| --- | --- |
| SI, satisfaction, $c(s)$, $\kappa$ | `ntnrec/sat.py`; checks V1, V2 in `verify.py` |
| MISOCP, lexicographic stages, tier variants | `ntnrec/gurobi_models.py`; check V9 in `verify_gurobi.py` |
| Exact enumeration, water-filling | `ntnrec/exact.py`; closed form in `ntnrec/alg/common.py` (W1) |
| OA-MILP bound | `ntnrec/oa_milp.py`; V3 |
| Slot model, matroid greedy, FCFS-TIER | `ntnrec/slot.py`; V5, V6, V8 |
| Hardness reduction | V7 in `verify.py` |
| SATR | `ntnrec/alg/satr.py`, `ntnrec/alg/common.py`; W2–W4 in `verify_algorithms.py` |
| LP rounding, bound ordering | `ntnrec/alg/lpround.py`; W5 |
| Baselines | `ntnrec/alg/baselines.py` |
| Orbits, sites, paths, placement, F1, F3 | `ntnrec/geo/orbits.py`, `ntnrec/geo/scenario.py`; G1–G8, G10 in `verify_geo.py` |
| F2 (satellite failure) | `experiments/f2.py` |
| Link budget, BER | `ntnrec/phy.py`; G9 |
| E1, E2, E4, E4b, E5 | `experiments/run.py`, `experiments/plots.py` |
| E14 | `experiments/e14_trace.py` |
| Runtime benchmark | `experiments/compare_runtime.py` prints it; `results/experiments/runtime_benchmark.csv` collects its output with the E5 means; `experiments/certify_benchmark.py` certifies its three-site scenario |
| Relaxation tightness, E14 BER mechanism and link elevations, recovery options | `experiments/analysis_relaxations.py`, `experiments/analysis_e14_ber.py`, `experiments/analysis_e14_elevation.py`, `experiments/analysis_options.py` |
| X1–X5 | `experiments/x1_bounds.py`, `experiments/x2_ablation.py`, `experiments/x3_modes_robust.py`, `experiments/x4_ber_filter.py`, `experiments/x5_f2.py`; `experiments/run_all.sh` runs them in sequence, `experiments/make_figures.py` draws their figures |
| Statistics | `ntnrec/stats.py` |

**Commands.** From `code/`, with Python 3.11 or newer, NumPy, SciPy (HiGHS), NetworkX and Matplotlib, and gurobipy with a Gurobi licence for the exact parts (they are skipped without one): `python` on `verify.py` (14/14), `verify_gurobi.py` (two PASS lines), `verify_algorithms.py` (6/6) and `verify_geo.py` (10/10); then `experiments/run.py` with argument E5 (or E1, E2, E4, E4b; option `-reps` for a pilot), `experiments/e14_trace.py` and `experiments/plots.py`; and `experiments/run_all.sh` (about 4 hours on 8 logical CPUs) followed by `experiments/make_figures.py` for X1–X5. `code/README.md` gives the details.

# References


[1] 3GPP, “Service requirements for the 5G system,” 3rd Generation Partnership Project, Technical Specification TS 22.261, 2025, Release 19.

[2] J. G. Walker, “Satellite constellations,” *Journal of the British Interplanetary Society*, vol. 37, pp. 559–571, 1984.

[3] 3GPP, “Non-terrestrial networks (NTN) overview,” https://www.3gpp.org/technologies/ntn-overview, accessed Oct. 2026.

[4] 3GPP, “Study on new radio (NR) to support non-terrestrial networks,” 3rd Generation Partnership Project, Technical Report TR 38.811, Sep. 2020, V15.4.0, Release 15.

[5] 3GPP, “Solutions for NR to support non-terrestrial networks (NTN),” 3rd Generation Partnership Project, Technical Report TR 38.821, May 2021, V16.1.0, Release 16.

[6] 3GPP, “System architecture for the 5G system (5GS),” 3rd Generation Partnership Project, Technical Specification TS 23.501, 2025, Release 19.

[7] ETSI, “Network functions virtualisation (NFV); architectural framework,” European Telecommunications Standards Institute, Group Specification GS NFV 002 V1.2.1, 2014.



\end{document}